\documentclass[11pt]{article}
\usepackage[a4paper,margin=1in]{geometry}
\usepackage{amsmath,amssymb,amsthm}
\usepackage{mathtools}
\usepackage{lmodern}
\usepackage{bm,mathrsfs}
\usepackage{xcolor,booktabs,graphicx,tabularx,caption}
\usepackage{enumitem,microtype,setspace}
\usepackage[authoryear,round]{natbib}
\usepackage{float}
\floatstyle{ruled}
\newfloat{algorithm}{tbp}{loa}
\floatname{algorithm}{Algorithm}
\usepackage{hyperref}
\hypersetup{colorlinks=true,linkcolor=blue,citecolor=blue,urlcolor=blue,
  pdftitle={Spectral Regularization in Multiple Functional Linear Regression},
  pdfauthor={Behdad Mostafaiy}}
\newtheorem{theorem}{Theorem}
\newtheorem{proposition}{Proposition}
\newtheorem{lemma}{Lemma}
\newtheorem{corollary}{Corollary}
\theoremstyle{definition}
\newtheorem{assumption}{Assumption}

\newtheorem{example}{Example}
\newtheorem{remark}{Remark}
\title{Spectral Regularization in Multiple Functional Linear Regression}
\author{Behdad Mostafaiy\thanks{Email: \texttt{behdad.mostafaiy@gmail.com}}}
\date{}

\begin{document}
\maketitle
\begin{center}
Department of Statistics and Applications, University of Mohaghegh Ardabili, Iran
\end{center}

\begin{abstract}
Several functional predictors can contribute to a scalar response through a few common coefficient shapes, even when every predictor is active. We estimate the coefficient functions jointly by learning a positive semidefinite coupling matrix in a reproducing kernel Hilbert space. Profiling out the matrix yields three convex penalties on the singular values of the coefficient operator. Under matching spectral bounds and suitable moment conditions, all three estimators attain the minimax prediction rate in probability over a fixed ball in this space. A two-sided operator comparison gives corresponding minimax rates for squared $L^2$ coefficient loss. For the matrix elastic net, we derive faster rates under a source condition and show how coefficient rank enters the effective dimension of the tangent space. Under columnwise covariance, a margin on the observable signal permits consistent rank recovery. We construct confidence intervals for regular linear functionals that remain valid as the rank changes. Simulations show gains in prediction and coefficient estimation from the matrix elastic net when the coefficients share a low-dimensional span. Applications to acetone sensing and ozone forecasting illustrate how the fitted shapes summarize the contributions of several instruments.
\end{abstract}


\section{Introduction}
When several instruments record a process over time, their contributions to a response may have similar timing but different magnitudes or signs.
For example, measurements at different stations might enter an ozone forecast primarily through the same contrast between morning and evening concentrations. All stations can then be relevant even though a single function describes how their readings enter the forecast. When stations share several functions, their coefficients need not be proportional. Two linearly independent functions $f$ and $g$ and their sum $f+g$, for instance, give three distinct coefficient shapes in a two-dimensional span. The question is how to use this sharing when neither the functions nor their number is known.

We observe $n$ independent copies of $(\mathbf X,Y)$ under the multiple functional linear model
\[
Y=\alpha_0+\sum_{p=1}^m\int_T X_p(t)\beta_{0p}(t)\,dt+\varepsilon,
\]
where $Y$ is scalar, the $m$ predictors are curves on a common domain $T$, and $\mathbb E(\varepsilon\mid\mathbf X)=0$.

We take $m$ to be fixed and assume that the coefficient functions belong to a reproducing kernel Hilbert space (RKHS) $\mathcal H_K$. Define 
$B_0:\mathbb R^m\to\mathcal H_K$ by $B_0v=\sum_{p=1}^m v_p\beta_{0p}$. Its rank is the smallest number of functions whose linear combinations give all the coefficients. Predictor sparsity, in contrast, concerns which columns of $B_0$ vanish. The distinction also matters for a scalar response: the regression map from predictor curves to their scalar contribution has rank at most one regardless of the rank of $B_0$.

A coefficient can be large in a direction along which the predictors vary little. Errors in that direction matter for estimating the coefficient but contribute little to prediction. For a single functional predictor, \citet{HH2007} established minimax rates for estimating the slope function under squared $L^2$ loss, and \citet{CKS2009} studied prediction by smoothing splines. \citet{YC2010} developed a unified RKHS framework for studying the rates of convergence for prediction and slope estimation. \citet{CY2012} showed how the interaction between the reproducing kernel and the predictor covariance determines the minimax prediction rate. For Gaussian predictors, \citet{BMS2025} established convergence rates for slope estimation without requiring the covariance and kernel integral operators to commute.  With several predictors, even the information available about a single common shape depends on how the curves vary together. For example, if $\beta_{0p}=a_p f$ for fixed weights $a_p$, the effective predictor for $f$ is the curve $\sum_{p=1}^m a_pX_p$. Its variation along $f$ can be small even when each $X_p$ varies substantially in that direction.

One way to reduce the number of functions to be estimated is to select predictors, as in the multiple functional linear model of \citet{L2013} and the functional additive model of \citet{FJR2015}. A reduction in rank is possible even if no predictor can be discarded. In the functional single-index model of \citet{JBCM2020}, a weighted sum of the predictor curves enters the index through one common function. \citet{JC2025} estimate groups of predictors whose coefficients are proportional within each group. Our formulation allows each coefficient to be a different linear combination of the shared functions. The coefficients $f$, $g$, and $f+g$ would require three proportionality groups, although their span has dimension two. For multivariate functional responses, \citet{LMC2022} impose nested rank restrictions on regression surfaces. Here the response is scalar and the rank of interest is that of the map from predictor weights to coefficient functions.

We learn the shared directions through a positive semidefinite matrix $L$ in the vector-valued kernel $K(s,t)L$. Kernels of this form also arise in output kernel learning \citep{DF2011} and multitask learning \citep{CMPR2015}, where the matrix describes relationships among outputs or tasks. In our formulation, $K$ governs smoothness over $T$, and $L$ couples the slopes of a single regression across the $m$ predictors. Each scalar response carries information about these slopes only through the sum of their integrals against the predictor curves. Profiling out $L$ yields a penalty on the singular values of the coefficient operator. Related spectral penalties have been studied in matrix estimation by \citet{AMP2010}. In the present setting, the number of nonzero singular values determines the minimum number of functional directions needed to represent all the coefficient functions.

The unsquared Frobenius penalty on $L$ induces the Schatten $4/3$ norm of the coefficient operator, and the squared Frobenius penalty induces its $4/3$ power. Adding a trace term to the squared penalty gives the matrix elastic net, whose proximal map can set singular values to zero. All three fits use a common finite representation and algorithm.

With suitable deterministic tuning, all three estimators attain the minimax rate $n^{-b/(b+1)}$ in probability for squared prediction loss on a fixed RKHS ball when the integrated predictor covariance has eigenvalues of order $j^{-b}$ and the stated moment bounds hold. For coefficient loss in $L^2$, injectivity suffices for consistency, but a polynomial rate requires quantitative control of the relation between the covariance and the RKHS inclusion. For the matrix elastic net, a source condition on a penalty subgradient yields faster rates on a smaller class.

In finite dimensional matrix estimation, low rank reduces the number of free parameters and can improve estimation rates \citep{NW2011}. In functional regression, however, even a single direction is an unknown function, and the tangent space at a nonzero coefficient operator can be infinite dimensional. We measure its statistical complexity through the effective dimension of the covariance restricted to that space.

\citet{Bach2008} established conditions for consistent rank recovery in finite dimensional matrix regression with a trace norm penalty.
In functional regression, rank recovery is also an inverse problem. A rank-one coefficient of fixed norm can lie in a direction of arbitrarily small predictor variance. We construct a fixed Gaussian design for which any deterministic tuning of the matrix elastic net that consistently selects zero at the null precludes uniformly optimal prediction on the full rank-one ball. Under columnwise covariance, a margin on the observable signal and stronger tuning suffice for consistent rank recovery.

A prespecified linear contrast may be estimable at the parametric rate even when the coefficient span is unknown. \citet{SC2015} developed inference for the regression mean in generalized functional linear models, and \citet{FHV2017} studied bias correction for confidence intervals in linear inverse problems. We construct a bias corrected estimator using cross fitting and a regularized estimate of the Riesz score. For a fixed joint law of the predictors and errors and a fixed regular target, the resulting intervals have asymptotically correct coverage uniformly over the coefficient ball, including sequences along which rank changes. In the Gaussian model, the information bound for regular asymptotically linear estimators is the same as in the unrestricted model even if local alternatives can increase the rank by at most one.

Sections~\ref{sec:merged_estimation} and~\ref{sec:merged_computation} derive the estimators and their computation.
Sections~\ref{sec:merged_asymptotic} and~\ref{sec:structured_estimation} give the estimation bounds, followed by rank selection in Section~\ref{sec:rank_analysis} and inference in Section~\ref{sec:linear_inference}.
Section~\ref{sec:simulation} compares prediction and coefficient error under four coefficient structures.
Section~\ref{sec:applications} illustrates the method with acetone measurements and next-afternoon ozone forecasts.
We return to the interpretation of a fitted coefficient span in Section~\ref{sec:discussion}.

\section{Estimation procedure}
\label{sec:merged_estimation}
We observe independent copies $(\mathbf X_i,Y_i)$, $i=1,\ldots,n$, where $Y_i$ is a scalar response and $\mathbf X_i=(X_{i1},\ldots,X_{im})'$ consists of $m$ functional predictors defined on $T=[0,1]$.
For $\beta=(\beta_1,\ldots,\beta_m)'$, define the functional linear predictor by $\langle\mathbf X,\beta\rangle_2=\sum_{p=1}^m\int_T X_p(t)\beta_p(t)\,dt$.
We consider the regression model
\begin{equation}\label{eq:mr_model}
Y=\alpha_0+\langle\mathbf X,\beta_0\rangle_2+\varepsilon,
\end{equation}
where $\mathbb E(\varepsilon\mid\mathbf X)=0$, $\mathbb E\varepsilon^2<\infty$, and $\mathbb E\|\mathbf X\|_2^2<\infty$, with $\|\mathbf X\|_2^2=\sum_{p=1}^m\int_T X_p(t)^2\,dt$.

Let $K$ be a fixed continuous, symmetric, positive semidefinite kernel on $T\times T$, and let $\mathcal H_K$ denote its reproducing kernel Hilbert space (RKHS), equipped with the inner product $\langle\cdot,\cdot\rangle_K$ and norm $\|f\|_K^2=\langle f,f\rangle_K$.
The reproducing property is $f(t)=\langle f,K(t,\cdot)\rangle_K$ for every $f\in\mathcal H_K$ and $t\in T$.
We define the product Hilbert space $\mathcal H=\mathcal H_K^m$, consisting of vectors $\beta=(\beta_1,\ldots,\beta_m)'$ with $\beta_p\in\mathcal H_K$ for $p=1,\ldots,m$, and equip it with the inner product $\langle\beta,\eta\rangle_{\mathcal H}=\sum_{p=1}^m\langle\beta_p,\eta_p\rangle_K$ and norm $\|\beta\|_{\mathcal H}^2=\sum_{p=1}^m\|\beta_p\|_K^2$.
We assume $\beta_0\in\mathcal H$ and keep $m$ fixed throughout the asymptotic analysis.

Throughout, $\|\cdot\|_F$ and $\operatorname{Tr}$ denote the Frobenius norm and matrix trace, $L\succeq0$ means symmetric positive semidefinite, and $L^\dagger$ is the Moore--Penrose inverse.
The adjoint of an operator is denoted by $^*$, and $'$ denotes matrix transpose.
For an operator $B$ with finite dimensional domain, let $s_j(B)$ denote its $j$th singular value, the square root of the $j$th eigenvalue of $B^*B$.
We order the eigenvalues nonincreasingly, count multiplicities, and pad the sequence of singular values with zeros when necessary.
The subscript $S_p$ denotes the Schatten class of order $p$, whose norm is $\|B\|_{S_p}=(\sum_j s_j(B)^p)^{1/p}$ for $1\leq p<\infty$.
Its cases $p=1$ and $p=2$ are the nuclear norm $\|B\|_*=\|B\|_{S_1}$ and the Hilbert--Schmidt norm $\|B\|_{\mathrm{HS}}=\|B\|_{S_2}$, respectively.
The operator norm $\|B\|_{\mathrm{op}}=s_1(B)$ is the largest singular value.

Continuity of $K$ on the compact domain makes inclusion $\iota:\mathcal H\to L^2(T;\mathbb R^m)$ bounded, injective and compact.
Write $\iota_K:\mathcal H_K\to L^2(T)$ for scalar inclusion.
The adjoint of product inclusion has components $(\iota^*\mathbf x)_p(t)=\int_T K(t,s)x_p(s)\,ds$.
Define $\mathcal K_I=\iota\iota^*$ on $L^2(T;\mathbb R^m)$ and $\mathcal T=\iota^*\iota$ on $\mathcal H$.
The operator $\mathcal K_I$ is the integral operator with kernel $K(s,t)I_m$.
It is trace class, with $\operatorname{Tr}(\mathcal K_I)=m\int_T K(t,t)\,dt$.
The properties of the inclusion and adjoint operators, together with the spectral representation and trace identity for the associated kernel integral operator, are established in Appendix~\ref{section3}.

To regularize the coefficient functions jointly, let $L\succeq0$ be an $m\times m$ matrix and take the matrix-valued kernel $\mathbf K_L(s,t)=K(s,t)L$.
It defines an RKHS of $\mathbb R^m$-valued functions (Appendix~\ref{section3}).
The $p$th coordinate of the vector-valued function $\beta$ is the slope function $\beta_p$ paired with $X_p$ in \eqref{eq:mr_model}.
We estimate $L$ jointly with $\beta$ by penalized least squares.

The coefficient operator $B_\beta:\mathbb R^m\to\mathcal H_K$ maps $v$ to the linear combination $B_\beta v=\sum_{p=1}^m v_p\beta_p$.
Its Gram matrix $W_\beta=B_\beta^*B_\beta$ has entries $(W_\beta)_{pq}=\langle\beta_p,\beta_q\rangle_K$.
Thus the eigenvalues of $W_\beta$ are $s_j(B_\beta)^2$.
\begin{remark}\label{rem:rank_support}
The rank of $B_\beta$ is the dimension of the span of its coefficient functions, whereas predictor support is defined by $S(\beta)=\{p:\beta_p\ne0\}$. For nonzero $f\in\mathcal H_K$ and $v\in\mathbb R^m$ with every entry nonzero, the operator $Bw=f\langle v,w\rangle$, $w\in\mathbb R^m$, has rank one although all its columns are nonzero. Moreover, each profiled penalty considered below depends only on the singular values of $B$, so $P(BQ)=P(B)$ for every orthogonal $m\times m$ matrix $Q$. Consequently, the penalty promotes low-rank structure rather than sparsity in the original predictor coordinates. This invariance applies only to the penalty, since an orthogonal transformation of the coefficient operator need not preserve the fitted loss when the predictors remain fixed. The rank guarantees established below therefore differ from the predictor selection results of \citet{L2013} and \citet{FJR2015}. They concern the dimension of the span of the coefficient functions, not the rank of the scalar-valued regression functional, which is automatically at most one.
\end{remark}
We now derive the penalties induced by minimizing the joint regularization criterion over the structure matrix $L$.
First suppose $L$ is positive definite and write $L=\sum_{j=1}^m l_j u_j u_j'$ in an orthonormal eigenbasis.
In these coordinates the kernel $K(s,t)L$ acts separately on each coefficient $b_j=B_\beta u_j$.
The scalar kernel of the $j$th component is $l_jK$.
Scaling the kernel by $l_j>0$ divides its squared RKHS norm by $l_j$, as follows directly from the reproducing property.
The squared norm in the joint RKHS is therefore
\[
\|\beta\|_{\mathcal H(\mathbf K_L)}^2
=\sum_{j=1}^m\frac{\|b_j\|_K^2}{l_j}
=\operatorname{Tr}(L^{-1}W_\beta).
\]
In particular, $L=I_m$ gives the ordinary product space penalty $\sum_{p=1}^m\|\beta_p\|_K^2$.

When $l_j=0$, the corresponding scalar kernel is zero and its RKHS contains only the zero function.
Thus $\beta$ belongs to the RKHS of $\mathbf K_L$ precisely when $B_\beta u_j=0$ in every such direction.
Since $v'W_\beta v=\|B_\beta v\|_K^2$, this is equivalent to $\ker L\subseteq\ker W_\beta$, or, equivalently, $\operatorname{Ran}(W_\beta)\subseteq\operatorname{Ran}(L)$.
On this domain the squared norm is the sum of $\|b_j\|_K^2/l_j$ over $l_j>0$.
Extending it to the fixed coefficient space $\mathcal H$ gives
\[
J(\beta,L)=
\begin{cases}
\operatorname{Tr}(L^\dagger W_\beta),&
\operatorname{Ran}(W_\beta)\subseteq\operatorname{Ran}(L),\\
+\infty,&\text{otherwise}.
\end{cases}
\]
The range condition matters because the pseudoinverse alone assigns zero weight to a coefficient in a null direction of $L$.
For example, $L=0$ allows only $\beta=0$, with $J(0,0)=0$.
All positive fractional powers of $L$ used below vanish on its null space.

Write $\widetilde{\mathbf X}_i=\mathbf X_i-\overline{\mathbf X}$ and $\widetilde Y_i=Y_i-\overline Y$.
The centered squared loss is
\[
\ell_n(\beta)=\frac1n\sum \limits_{i=1}^n
\{\widetilde Y_i-\langle\widetilde{\mathbf X}_i,\beta\rangle_2\}^2.
\]
We study the joint criterion
\begin{equation}
\label{eq:mr_joint}
\min_{\beta\in\mathcal H,\,L\succeq0}
\{\ell_n(\beta)+\lambda J(\beta,L)+G(L)\},\qquad\lambda>0.
\end{equation}
We consider two choices for $G$.
The first is the unsquared Frobenius penalty $G(L)=\gamma\|L\|_F$ with $\gamma>0$.
The second is the matrix elastic net penalty $G(L)=\gamma_F\|L\|_F^2+\gamma_T\operatorname{Tr}(L)$ with $\gamma_F>0$ and $\gamma_T\geq0$.
At $\gamma_T=0$ this reduces to the squared Frobenius penalty.
For $\gamma_T>0$ its trace term penalizes the sum of the eigenvalues of $L$, which equals its nuclear norm on the positive semidefinite cone.

Centering profiles out the unpenalized intercept.
Given the fitted coefficient $\widehat\beta$, the intercept is
\begin{equation}\label{eq:mr_intercept}
\widehat\alpha=\overline Y-\langle\overline{\mathbf X},\widehat\beta\rangle_2.
\end{equation}
The fitted response at $\mathbf x$ is then $\widehat\eta(\mathbf x)=\widehat\alpha+\langle\mathbf x,\widehat\beta\rangle_2$.

We use the following feature notation throughout.
Let $z_{ip}^{\mathrm{raw}}=\iota_K^*X_{ip}$ and let $Z_i:\mathbb R^m\to\mathcal H_K$ have these functions as columns.
Set $\widetilde Z_i=Z_i-\overline Z$.
The design map has components $(\mathcal D_n B)_i=\langle\widetilde Z_i,B\rangle_{\mathrm{HS}}$, where $\langle B,C\rangle_{\mathrm{HS}}=\operatorname{Tr}(B^*C)$.
On $\mathbb R^n$ we use the empirical norm $\|v\|_n^2=n^{-1}\sum_i v_i^2$.
The centered noise operator is $N_n=n^{-1}\sum_i\varepsilon_i\widetilde Z_i$.
The correspondence $\beta\leftrightarrow B_\beta$ is an isometry between $\mathcal H$ and the Hilbert space of operators from $\mathbb R^m$ to $\mathcal H_K$ with Hilbert--Schmidt norm.
Under this identification we use $B_0=B_{\beta_0}$, and population covariance operators on $\mathcal H$ act on coefficient operators.
The centered model is $\widetilde Y=\mathcal D_n B_0+\widetilde\varepsilon$.

\begin{proposition}\label{prop:mr_existence}
For every finite sample and either choice of $G$, criterion
\eqref{eq:mr_joint} has a unique minimizer.
\end{proposition}

Eliminating $L$ gives penalties that depend on $\beta$ through $s_j=s_j(B_\beta)$.
Write $\Omega(\beta)=\sum_j s_j^{4/3}$ and $P_F(\beta)=\Omega(\beta)^{3/4}=\|B_\beta\|_{S_{4/3}}$.
For $u\geq0$ set $l_u(0)=0$ and, for $w>0$, let $l_u(w)$ be the unique positive root of
\begin{equation}\label{eq:mr_cubic}
l^3+\tfrac32u l^2=w.
\end{equation}
Define $\Psi_u(\beta)=\sum_j h_u(s_j)$, where the scalar penalty is
\begin{equation}\label{eq:mr_h}
h_u(s)=\inf_{l\geq0}\left\{\frac{2s^2}{3l}+\frac{l^2}{3}+ul\right\}
=l_u(s^2)^2+2u l_u(s^2).
\end{equation}
Here $s\geq0$, $0/0=0$, and a positive numerator divided by zero has value $+\infty$.
At $u=0$, \eqref{eq:mr_cubic} gives $l_0(w)=w^{1/3}$, and \eqref{eq:mr_h} reduces to $h_0(s)=s^{4/3}$, so $\Psi_0=\Omega$.

\begin{proposition}\label{prop:mr_elimination}
The coefficient estimate in \eqref{eq:mr_joint} uniquely minimizes
\begin{equation}
\label{eq:mr_coefficient_estimator}
F_{n,\mu}(\beta)=\ell_n(\beta)+\mu P(\beta).
\end{equation}
For the unsquared Frobenius penalty, $P=P_F$ and
$\mu=2\sqrt{\lambda\gamma}$. With $a=\sqrt{\lambda/\gamma}$, the
minimizing matrix is
\[
L_*(\beta)=a\{\operatorname{Tr}(W_\beta^{2/3})\}^{1/4}W_\beta^{1/3}.
\]
For the matrix elastic net family, $P=\Psi_u$ with
$\mu=3\lambda^{2/3}\gamma_F^{1/3}/2^{2/3}$,
$a=(\lambda/(2\gamma_F))^{1/3}$, and $u=\gamma_Ta/\mu$.
If $W_\beta=U\operatorname{diag}(w_j)U'$, the unique minimizing matrix is
$L_*(\beta)=aU\operatorname{diag}\{l_u(w_j)\}U'$.
In both families $L_*(0)=0$ and
$\operatorname{rank}L_*(\beta)=\operatorname{rank}B_\beta$.
\end{proposition}

The scale $a$ affects the reported matrix but not the fitted coefficient.
We fix $a=1$ henceforth.
The original weights are recovered from the following identities.
\[
\begin{gathered}
(\lambda,\gamma)=(\mu a/2,\mu/(2a))
\quad\text{for }P_F,\\[3pt]
(\lambda,\gamma_F,\gamma_T)
=(2\mu a/3,\mu/(3a^2),\mu u/a)
\quad\text{for }\Psi_u.
\end{gathered}
\]
The squared Frobenius penalty is recovered from the matrix elastic net family by setting $\gamma_T=0$, equivalently $u=0$.
It is therefore included in this family rather than treated as a separate regularization method.

\begin{proposition}\label{prop:mr_geometry}
The induced penalties are convex, norm-continuous and weakly lower
semicontinuous. Their bounds are
\begin{equation*}
\|\beta\|_{\mathcal H}\leq P_F(\beta)\leq m^{1/4}\|\beta\|_{\mathcal H}
\end{equation*}
and
\begin{equation*}
\|\beta\|_{\mathcal H}^{4/3}\leq\Psi_u(\beta)
\leq m^{1/3}\|\beta\|_{\mathcal H}^{4/3}
+u m^{2/3}\|\beta\|_{\mathcal H}^{2/3}.
\end{equation*}
For $s>0$, $h_u'(s)=4s/\{3l_u(s^2)\}$ and
$h_u''(s)=4/[9\{l_u(s^2)+u\}]>0$. Moreover,
\begin{equation}
\begin{aligned}
&h_u'(0+)=2\sqrt{2u/3}, \\
&
\lim_{s\to\infty}h_u(s)/s^{4/3}=1.
\end{aligned}
\label{eq:mr_h_limits}
\end{equation}
\end{proposition}

\begin{proposition}
\label{prop:mr_concentration}
Let $B:\mathbb R^m\to\mathcal H_K$ satisfy
$\|B\|_{\mathrm{HS}}=S>0$ and $\operatorname{rank}(B)\leq r\leq m$.
For every $u\geq0$,
\begin{align}
S&\leq P_F(B)\leq r^{1/4}S,\label{eq:mr_concentration_pf} \\
h_u(S)&\leq\Psi_u(B)\leq r h_u(S/\sqrt r).
 \label{eq:mr_concentration_psi}
\end{align}
In each display, equality on the left holds precisely when $B$ has
rank one. Equality on the right holds precisely when $B$ has rank
$r$ and its nonzero singular values are all $S/\sqrt r$.
In particular, at $u=0$,
\[
S^{4/3}\leq\Omega(B)\leq r^{1/3}S^{4/3}.
\]
Moreover, suppose that $s_{j_1}(B)\geq s_{j_2}(B)>0$ for distinct indices $j_1,j_2$. Replacing these singular values by $\sqrt{s_{j_1}(B)^2+\delta}$ and $\sqrt{s_{j_2}(B)^2-\delta}$, respectively, for any $0<\delta\leq s_{j_2}(B)^2$, while leaving the remaining singular values unchanged, strictly decreases both $P_F$ and $\Psi_u$.
\end{proposition}
At a fixed Hilbert--Schmidt norm, both penalties decrease when squared singular value mass is transferred from a smaller positive singular value to a larger one (Proposition~\ref{prop:mr_concentration}).
This preference concerns concentration in shared directions, not which predictors are active.
Rank alone does not order arbitrary coefficients by their penalties, nor does the proposition guarantee exact rank recovery or smaller prediction error.
The bias term in Theorem~\ref{thm:lc_oracle} makes one statistical consequence of this concentration explicit.

For example, let $m=2$ and let $\varphi_1,\varphi_2\in\mathcal H_K$ be orthonormal.
Consider the coefficient pairs $(\varphi_1,\varphi_1)$ and $(\varphi_1,\varphi_2)$.
Both have squared RKHS norm $2$ and both predictors are active, but their coefficient operators have ranks one and two, respectively.
Their squared Frobenius induced penalties are $2^{2/3}$ and $2$, while their unsquared Frobenius induced penalties are $\sqrt{2}$ and $2^{3/4}$.
For the matrix elastic net family, the corresponding induced penalties are $h_u(\sqrt{2})$ and $2h_u(1)$, with the former strictly smaller for every $u\geq0$.
Thus, all the induced penalties assign a smaller value to the rank-one coefficient operator, favoring shared functional directions without requiring any coefficient function to vanish.

\begin{remark}
For $u>0$, the positive right derivative $h_u'(0+)$ in \eqref{eq:mr_h_limits} yields singular value thresholding in the proximal update below, but does not by itself establish rank selection consistency.
The optimization imposes no explicit rank constraint on $L\succeq0$, while compatibility with $\beta$ is enforced through the range condition in $J(\beta,L)$.
The regression model does not identify an intrinsic coupling matrix $L_0$, since $L_*(\beta)$ depends on the chosen penalty and its scale.
\end{remark}

\label{subsec:tp_calibration}

For the matrix elastic net estimator with $\gamma_F,\gamma_T>0$, set $\vartheta=2\sqrt{\lambda\gamma_T}$ and $\kappa=\lambda\gamma_F/\gamma_T$.
The induced scalar penalty has right derivative $\vartheta$ at zero, and its second derivative tends to $2\kappa$ as the singular value decreases to zero.
These parameters separate the singular value threshold from local curvature while leaving the estimator unchanged.
The induced penalty differs from the usual elastic net on coefficient singular values.

\begin{proposition}\label{prop:tp_penalty}
For $B:\mathbb R^m\to\mathcal H_K$, the profiled penalty is
\begin{align}
\label{eq:tp_penalty}
 \mathcal P_{\vartheta,\kappa}(B)
 &=\inf_{M\succeq0}
 \left\{\frac{\vartheta}{2}
 \big[\operatorname{Tr}(M^\dagger B^*B)+\operatorname{Tr}(M)\big]
       +\kappa\|M\|_F^2\right\} \\
&=\sum_{j=1}^m p_{\vartheta,\kappa}(s_j(B)).\notag
\end{align}
The inverse term uses the usual range condition, with value $+\infty$
when that condition fails. Set $t(0)=0$. For $s>0$, let $t(s)>0$ solve
\begin{equation}\label{eq:tp_root}
t(s)^2+\frac{4\kappa}{\vartheta}t(s)^3=s^2.
\end{equation}
Then
\begin{align}
\label{eq:tp_scalar}
p_{\vartheta,\kappa}(s)
&=\inf_{t\geq0}\left\{\frac{\vartheta}{2}(s^2/t+t)+\kappa t^2\right\}
=\vartheta t(s)+3\kappa t(s)^2,\\
p_{\vartheta,\kappa}'(0+)
&=\vartheta,\notag\\
p_{\vartheta,\kappa}''(s)
&=\frac{2\kappa}{1+6\kappa t(s)/\vartheta},
\qquad s>0.\notag
\end{align}
At zero the conventions are $p(0)=0$ and $0/0=0$.
The relation to the parameterization in Proposition~\ref{prop:mr_elimination} is
\begin{equation}
\begin{aligned}
&\mathcal P_{\vartheta,\kappa}=\mu\Psi_u, \\
&
 \mu=\frac{3}{2^{4/3}}\vartheta^{2/3}\kappa^{1/3}, \\
&
 u=\left(\frac{\vartheta^2}{54\kappa^2}\right)^{1/3}.
\end{aligned}
\label{eq:tp_conversion}
\end{equation}
\end{proposition}

\begin{proposition}
\label{prop:tp_approximation}
For every $B$,
\begin{equation}
\label{eq:tp_bounds}
 \vartheta\|B\|_*
 \leq\mathcal P_{\vartheta,\kappa}(B)
 \leq\vartheta\|B\|_*+\kappa\|B\|_{\mathrm{HS}}^2.
\end{equation}
More precisely,
\begin{align*}
&0\leq\vartheta\|B\|_*+\kappa\|B\|_{\mathrm{HS}}^2
       -\mathcal P_{\vartheta,\kappa}(B)
 \leq\frac{2\kappa^2}{\vartheta}\sum_j s_j(B)^3.
\end{align*}
Consequently, on $\|B\|_{\mathrm{op}}\leq R$, the right side is
at most $2\kappa^2R\|B\|_{\mathrm{HS}}^2/\vartheta$.
Thus, if \(\kappa R/\vartheta\to0\), the approximation error is negligible relative to the quadratic term, uniformly over this ball.
\end{proposition}

The following lemma characterizes the subdifferential of $\mathcal P_{\vartheta,\kappa}$ and establishes strong monotonicity of its subdifferential on operator norm balls.
These properties depend only on the penalty, without imposing conditions on the functional design, and will be used in the source dependent estimation bounds and rank selection analysis.

\begin{lemma}
\label{lem:rc_geometry}
Let $\vartheta,\kappa>0$. If $B=U\operatorname{diag}(s_j)V^*$
is a reduced singular value decomposition with $s_j>0$, every
$G\in\partial\mathcal P(B)$ has the form
\begin{equation}\label{eq:rc_subgradient}
G=U\operatorname{diag}\{p'_{\vartheta,\kappa}(s_j)\}V^*+\vartheta W,
\end{equation}
where $U^*W=0$, $WV=0$, and $\|W\|_{\mathrm{op}}\leq1$.
Consequently at least $\operatorname{rank}(B)$ singular values of
$G$ are at least $\vartheta$.
For $R>0$ put
\begin{equation}
\label{eq:rc_curvature}
 k_R=\frac{2\kappa}{1+6\kappa R/\vartheta}.
\end{equation}
For any $B,C$ of operator norm at most $R$, and any
$G_B\in\partial\mathcal P(B)$ and $G_C\in\partial\mathcal P(C)$,
\begin{equation}
\label{eq:rc_monotonicity}
 \langle G_B-G_C,B-C\rangle_{\mathrm{HS}}
                   \geq k_R\|B-C\|_{\mathrm{HS}}^2.
\end{equation}
\end{lemma}

\section{Computation}
\label{sec:merged_computation}
The profiled penalties admit an exact finite dimensional representation.
We first establish this reduction by projecting the coefficient functions onto the span of the observed feature functions.
We then derive the proximal updates for both penalties and develop a primal-dual gap stopping criterion that provides a guaranteed bound on the optimization error.

For each observation and predictor, define the feature $z_{ip}(t)=\int_T K(t,s)\widetilde X_{ip}(s)\,ds$ in $\mathcal H_K$.
Let $V=\operatorname{span}\{z_{ip}:i\leq n,\ p\leq m\}$.
By Theorem~\ref{LKproperty}, $\langle z_{ip},f\rangle_K=\int_T\widetilde X_{ip}(s)f(s)\,ds$.
Since $\sum \limits_{i=1}^n z_{ip}=0$, it follows that $d=\dim V\leq m(n-1)$.

\begin{proposition}\label{prop:mr_representer}
For either induced penalty, every component of $\widehat\beta$ lies in $V$. If $\{\psi_k\}_{k=1}^d$ is an orthonormal basis of $V$ and
$\beta_p=\sum_k B_{kp}\psi_k$, the coefficient problem reduces to minimizing the following objective over $B\in\mathbb R^{d\times m}$:
\[
F(B)=\frac1n\|\mathbf y-\mathscr D B\|^2+\mu P(B),
\]
where $\mathbf y=(\widetilde Y_i)_i$,
$(\mathscr D B)_i=\sum_{k,p}\langle z_{ip},\psi_k\rangle_K B_{kp}$,
and $P(B)$ is the same function of singular values as $P(\beta)$.
In these coordinates $W_\beta=B'B$ and $\|\beta\|_{\mathcal H}=\|B\|_F$.
\end{proposition}

An orthonormal basis of $V$ can be constructed from the Gram matrix of the feature functions.
Define the $nm\times nm$ matrix $Q$ with entries
\[
Q_{(i,p),(j,q)}=\int_T\int_T\widetilde X_{ip}(s)K(s,t)\widetilde X_{jq}(t)\,ds\,dt.
\]
Let $d=\operatorname{rank}(Q)=\dim V$ and write $Q=R_d\Lambda_dR_d'$, where $\Lambda_d$ contains the strictly positive eigenvalues of $Q$ and the columns of $R_d$ are the corresponding orthonormal eigenvectors.
For $k=1,\ldots,d$, define
\[
\psi_k=\Lambda_{d,kk}^{-1/2}\sum_{i=1}^n\sum_{p=1}^m(R_d)_{(i,p),k}z_{ip}.
\]
These functions form an orthonormal basis of $V$, and their feature coordinates satisfy
\[
\langle z_{ip},\psi_k\rangle_K=\Lambda_{d,kk}^{1/2}(R_d)_{(i,p),k}.
\]
Thus the finite dimensional representation is exact, with only the zero eigenvalues of $Q$ omitted.
If $d=0$, all centered feature functions vanish, so the centered loss does not depend on $\beta$.
The unique minimizer is then $\widehat\beta=0$, with $\widehat L=0$ and $\widehat\alpha=\overline Y$.
In the following, we assume $d>0$.

For $\tau>0$ and $Z\in\mathbb R^{d\times m}$, define the proximal operator
\[
\operatorname{prox}_{\tau P}(Z)=\arg\min_{B\in\mathbb R^{d\times m}}\left\{\frac12\|B-Z\|_F^2+\tau P(B)\right\}.
\]
Since both induced penalties depend only on the singular values, von Neumann's trace inequality implies that the proximal minimizer shares left and right singular vectors with $Z$.
The following proposition gives the resulting singular value updates.

\begin{proposition}\label{prop:mr_prox}
Let $Z=U\operatorname{diag}(z_j)V'$ be a thin SVD, $z_j\geq0$.
For $P=\Psi_u$, put $c_\tau=4\tau/3$ and $c_u=2\sqrt{2u/3}$.
Then $\operatorname{prox}_{\tau\Psi_u}(Z)=U\operatorname{diag}(b_j)V'$,
where
\begin{equation}
\begin{aligned}
&b_j=\begin{cases}
0,&z_j\leq\tau c_u,\\
z_jr_j/(r_j+c_\tau),&z_j>\tau c_u,
\end{cases}
 \\
&
(r_j+c_\tau)^2(r_j+3u/2)=z_j^2.
\end{aligned}
\label{eq:mr_prox_psi}
\end{equation}

For each $j$ satisfying $z_j>\tau c_u$, the equation defining $r_j$ has a unique positive root in $(0,z_j^{2/3})$.
For $P=P_F$, the proximal map is zero when $\|Z\|_{S_4}\leq\tau$.
Otherwise it equals $U\operatorname{diag}(z_j-x_j)V'$, where
\begin{equation}
\begin{aligned}
&x_j+4\nu x_j^3=z_j,\qquad x_j\geq0, \\
&
\sum_jx_j^4=\tau^4,
\end{aligned}
\label{eq:mr_prox_pf}
\end{equation}
and the outer multiplier $\nu>0$ is unique.
\end{proposition}

For $u=0$, the proximal map for $\Psi_0$ preserves every positive input singular value, whereas for $u>0$, singular values below the threshold $\tau c_u$ are set to zero.
The behavior of $P_F$ is different.
Its proximal map returns zero when $\|Z\|_{S_4}\leq\tau$, but otherwise preserves every positive input singular value.
Thus the unsquared Frobenius penalty on $L$ leads to a global threshold, rather than the individual soft thresholding associated with the nuclear norm.

Let $f(B)=n^{-1}\|\mathbf y-\mathscr DB\|^2$.
Its gradient is $\nabla f(B)=2\mathscr D^*(\mathscr DB-\mathbf y)/n$, which is Lipschitz continuous with constant $L_f=2\|\mathscr D\|_{\mathrm{op}}^2/n$.
Here the adjoint $\mathscr D^*$ and the operator norm are defined using the Frobenius inner product on $\mathbb R^{d\times m}$ and the Euclidean inner product on $\mathbb R^n$.

We use the proximal gradient method described by \citet{PB2014} to minimize the finite dimensional objective for either penalty.
A primal dual gap provides a computable upper bound on objective suboptimality and serves as the stopping criterion.

For a convex penalty $P$, its Fenchel conjugate is defined by $P^*(C)=\sup_B\{\langle C,B\rangle_F-P(B)\}$, where the supremum is over $B\in\mathbb R^{d\times m}$.
The conjugates of the two induced penalties are given below:
\begin{equation}
P_F^*(C)=\begin{cases}0,&\|C\|_{S_4}\leq1,\\+\infty,&\text{otherwise}\end{cases}
\label{eq:mr_conjugates1}
\end{equation}
and
\begin{equation}
\Psi_u^*(C)=\frac34\sum_j\left(\frac{3s_j(C)^2}{8}-u\right)_+^2.
\label{eq:mr_conjugates2}
\end{equation}
For a dual vector $v$, the gap is $\operatorname{Gap}(B,v)=F(B)-D(v)$, where the dual objective is
\begin{equation}\label{eq:mr_dual}
D(v)=\mathbf y'v-\frac n4\|v\|^2-\mu P^*(\mathscr D^*v/\mu).
\end{equation}
For $\Psi_u$ any $v$ is admissible.
To meet the constraint in \eqref{eq:mr_conjugates1} for $P_F$, use $v=a_vv_0$, where $v_0=2(\mathbf y-\mathscr DB)/n$ and $a_v=\min\{1,\mu/\|\mathscr D^*v_0\|_{S_4}\}$, with $a_v=1$ when its denominator is zero.

Algorithm~\ref{alg:mr_fit} combines the finite dimensional representation in Proposition~\ref{prop:mr_representer} with the proximal updates in Proposition~\ref{prop:mr_prox}.
Each iteration takes a gradient step for the squared loss, applies the proximal map of the selected penalty, and evaluates the primal dual gap using a residual-based dual vector.
When this gap is at most $\Delta$, the objective value of the computed solution is within $\Delta$ of the minimum.
Proposition~\ref{prop:mr_algorithm} establishes convergence and justifies this stopping criterion.

\begin{algorithm}[H]
\caption{Proximal estimation with certified objective accuracy}
\label{alg:mr_fit}
\begin{enumerate}
\item Input the observed data, kernel $K$, penalty $P=P_F$ or $P=\Psi_u$, regularization parameter $\mu>0$, and tolerance $\Delta>0$. Center the data and construct $Q$, its positive spectral decomposition, and the design map $\mathscr D$. If $d=0$, return $(\widehat\beta,\widehat L,\widehat\alpha)=(0,0,\overline Y)$.

\item Set $B^{(0)}=0$ and choose a step size $0<t\leq1/L_f$, for example $t=1/(1+L_f)$.

\item For $k=0,1,\ldots$, compute $Z^{(k)}=B^{(k)}-t\nabla f(B^{(k)})$ and $B^{(k+1)}=\operatorname{prox}_{t\mu P}(Z^{(k)})$ using Proposition~\ref{prop:mr_prox}.

\item Compute the residual dual vector $v_0=2(\mathbf y-\mathscr DB^{(k+1)})/n$. If $P=P_F$, set $v=a_vv_0$, where $a_v=\min\{1,\mu/\|\mathscr D^*v_0\|_{S_4}\}$, taking $a_v=1$ when the denominator is zero. If $P=\Psi_u$, set $v=v_0$. Stop when $\operatorname{Gap}(B^{(k+1)},v)\leq\Delta$.

\item Set $\widehat B=B^{(k+1)}$ and recover $\widehat\beta_p=\sum_{j=1}^d\widehat B_{jp}\psi_j$, $p=1,\ldots,m$. Obtain $\widehat L=L_*(\widehat\beta)$ from Proposition~\ref{prop:mr_elimination} and compute $\widehat\alpha$ using \eqref{eq:mr_intercept}. Return $(\widehat\beta,\widehat L,\widehat\alpha)$.
\end{enumerate}
\end{algorithm}

\begin{proposition}\label{prop:mr_algorithm}
Suppose $L_f>0$ and the proximal updates are computed exactly with $0<t\leq1/L_f$. Then the iterates converge to the unique minimizer $B_*$, and
\begin{equation}\label{eq:mr_algorithm_rate}
F(B^{(k)})-F(B_*)\leq\frac{\|B^{(0)}-B_*\|_F^2}{2tk},\qquad k\geq1.
\end{equation}
For every admissible dual vector $v$, the primal dual gap satisfies $0\leq F(B)-F(B_*)\leq\operatorname{Gap}(B,v)$. The gaps computed using the residual-based dual vectors in Algorithm~\ref{alg:mr_fit} converge to zero. For fixed deterministic tuning parameters, the fitted coefficient functions are measurable functions of the sample.
\end{proposition}

The scalar equations can be solved by monotone root searches.
Proposition~\ref{prop:sr_computation} gives an optimization tolerance sufficient to preserve the faster rates obtained under the source condition.
The theory assumes exact evaluation of the functional integrals.
Errors from numerical quadrature, smoothing noisy curves, or discarding small positive eigenvalues of the Gram matrix must be assessed separately from the optimization error.

In the simulations and both applications, we select the tuning parameters by minimizing the mean squared prediction error over the validation observations.
We tune the penalty strength $\mu$ for each Frobenius estimator and select $\mu$ and the shape parameter $u$ jointly for the matrix elastic net.
Within each split, we use only the training observations to estimate centering constants, penalty scales, and any data-dependent bases.
The simulations use five-fold cross-validation (Section~\ref{subsec:simulation_tuning}), while both applications preserve time order (Section~\ref{sec:applications}).
For acetone, we fit on the first three laboratory batches and validate on the fourth.
For ozone, we validate on successive summers, each time fitting to all earlier summers.
The convergence rates below are established for deterministic tuning sequences.

\noindent\textbf{Software and reproducibility.}
The R package \texttt{spectralMFLR} implements the proposed estimators and is available at \url{https://github.com/behdadmostafaiy/MFLR}.

\section{Asymptotic properties}
\label{sec:merged_asymptotic}
This section studies the statistical properties of the proposed estimators.
We establish a unified prediction error bound for both regularization families, derive coefficient estimation rates under explicit operator comparison conditions, and obtain matching lower bounds for the parameter classes and losses considered.

\subsection{Statistical geometry and assumptions}
Write $\mathbf X^c=\mathbf X-\mathbb E\mathbf X$ and let $\mathcal C f=\mathbb E\{\mathbf X^c\langle\mathbf X^c,f\rangle_2\}$ be the predictor covariance on $L^2$.
The covariance of the RKHS feature $z=\iota^*\mathbf X^c$ is
\[
\mathcal A=\mathbb E(z\otimes z)=\iota^*\mathcal C\iota.
\]
Here $(u\otimes v)f=u\langle v,f\rangle_{\mathcal H}$.
Then $\|f\|_2^2=\langle f,\mathcal Tf\rangle_{\mathcal H}$ and
\[
\|f\|_{\mathcal C}^2:=\mathbb E\langle\mathbf X^c,f\rangle_2^2
=\|\mathcal A^{1/2}f\|_{\mathcal H}^2.
\]
This prediction seminorm equals excess population squared risk after profiling out the intercept.
The positive spectra of $\mathcal A$, $\mathcal C^{1/2}\mathcal K_I\mathcal C^{1/2}$ and $\mathcal K_I^{1/2}\mathcal C\mathcal K_I^{1/2}$ coincide with multiplicities, by applying the equality of the positive spectra of $D^*D$ and $DD^*$ to $D=\mathcal C^{1/2}\iota$ and then $D=\mathcal C^{1/2}\mathcal K_I^{1/2}$.
Learning $L$ changes the coefficient penalty on this fixed space.
The population operators remain unchanged and are not replaced by a random fitted kernel.

\begin{assumption}\label{ass:noise}
The conditional noise variance satisfies
$\mathbb E(\varepsilon^2\mid\mathbf X)\leq\sigma^2<\infty$ almost surely.
The conditional mean is zero as in \eqref{eq:mr_model}.
\end{assumption}

\begin{assumption}\label{ass:fourth}
There is a finite constant $M_4$ such that, for every $f\in\mathcal H$,
\[
\mathbb E\langle z,f\rangle_{\mathcal H}^4
\leq M_4\{\mathbb E\langle z,f\rangle_{\mathcal H}^2\}^2.
\]
\end{assumption}

\begin{assumption}\label{ass:radius}
The true coefficient satisfies $\|\beta_0\|_{\mathcal H}\leq R_0<\infty$, where $R_0<\infty$ is a fixed constant.
\end{assumption}

\begin{assumption}\label{ass:spectrum}
The ordered positive eigenvalues of $\mathcal A$, padded with zeros
in the finite rank case, satisfy $\tau_j\leq d_+j^{-b}$ for constants
$d_+>0$ and $b>1$.
\end{assumption}

The assumptions serve different roles in the analysis.
The conditional variance bound controls the noise contribution, while the fourth moment condition controls fluctuations of the empirical covariance.
The RKHS-ball condition bounds the size of the true coefficient and its regularization penalty.
The eigenvalue decay assumption controls the effective dimension and determines the resulting prediction rate.

The number of predictors $m$ and the constants in the preceding assumptions are fixed as $n\to\infty$.
Assumption~\ref{ass:fourth} extends the fourth moment condition (41) of \citet{YC2010} to multiple functional predictors, but requires the inequality only for directions in $\mathcal H$.
If $\iota\mathcal H$ is dense in $L^2(T;\mathbb R^m)$, the restriction is immaterial.
Indeed, approximation in $L^2$, together with $\mathbb E\|\mathbf X\|_2^2<\infty$, gives convergence of the corresponding centered linear functionals in mean square.
Passing to an almost surely convergent subsequence and applying Fatou's lemma extends the fourth moment inequality to every $L^2$ direction, with the same constant $M_4$.
Thus, under this density condition, Assumption~\ref{ass:fourth} is equivalent to its formulation over all $L^2$ directions.
Gaussian functional predictors satisfy the assumption with $M_4=3$.

For $\xi>0$, the effective dimension satisfies
\[
N(\xi)=\operatorname{Tr}\{\mathcal A(\mathcal A+\xi I)^{-1}\}=\sum_{j=1}^{\infty}\frac{\tau_j}{\tau_j+\xi}\leq C_b\xi^{-1/b},
\]
where $C_b=bd_+^{1/b}/(b-1)$.
The bound follows by comparing the series with the integral of $\min\{1,(d_+/\xi)x^{-b}\}$ over $(0,\infty)$.

\begin{proposition}\label{prop:mr_spectral_upper}
Suppose the ordered eigenvalues of $\mathcal K_I$ and $\mathcal C$ satisfy $\rho_j\leq c_Kj^{-2r}$ and $\nu_j\leq c_Xj^{-2s}$, where $r,s>1/2$. Then $\tau_j\leq c_Aj^{-2(r+s)}$ for some finite $c_A$, without requiring $\mathcal K_I$ and $\mathcal C$ to commute. Moreover, under the basic model assumptions, $\sum_j\sqrt{\tau_j}<\infty$ because both operators are trace class. Consequently, an infinite two-sided power law $\tau_j\asymp j^{-b}$ necessarily has $b>2$.
\end{proposition}

Thus $1<b\leq2$ remains admissible as a conservative upper spectral envelope in Assumption~\ref{ass:spectrum}, although an infinite two-sided power law with such an exponent is excluded by Proposition~\ref{prop:mr_spectral_upper}.
The upper prediction bounds require only the spectral envelope, whereas matching lower bounds impose additional conditions, including a corresponding lower spectral bound.

The subsequent results are established under progressively stronger assumptions.
Assumptions~\ref{ass:noise}--\ref{ass:spectrum} yield RKHS-ball prediction rates for all the proposed penalties.
The subgradient source condition \eqref{eq:sr_source} imposes additional restrictions on the signal and yields sharper estimation rates for the matrix elastic net family.
Under suitable calibration, the covariance comparison in \eqref{eq:tv_covariance_comparison} further refines the stochastic dimension while allowing nonseparable predictor dependence.
Exact rank recovery requires a separate analysis involving columnwise covariance, an observable signal margin, and stronger regularization.
These additional conditions are not required for the general RKHS-ball prediction bounds.

Table~\ref{tab:rate_regimes} summarizes the upper prediction rates for fixed $m$ and deterministic tuning parameters.
Although \eqref{eq:tp_conversion} gives an exact correspondence between the penalty parametrizations, the rates in the table rely on different assumptions and calibrations.
Ordinary $L^2$ coefficient estimation rates additionally require the upper operator link \eqref{eq:mr_upper_link}, while matching lower bounds require further model and spectral assumptions.
Optimality over the source class also requires the Gaussian model and the source slack condition of Theorem~\ref{thm:source_minimax}.
In the last three rows, $\vartheta_n\to0$, and we write $d_n=\vartheta_n^2+n^{-1}\vartheta_n^{-1/b}$ and $d_{n,r}=\vartheta_n^2+n^{-1}D_0(\xi_n)$, where $\xi_n\asymp\vartheta_n$.
The four rows correspond, respectively, to Theorem~\ref{thm:shared_prediction_rate}, Theorem~\ref{thm:sr_rates} with Proposition~\ref{prop:sr_computation}, Corollary~\ref{cor:tv_rates}, and Corollary~\ref{cor:sr_joint}.
Only the last row also provides an exact-rank consistency guarantee, which applies to exact minimizers rather than arbitrary approximate solutions.

\begin{table}[tbp]
\centering
\small
\renewcommand{\arraystretch}{1.3}
\setlength{\tabcolsep}{6pt}
\caption{Estimation and selection regimes. The last column gives a sufficient objective gap order for estimation, not a certificate of exact rank.}
\label{tab:rate_regimes}
\begin{tabularx}{\textwidth}{@{}
>{\hsize=1.15\hsize\raggedright\arraybackslash}X
>{\hsize=1.15\hsize\raggedright\arraybackslash}X
>{\hsize=.9\hsize\raggedright\arraybackslash}X
>{\hsize=.8\hsize\raggedright\arraybackslash}X@{}}
\toprule
Signal and design & Calibration & Squared prediction & Objective gap \\
\midrule
RKHS ball under Assumptions~\ref{ass:noise}--\ref{ass:spectrum} &
$\mu_n\asymp n^{-b/(b+1)}$\newline Bounded $u_n$, when applicable &
$O_p(n^{-b/(b+1)})$ & $O_p(\mu_n)$ \\
\addlinespace[7pt]
Source condition with general covariance &
$\kappa_n=c\vartheta_n$\newline $n\vartheta_n^2\to\infty$ &
$O_p(d_n)$ & $O_p(d_n)$ \\
\addlinespace[7pt]
Source condition with covariance comparison &
$\kappa_n=c\vartheta_n$\newline $n\vartheta_n^2\to\infty$ &
$O_p(d_{n,r})$ & $O_p(d_{n,r})$ \\
\addlinespace[7pt]
Source condition, columnwise covariance, and signal margin &
$\kappa_n=c\vartheta_n$\newline $n\vartheta_n^3\to\infty$ &
$O_p(\vartheta_n^2)$ & $O_p(\vartheta_n^2)$ \\
\bottomrule
\end{tabularx}
\end{table}

\subsection{Prediction rates with optimization error}
The prediction analysis applies to any finite, nonnegative, convex, weakly lower semicontinuous penalty $P$ satisfying the following growth bounds.
For fixed constants $a>0$, $Q_0<\infty$, and $1\leq p\leq2$, assume
\begin{equation}\label{eq:shared_penalty_growth}
\begin{aligned}
P(f)&\geq a\|f\|_{\mathcal H}^p,\qquad f\in\mathcal H,\\
\sup_{\|f\|_{\mathcal H}\leq R_0}P(f)&\leq Q_0.
\end{aligned}
\end{equation}
Proposition~\ref{prop:mr_geometry} verifies these bounds for the proposed penalties with $a=1$ and the following choices of $p$ and $Q_0$.
\begin{center}
\begin{tabular}{lcc}
\hline
Penalty & $p$ & $Q_0$\\
\hline
$P_F$ & $1$ & $m^{1/4}R_0$\\
$\Psi_u$, $0\leq u\leq\overline u$ & $4/3$ & $m^{1/3}R_0^{4/3}+\overline u\,m^{2/3}R_0^{2/3}$\\
\hline
\end{tabular}
\end{center}
The second row includes $\Omega=\Psi_0$.

For an approximate estimator, we require
\begin{equation}\label{eq:shared_approximation}
F_{n,\mu_n}(\widetilde\beta_n)
\leq\inf_{f\in\mathcal H}F_{n,\mu_n}(f)+\Delta_n,
\qquad\Delta_n\geq0.
\end{equation}
The primal--dual gap associated with \eqref{eq:mr_dual} provides a computable certificate for \eqref{eq:shared_approximation}.
Exact minimizers satisfy this condition with $\Delta_n=0$, while approximate minimizers with $\Delta_n=O_p(\mu_n)$ retain the same prediction convergence rate.
This accuracy can be enforced by stopping Algorithm~\ref{alg:mr_fit} when its primal--dual gap is at most a fixed multiple of $\mu_n$.

\begin{theorem}\label{thm:shared_prediction_rate}
Suppose Assumptions~\ref{ass:noise}--\ref{ass:spectrum} and \eqref{eq:shared_penalty_growth} hold, with $1\leq p\leq2$. Let $\mu_n=cn^{-b/(b+1)}$ for some fixed $c>0$. Any measurable approximate minimizer satisfying \eqref{eq:shared_approximation} with $\Delta_n=O_p(\mu_n)$ satisfies
\begin{equation}\label{eq:shared_prediction_rate}
\begin{aligned}
\|\widetilde\beta_n-\beta_0\|_{\mathcal C}^2
&=O_p\bigl(n^{-b/(b+1)}\bigr),\\
\|\widetilde\beta_n-\beta_0\|_{\mathcal H}
&=O_p(1).
\end{aligned}
\end{equation}
In particular, an exact minimizer satisfies the condition with $\Delta_n=0$. For exact minimizers, the bounds hold uniformly over the coefficient ball and penalty families sharing the constants $a,p,Q_0$, with fixed moment and spectral constants. For approximate minimizers, the same uniformity additionally requires the objective gap bound to hold uniformly.
\end{theorem}

\begin{corollary}\label{cor:mr_intercept_rate}
Under the assumptions of Theorem~\ref{thm:shared_prediction_rate}, let $\widetilde\alpha_n=\overline Y-\langle\overline{\mathbf X},\widetilde\beta_n\rangle_2$. For an independent test observation $(\mathbf X^*,Y^*)$, the conditional excess prediction risk satisfies
\[
\mathcal E_n:=\mathbb E\left\{\left(Y^*-\widetilde\alpha_n-\langle\mathbf X^*,\widetilde\beta_n\rangle_2\right)^2\mid\mathcal F_n\right\}-\mathbb E\varepsilon^2
=O_p\bigl(n^{-b/(b+1)}\bigr),
\]
where $\mathcal F_n$ contains the training data and any independent randomness used by the algorithm.
\end{corollary}

The auxiliary spectral scale used in the proof is $\xi_n=\mu_nR^{p-2}$, where $R$ is a fixed localization radius.
This choice is particularly important when $p=1$, since the dependence on $R$ allows the penalty growth term to dominate the stochastic terms without requiring a sufficiently large tuning constant.
For $\Psi_u$, the prediction bound holds uniformly over deterministic sequences $u_n\in[0,\overline u]$, where $\overline u<\infty$ is fixed.
An objective tolerance $\Delta_n=O_p(\mu_n)$ preserves the prediction rate, but errors arising from numerical quadrature or curve reconstruction are not automatically covered by this condition, which concerns optimization of the exact empirical objective.

\subsection{Coefficient rates and the role of identifiability}
Let $e_n=\widetilde\beta_n-\beta_0$.
Theorem~\ref{thm:shared_prediction_rate} gives $\|\mathcal A^{1/2}e_n\|_{\mathcal H}^2=O_p(\mu_n)$ and $\|e_n\|_{\mathcal H}^2=O_p(1)$.
For $0\leq q\leq1$, define
\[
|f|_q^2=\|\mathcal A^{q/2}f\|_{\mathcal H}^2,
\]
with $\mathcal A^0=I$.
The cases $q=0$ and $q=1$ correspond to the squared RKHS norm and squared prediction seminorm, respectively.
For $q>0$, $|\cdot|_q$ is a seminorm and becomes a norm when $\mathcal A$ is injective.
Indeed, directions in the null space of $\mathcal A$ cannot be identified through prediction loss.

\begin{theorem}\label{thm:mr_coefficient}
Under the assumptions of Theorem~\ref{thm:shared_prediction_rate}, for every fixed $0<q\leq1$,
\[
|e_n|_q^2=O_p(\mu_n^q)=O_p\bigl(n^{-bq/(b+1)}\bigr).
\]
If, in addition, the quadratic form comparison
\begin{equation}\label{eq:mr_upper_link}
\mathcal T\preceq L_q\mathcal A^q,\qquad L_q<\infty,
\end{equation}
holds, then
\[
\|\widetilde\beta_n-\beta_0\|_2^2=O_p\bigl(n^{-bq/(b+1)}\bigr).
\]
The intermediate loss bounds hold uniformly over the classes specified in Theorem~\ref{thm:shared_prediction_rate}. The $L^2$ bound is uniform when the same finite constant $L_q$ applies throughout the class.
\end{theorem}

Condition~\eqref{eq:mr_upper_link} relates the covariance and inclusion operators rather than imposing additional smoothness on $\beta_0$.
It is not implied by ordered eigenvalue bounds alone.
Since the inclusion operator is injective, \eqref{eq:mr_upper_link} implies $\ker\mathcal A=\{0\}$.
Thus the condition is stronger than identifiability and provides a sufficient, but not necessary, quantitative relationship for establishing $L^2$ coefficient convergence rates.

\begin{proposition}\label{prop:mr_identification}
If $\mathcal A$ is injective, Theorem~\ref{thm:shared_prediction_rate} implies $\|e_n\|_2=o_p(1)$, without requiring the operator comparison \eqref{eq:mr_upper_link}. If $\mathcal A$ is not injective and $R_0>0$, coefficient recovery over the full RKHS ball is not identifiable in the model with unknown intercept. Injectivity alone, however, does not guarantee any prescribed polynomial convergence rate in the ordinary $L^2$ norm.
\end{proposition}

The following example shows that ordered eigenvalue decay does not imply the operator comparison in \eqref{eq:mr_upper_link}.

\begin{example}\label{ex:mr_permutation}
Let $\{\psi_j\}_{j\geq1}$ be a uniformly bounded continuous orthonormal basis of $L^2[0,1]$, and let $r,s>1/2$. For $k\geq1$, set $a_k=2^{2k}$ and $b_k=2^{2k^2+2k+1}$. Define a permutation $\pi$ by exchanging $a_k$ and $b_k$ for each $k$ and fixing all other indices. These pairs are disjoint, and
\[
\frac{\pi(a_k)}{a_k}=2^{2k^2+1}\to\infty.
\]
Define the kernel integral operator and predictor covariance operator by
\[
\mathcal K_I\psi_j=j^{-2r}\psi_j,
\qquad
\mathcal C\psi_j=\pi(j)^{-2s}\psi_j.
\]
Both operators have continuous kernels by absolute uniform convergence, and their ordered eigenvalues satisfy the prescribed polynomial decay rates. Moreover, the operators commute.

The functions $\phi_j=j^{-r}\psi_j$ form an orthonormal basis of the associated RKHS. On these vectors,
\[
\mathcal T\phi_j=j^{-2r}\phi_j,
\qquad
\mathcal A\phi_j=j^{-2r}\pi(j)^{-2s}\phi_j.
\]
For $q=r/(r+s)$, the ratio of the corresponding eigenvalues of $\mathcal T$ and $\mathcal A^q$ is
\[
j^{-2r(1-q)}\pi(j)^{2sq}
=\left\{\frac{\pi(j)}{j}\right\}^{2rs/(r+s)}.
\]
Taking $j=a_k$ shows that this ratio diverges to infinity. Thus \eqref{eq:mr_upper_link} fails for this exponent.

Indeed, for any fixed $0<q\leq1$, the same ratio evaluated at $j=a_k$ is
\[
a_k^{-2r(1-q)}b_k^{2sq}
=2^{-4rk(1-q)+2sq(2k^2+2k+1)}
\to\infty.
\]
Consequently, no operator comparison of the form \eqref{eq:mr_upper_link} holds for any $0<q\leq1$.
\end{example}

\begin{proposition}\label{prop:mr_power_link}
Suppose $K$ has a complete orthonormal eigenbasis in scalar $L^2(T)$ with positive eigenvalues $\rho_j\asymp j^{-2r}$, where $r>1/2$. For $s>1/2$ and some $c_->0$, assume
\begin{equation}\label{eq:mr_one_sided_power}
c_-\mathcal K_I^{s/r}\preceq\mathcal C,
\end{equation}
and suppose that the ordered eigenvalues of $\mathcal C$ satisfy $\nu_j\leq c_Xj^{-2s}$. Then, for fixed $m$, the eigenvalues of $\mathcal A$ satisfy $\tau_j\asymp j^{-2(r+s)}$, and \eqref{eq:mr_upper_link} holds with $q=r/(r+s)$ and $L_q=c_-^{-q}$.

If Assumptions~\ref{ass:noise}--\ref{ass:radius} also hold, then all the proposed estimators, with deterministic $\mu_n=cn^{-2(r+s)/\{2(r+s)+1\}}$ for fixed $c>0$, satisfy
\begin{equation}\label{eq:mr_rs_rate}
\|\widetilde\beta_n-\beta_0\|_2^2
=O_p\left(n^{-2r/\{2(r+s)+1\}}\right).
\end{equation}
For the matrix elastic net family, this assertion assumes deterministic $u_n\in[0,\overline u]$ for some fixed $\overline u<\infty$. An approximate estimator must satisfy \eqref{eq:shared_approximation} with $\Delta_n=O_p(\mu_n)$, while an exact minimizer has $\Delta_n=0$.

If, for constants $0<c_-\leq c_+<\infty$, the stronger comparison
\begin{equation}\label{eq:mr_two_sided_power}
c_-\mathcal K_I^{s/r}\preceq\mathcal C
\preceq c_+\mathcal K_I^{s/r}
\end{equation}
holds, then
\[
c_+^{-q}\mathcal A^q
\preceq\mathcal T
\preceq c_-^{-q}\mathcal A^q.
\]
Neither comparison requires commutativity of $\mathcal C$ and $\mathcal K_I$.
\end{proposition}

The operator comparison also permits covariance and kernel operators with different eigenvectors.

\begin{example}\label{ex:mr_noncommuting}
Under the kernel spectrum of Proposition~\ref{prop:mr_power_link}, let $M$ be a bounded self-adjoint operator on $L^2(T;\mathbb R^m)$ satisfying $c_-I\preceq M\preceq c_+I$ for constants $0<c_-\leq c_+<\infty$, and define
\[
\mathcal C=\mathcal K_I^{s/(2r)}M\mathcal K_I^{s/(2r)}.
\]
Testing quadratic forms gives
\[
c_-\mathcal K_I^{s/r}\preceq\mathcal C
\preceq c_+\mathcal K_I^{s/r},
\]
so \eqref{eq:mr_two_sided_power} holds. Moreover,
\[
\operatorname{Tr}(\mathcal C)
\leq c_+\operatorname{Tr}(\mathcal K_I^{s/r})<\infty,
\]
since $s>1/2$. Thus $\mathcal C$ is a valid covariance operator of a centered Gaussian random element in $L^2(T;\mathbb R^m)$, which satisfies Assumption~\ref{ass:fourth} with $M_4=3$.

The operator $M$ may mix temporal modes and predictor components without commuting with $\mathcal K_I$. For example, take $M=I+\epsilon(v\otimes v)$, where $\epsilon>0$ and $v$ has nonzero components along two eigenvectors of $\mathcal K_I$ corresponding to distinct eigenvalues. Then $\mathcal C$ and $\mathcal K_I$ do not commute, although the two-sided comparison remains valid.
\end{example}

\subsection{Minimax lower bounds}
Fix a predictor distribution satisfying $\mathbb E\mathbf X=0$ and take independent Gaussian errors with variance $\sigma_0^2>0$, with the intercept fixed at zero.
For $R_0>0$, let $\mathcal B(R_0)=\{\beta\in\mathcal H:\|\beta\|_{\mathcal H}\leq R_0\}$, and denote the resulting sample distribution by $P_\beta^{(n)}$.
Assume that the eigenvalues of $\mathcal A$ satisfy the two-sided bounds
\begin{equation}\label{eq:mr_lower_spectrum}
d_-j^{-b}\leq\tau_j\leq d_+j^{-b},\qquad j\geq1,
\end{equation}
for constants $0<d_-\leq d_+<\infty$ and $b>1$.
In the present model, these bounds necessarily imply $b>2$ by Proposition~\ref{prop:mr_spectral_upper}.
The following lower bound depends only on the statistical experiment and coefficient class, independently of the regularization penalty.

\begin{theorem}\label{thm:mr_minimax}
Under \eqref{eq:mr_lower_spectrum}, let $\mathfrak E_n(\mathcal H)$ denote the class of measurable $\mathcal H$-valued estimators based on the $n$ observations. For every fixed $0\leq q\leq1$, there exists $c_q>0$ such that, for all sufficiently large $n$,
\begin{equation}\label{eq:mr_minimax_bound}
\inf_{\widehat\beta\in\mathfrak E_n(\mathcal H)}
\sup_{\beta\in\mathcal B(R_0)}
P_\beta^{(n)}
\left\{
|\widehat\beta-\beta|_q^2>
c_q n^{-bq/(b+1)}
\right\}
\geq\frac14.
\end{equation}
For $q=0$, the constant $c_0=R_0^2/8$ is valid. For $q=1$, the lower bound also holds for arbitrary jointly measurable prediction rules under squared $L^2(P_X)$ loss, with target prediction function $g_\beta(x)=\langle x,\beta\rangle_2$.

If, for some fixed $0<q\leq1$, the additional operator comparison
\[
\ell_q\mathcal A^q\preceq\mathcal T,
\qquad \ell_q>0,
\]
holds, then the corresponding lower bound for ordinary squared $L^2$ coefficient loss holds with constant $\ell_qc_q$, over all measurable $L^2(T;\mathbb R^m)$-valued estimators.
\end{theorem}

Under the common upper rate assumptions and the two-sided spectral bound \eqref{eq:mr_lower_spectrum}, Theorems~\ref{thm:shared_prediction_rate} and \ref{thm:mr_coefficient} attain the minimax rates of Theorem~\ref{thm:mr_minimax} for every fixed $0<q\leq1$.
When both the upper and lower operator comparisons hold for the same $q$, the corresponding rate is also minimax optimal for ordinary squared $L^2$ coefficient loss.
In particular, under \eqref{eq:mr_two_sided_power}, the rate in \eqref{eq:mr_rs_rate} is minimax optimal in probability over the fixed RKHS ball.
The upper bounds hold uniformly over classes with common moment, spectral, penalty, and operator comparison constants, provided that the objective-gap bounds for approximate minimizers also hold uniformly.
The minimax lower bounds extend to any noise class containing the independent Gaussian error model used in their construction.

For $q=0$, Theorem~\ref{thm:mr_minimax} rules out uniform consistency in the RKHS norm over the full infinite dimensional coefficient ball.
This does not preclude consistency on smaller parameter classes satisfying additional source conditions.
The minimax optimality conclusions concern convergence rates in probability, since matching expected-risk upper bounds have not been established.

\subsection{Localized comparison in the prediction geometry}
\label{subsec:lc_comparison}
A more detailed analysis controls the stochastic error in a regularized prediction norm.
The estimator and its tuning parameter remain unchanged.
Identify $\mathcal H_K^m$ with the Hilbert space of operators from $\mathbb R^m$ to $\mathcal H_K$, equipped with the Hilbert--Schmidt inner product.
Under this identification, the population covariance operator $\mathcal A$ acts on coefficient operators.
Define the population excess prediction risk by
\[
\mathcal R(B)=\|\mathcal A^{1/2}(B-B_0)\|_{\mathrm{HS}}^2.
\]
For $\xi>0$, also define the regularized prediction norm by
\[
\|H\|_\xi^2=\|\mathcal A^{1/2}H\|_{\mathrm{HS}}^2+\xi\|H\|_{\mathrm{HS}}^2.
\]
Here $\mathcal R(B)$ is the population excess prediction risk after optimizing the intercept, while $\xi$ is an auxiliary regularization parameter used in the analysis.
This subsection considers the penalty $\Psi_u$ for $u\geq0$, including the squared Frobenius endpoint $u=0$.

\begin{lemma}\label{lem:lc_curvature}
For $R>0$, define
\[
k_{R,u}=\frac{4}{9\{l_u(R^2)+u\}}>0.
\]
The function $B\mapsto\Psi_u(B)-k_{R,u}\|B\|_{\mathrm{HS}}^2/2$ is convex on the operator norm ball $\{B:\|B\|_{\mathrm{op}}\leq R\}$.

For a rank-$r$ operator $B=\sum_{j=1}^r s_j a_jb_j^*$, define
\[
V_u(B)=\sum_{j=1}^r h_u'(s_j)a_jb_j^*,
\]
with $V_u(0)=0$. Then, for any $B,C$ in this ball,
\begin{equation}\label{eq:lc_support}
\Psi_u(C)\geq\Psi_u(B)+\langle V_u(B),C-B\rangle_{\mathrm{HS}}
+\frac{k_{R,u}}2\|C-B\|_{\mathrm{HS}}^2.
\end{equation}
Moreover, $V_u(B)$ has rank $r$ and satisfies
\begin{align}
\|V_u(B)\|_{\mathrm{HS}}^2
&=\frac{16}{9}\sum_{j=1}^r l_u(s_j^2)+\frac83ur \label{eq:lc_rank_bias}\\
&\leq\frac{16}{9}r^{2/3}\|B\|_{\mathrm{HS}}^{2/3}+\frac83ur.\notag
\end{align}
For $r=0$, both sides are zero.
\end{lemma}

For $u>0$, the selected subgradient remains valid at rank deficient operators, without requiring uniqueness.

\begin{remark}
The functional setting prevents a direct application of standard nuclear norm arguments. For $u>0$, the induced penalty admits the decomposition
\[
\Psi_u(B)=c_u\|B\|_*+R_u(B),
\]
where $c_u=2\sqrt{2u/3}$, $R_u$ is convex, and $0\leq R_u(B)\leq 2\|B\|_{\mathrm{HS}}^2/(9u)$. The remainder is generally nonquadratic and cannot be discarded in comparisons that depend on the precise penalty geometry.

A second distinction concerns restricted curvature. If $\mathcal H_K$ is infinite dimensional and $B$ has positive rank, every finite sample admits a rank-one operator $H$ in the tangent space at $B$ such that $\|H\|_{\mathrm{HS}}=1$ and $\mathcal D_nH=0$. Indeed, take $H=fv^*$, where $v$ is a unit vector in $\operatorname{Ran}(B^*)$ and $f$ is orthogonal to the finite span of the centered integrated features. Consequently, no strictly positive empirical curvature bound can hold uniformly over the full tangent space in Hilbert--Schmidt norm. Lemma~\ref{lem:lc_curvature} instead supplies curvature through the penalty, without imposing coercivity on the functional design.
\end{remark}

Let $\widehat{\mathcal A}_c$ denote the centered empirical covariance operator, so that $\langle H,\widehat{\mathcal A}_cH\rangle_{\mathrm{HS}}=\|\mathcal D_nH\|_n^2$, and retain the noise operator $N_n$ defined in Section~\ref{sec:merged_estimation}.
For $\xi>0$, write
\begin{align*}
\eta_\xi
&=\|(\mathcal A+\xi I)^{-1/2}(\widehat{\mathcal A}_c-\mathcal A)(\mathcal A+\xi I)^{-1/2}\|_{\mathrm{op}},\\
\zeta_\xi
&=\|(\mathcal A+\xi I)^{-1/2}N_n\|_{\mathrm{HS}},\\
\mathfrak b_{u,\xi}(B)
&=\|(\mathcal A+\xi I)^{-1/2}V_u(B)\|_{\mathrm{HS}}^2.
\end{align*}
Here the covariance operator and its regularized inverse act on the full Hilbert space of coefficient operators, rather than only on their left singular vectors.
The quantity $\mathfrak b_{u,\xi}(B)$ measures the squared size of the selected penalty subgradient in the regularized prediction geometry and therefore depends on the orientation of the comparator $B$ relative to $\mathcal A$.

\begin{theorem}\label{thm:lc_oracle}
Let $\mu>0$, $u\geq0$, and $R>0$. Suppose that $\widehat B$ satisfies
\[
F_{n,\mu}(\widehat B)
\leq\inf_{B\in\mathcal H}F_{n,\mu}(B)+\Delta,
\qquad \Delta\geq0,
\]
where $F_{n,\mu}(B)=\|\widetilde Y-\mathcal D_nB\|_n^2+\mu\Psi_u(B)$. Set $\xi=\mu k_{R,u}$. On the event
\[
\|\widehat B\|_{\mathrm{op}}\leq R,
\qquad
\eta_\xi\leq h\leq\frac18,
\qquad
\zeta_\xi\leq t,
\]
the following inequality holds simultaneously for every comparator $B$ satisfying $\|B\|_{\mathrm{op}}\leq R$:
\begin{align}
(1-h)\mathcal R(\widehat B)
\leq{}&(1+h)\mathcal R(B)
+3h\xi\|B-B_0\|_{\mathrm{HS}}^2 \notag\\
&+2\mu^2\mathfrak b_{u,\xi}(B)+8t^2+2\Delta.
\label{eq:lc_oracle}
\end{align}
\end{theorem}

\begin{corollary}\label{cor:lc_rate}
Under Assumptions~\ref{ass:noise}--\ref{ass:fourth}, for deterministic $\xi>0$ and $0<\delta<1/4$, with probability at least $1-4\delta$,
\begin{align}
\eta_\xi
&\leq h_{n,\delta}(\xi)
=\frac{\sqrt{M_4}N(\xi)}{\sqrt{n\delta}}
+\frac{N(\xi)}{n\delta}, \label{eq:lc_stochastic}\\
\zeta_\xi
&\leq t_{n,\delta}(\xi)
=\sigma\sqrt{\frac{N(\xi)}{n\delta}}
\left(1+\frac1{\sqrt{n\delta}}\right).\notag
\end{align}
Consequently, if $\mathbb P(\|\widehat B\|_{\mathrm{op}}>R)\leq\delta_R$ and $h_{n,\delta}(\mu k_{R,u})\leq1/8$, then \eqref{eq:lc_oracle} holds with $h=h_{n,\delta}(\mu k_{R,u})$ and $t=t_{n,\delta}(\mu k_{R,u})$, with probability at least $1-4\delta-\delta_R$.

Suppose further that Assumptions~\ref{ass:radius}--\ref{ass:spectrum} hold, $u\geq0$ is fixed, $\mu_n\asymp n^{-b/(b+1)}$, and $\Delta_n=O_p(\mu_n)$. For each prescribed error probability, Theorem~\ref{thm:shared_prediction_rate} permits a sufficiently large fixed $R>R_0$ such that $\|\widehat B_n\|_{\mathrm{op}}\leq R$ with the required probability for all sufficiently large $n$. With $\xi_n=\mu_n k_{R,u}$, we have
\[
\xi_n\asymp\mu_n,\qquad
h_{n,\delta}(\xi_n)=o(1),\qquad
t_{n,\delta}(\xi_n)^2=O(\mu_n).
\]
Taking $B=B_0$ in \eqref{eq:lc_oracle} therefore recovers
\[
\mathcal R(\widehat B_n)
=O_p\left(n^{-b/(b+1)}\right).
\]
\end{corollary}

\begin{remark}
For a comparator $B$ of rank $r$ with $\|B\|_{\mathrm{op}}\leq R$ and $\xi=\mu k_{R,u}$, Lemma~\ref{lem:lc_curvature} yields
\[
2\mu^2\mathfrak b_{u,\xi}(B)
\leq\frac{2\mu}{k_{R,u}}
\left\{\frac{16}{9}r^{2/3}\|B\|_{\mathrm{HS}}^{2/3}+\frac83ur\right\}.
\]
Thus the regularization bias in \eqref{eq:lc_oracle} depends explicitly on the rank and magnitude of the comparator, whereas the stochastic term is governed by the effective dimension $N(\xi)$ of the full covariance operator. The inequality therefore provides rank-dependent bias control without establishing a rank-adaptive variance bound.
\end{remark}

Formula~\eqref{eq:lc_example} in the following example shows how the bias changes with the functional direction even at a fixed singular value.

\begin{example}\label{ex:lc_orientation}
Suppose the covariance operator acts columnwise as $\mathcal A H=\Gamma H$, where $\Gamma\phi_j=\tau_j\phi_j$ for an orthonormal eigenbasis $\{\phi_j\}_{j\geq1}$ of $\mathcal H_K$. For a unit vector $v\in\mathbb R^m$ and $s>0$, let $B=s\phi_jv^*$. Then $B$ has rank one and $\|B\|_{\mathrm{HS}}=s$. Since $V_u(B)=h_u'(s)\phi_jv^*$, the definition of $\mathfrak b_{u,\xi}$ gives
\begin{equation}\label{eq:lc_example}
\mathfrak b_{u,\xi}(B)=\frac{h_u'(s)^2}{\tau_j+\xi}.
\end{equation}
Thus rank-one comparators with the same singular value can have different bias contributions depending on the observability of their functional directions. With $\xi=\mu k_{R,u}$ and fixed $s,u,R$, the contribution $\mu^2\mathfrak b_{u,\xi}(B)$ is $O(\mu^2)$ when $\tau_j>0$ is fixed, whereas it is of order $\mu^2/\xi$ when $\tau_j\leq\xi$. The columnwise covariance structure is used only for this illustration and is not required by Theorem~\ref{thm:lc_oracle}.
\end{example}

Let $B_{0,r}$ be the rank-$r$ truncation of the singular value expansion of $B_0$, where $0\leq r\leq\operatorname{rank}(B_0)$.
Then
\[
\|B_0-B_{0,r}\|_{\mathrm{HS}}^2
=\sum_{j>r}s_j(B_0)^2,
\qquad
\mathcal R(B_{0,r})
\leq\|\mathcal A\|_{\mathrm{op}}\sum_{j>r}s_j(B_0)^2.
\]
If $\|B_0\|_{\mathrm{op}}\leq R$, then $B_{0,r}$ also belongs to the comparator ball.
Taking $B=B_{0,r}$ in \eqref{eq:lc_oracle} gives
\begin{align*}
(1-h)\mathcal R(\widehat B)
\leq{}&
\left\{(1+h)\|\mathcal A\|_{\mathrm{op}}+3h\xi\right\}
\sum_{j>r}s_j(B_0)^2\\
&+2\mu^2\mathfrak b_{u,\xi}(B_{0,r})+8t^2+2\Delta.
\end{align*}
This bound separates the truncation error from the regularization bias.
The stochastic contribution remains controlled by the full effective dimension $N(\xi)$.
Section~\ref{subsec:tv_variance} obtains a smaller stochastic dimension under additional covariance comparison and thresholding conditions.

\section{Source dependent and rank dependent estimation}
\label{sec:structured_estimation}

This section develops additional estimation guarantees for the matrix elastic net family.
We first establish prediction and coefficient error bounds under a subgradient source condition with a general covariance operator.
We then derive rank dependent bounds involving a tangent space effective dimension under covariance comparison and suitable thresholding conditions, allowing nonseparable dependence among the functional predictors.
These results concern estimation rather than exact rank recovery, which is studied separately in Section~\ref{sec:rank_analysis}.

\subsection{Estimation under a subgradient source condition}
\label{subsec:sr_rates}

The estimation bounds in Section~\ref{sec:merged_asymptotic} require no source regularity beyond the RKHS-ball assumption.
We now consider a smaller class of coefficient operators under a different regularization regime.
Fix $c>0$ and let $\kappa_n=c\vartheta_n$, where $\vartheta_n>0$.
The variational representation gives $\mathcal P_{\vartheta_n,c\vartheta_n}(B)=\vartheta_n F_c(B)$, where $F_c=\mathcal P_{1,c}$ does not depend on $n$.

We assume that there exists $G_0\in\partial F_c(B_0)$ such that
\begin{equation}\label{eq:sr_source}
G_0=\mathcal A^{1/2}W_0,
\end{equation}
for some coefficient operator $W_0$ satisfying $\|W_0\|_{\mathrm{HS}}\leq S_0<\infty$.
Condition~\eqref{eq:sr_source} is an instance of the classical subgradient source condition in convex regularization \citep[see][]{FH2011}. It imposes additional regularity relative to the predictor covariance and does not follow from low rank or Assumptions~\ref{ass:noise}--\ref{ass:spectrum}.
The analysis below accounts directly for the random functional design.

\begin{theorem}\label{thm:sr_rates}
Suppose that the observations are independent and identically distributed and satisfy Assumptions~\ref{ass:noise}--\ref{ass:spectrum} and the source condition \eqref{eq:sr_source}. Let $\widehat B_n$ be the exact minimizer of the matrix elastic net criterion with $\kappa_n=c\vartheta_n$, where $c>0$ is fixed, $\vartheta_n\to0$, and $n\vartheta_n^2\to\infty$. Define $e_n=\widehat B_n-B_0$ and
\[
d_n=\vartheta_n^2+\frac{\vartheta_n^{-1/b}}{n}.
\]
Then
\begin{align}
\|\mathcal A^{1/2}e_n\|_{\mathrm{HS}}^2
&=O_p(d_n),\label{eq:sr_prediction}\\
\|e_n\|_{\mathrm{HS}}^2
&=O_p(d_n/\vartheta_n),\label{eq:sr_hs}\\
|e_n|_q^2
&=O_p(d_n\vartheta_n^{q-1}),
\qquad 0\leq q\leq1.\label{eq:sr_intermediate}
\end{align}
If $\mathcal T\preceq L_q\mathcal A^q$ for some $0<q\leq1$, then
\[
\|\widehat\beta_n-\beta_0\|_2^2
=O_p(d_n\vartheta_n^{q-1}).
\]
The bounds hold uniformly over classes satisfying the assumptions with common values of $c$, $m$, and the radius, source, moment, and spectral constants, together with the link constant $L_q$ when the ordinary $L^2$ bound is considered.
\end{theorem}

In particular, $d_n/\vartheta_n\to0$, so Theorem~\ref{thm:sr_rates} establishes consistency in the product RKHS norm.
This does not contradict the nonvanishing minimax lower bound for squared RKHS loss over the full coefficient ball, since the source condition restricts the parameter class.
The stochastic term still involves the full effective dimension, whereas Section~\ref{subsec:tv_variance} derives a tangent space refinement under covariance comparison and suitable thresholding conditions.
Theorem~\ref{thm:source_minimax} subsequently establishes matching minimax exponents under additional assumptions involving a two-sided covariance spectrum, a columnwise Gaussian design, and a strict source slack condition.
These additional assumptions are not required for the present upper bounds.

\begin{proposition}\label{prop:sr_directions}
Suppose that $\mathcal A B=\Gamma B$, where $\Gamma$ is a positive, injective covariance operator on $\mathcal H_K$. Let
\[
B_0=\sum_{j=1}^r s_j a_jv_j^*,
\qquad s_j>0,
\]
be a reduced singular value decomposition. Assume that
\begin{equation}\label{eq:sr_directions}
a_j\in\operatorname{Ran}(\Gamma^{1/2}),
\quad 1\leq j\leq r,
\qquad
\sum_{j=1}^r\|\Gamma^{-1/2}a_j\|_K^2\leq S_U^2.
\end{equation}
If $\|B_0\|_{\mathrm{HS}}\leq R_0$, then the source condition \eqref{eq:sr_source} holds with $S_0=(1+2cR_0)S_U$. For $B_0=0$, the source condition holds with $G_0=W_0=0$.
\end{proposition}

Under columnwise covariance the source condition also limits the possible rank.
Indeed, every subgradient $G_0$ has at least $r$ singular values at least one, whereas
\[
\|G_0\|_{\mathrm{HS}}^2
\leq \|\Gamma\|_{\mathrm{op}}S_0^2.
\]
Consequently $r\leq\|\Gamma\|_{\mathrm{op}}S_0^2$.
A fixed source bound therefore restricts both the directions and the number of shared functions.
It should not be interpreted as a rank assumption alone.

The source condition can be checked directly in spectral coordinates.

\begin{example}
Let $\Gamma\phi_k=\tau_k\phi_k$, with $\tau_k>0$ decreasing.
If the left singular space of $B_0$ lies in
$\operatorname{span}\{\phi_1,\ldots,\phi_J\}$ for fixed $J$,
then \eqref{eq:sr_directions} holds with $S_U^2=r/\tau_J$.
This condition is used only to verify a signal class. The estimator
is not restricted to that finite dimensional space.
Infinite expansions are also allowed. For a rank one signal direction
$a=\sum_k a_k\phi_k$, the condition is exactly
$\sum_k |a_k|^2/\tau_k<\infty$. If
$\tau_k\asymp k^{-b}$ and $a_k$ is proportional to $k^{-t}$,
this holds when $t>(b+1)/2$.

The extra restriction is substantive. Choose a unit $a$ with
$a_1\ne0$ but $\sum_k|a_k|^2/\tau_k=\infty$, and let
$B_0=sav^*$ for $s>0$ and a unit $v$.
Its observable signal is $s\|\Gamma a\|_K>0$, so it eventually
satisfies the observable margin in \eqref{eq:cs_margin} as $\vartheta_n\to0$.
Nevertheless \eqref{eq:sr_source} fails. Thus observable separation
for rank does not imply the source condition used to prove the refined
estimation rates. This example alone does not establish a lower bound
against those rates.
\end{example}

\subsection{Computational accuracy for the source dependent rates}
\label{subsec:sr_computation}

The objective certificate in Algorithm~\ref{alg:mr_fit} can also be used to preserve the source dependent rates of Theorem~\ref{thm:sr_rates}.
This requires a more stringent optimization tolerance than the one sufficient for the general RKHS-ball rates.
With $\kappa_n=c\vartheta_n$, define
\[
J_n(B)
=\|\widetilde Y-\mathcal D_n B\|_n^2
+\mathcal P_{\vartheta_n,c\vartheta_n}(B)
=\|\widetilde Y-\mathcal D_n B\|_n^2
+\vartheta_n F_c(B),
\]
where the second equality follows from the parameter conversion in \eqref{eq:tp_conversion}.

\begin{proposition}\label{prop:sr_computation}
Suppose the assumptions of Theorem~\ref{thm:sr_rates} hold. Let $a_n>0$ be deterministic with $a_n=o(\vartheta_n)$, and suppose that a measurable approximate minimizer $\widetilde B_n$ satisfies
\[
J_n(\widetilde B_n)\leq\inf_B J_n(B)+\Delta_n,
\qquad 0\leq\Delta_n=O_p(a_n).
\]
Set $d_n=\vartheta_n^2+n^{-1}\vartheta_n^{-1/b}$ and $\widetilde e_n=\widetilde B_n-B_0$. Then
\begin{align*}
\|\mathcal A^{1/2}\widetilde e_n\|_{\mathrm{HS}}^2
&=O_p(d_n+a_n),\\
\|\widetilde e_n\|_{\mathrm{HS}}^2
&=O_p\left(\frac{d_n+a_n}{\vartheta_n}\right),\\
|\widetilde e_n|_q^2
&=O_p\left((d_n+a_n)\vartheta_n^{q-1}\right),
\qquad 0\leq q\leq1.
\end{align*}
If $\mathcal T\preceq L_q\mathcal A^q$ for some $0<q\leq1$, the same bound holds for ordinary squared $L^2$ coefficient error. In particular, $\Delta_n=O_p(d_n)$ preserves the source dependent rates of Theorem~\ref{thm:sr_rates}. Under the tuning conditions of Corollary~\ref{cor:sr_joint}, the stronger requirement $\Delta_n=O_p(\vartheta_n^2)$ is sufficient. The bounds hold uniformly over classes with common constants in Theorem~\ref{thm:sr_rates}, provided the objective gap bound also holds uniformly.
\end{proposition}

\begin{remark}
Proposition~\ref{prop:sr_computation} guarantees estimation accuracy but does not imply that an approximate minimizer has the same rank as the exact minimizer. To see this, suppose that the exact minimizer $\widehat B$ has rank $r<m$ and that $\operatorname{Ran}(\widehat B)$ has a nontrivial orthogonal complement in $\mathcal H_K$. Choose unit vectors $v\in\ker\widehat B$ and $f\perp\operatorname{Ran}(\widehat B)$, and define
\[
B_t=\widehat B+t fv^*,
\qquad t>0.
\]
The orthogonality of the two blocks gives $\operatorname{rank}(B_t)=r+1$, whereas continuity of the objective implies
\[
J_n(B_t)-J_n(\widehat B)\to0
\qquad\text{as }t\to0.
\]
Thus arbitrarily small positive objective gaps permit approximate solutions with an additional nonzero singular value. The same construction applies within the representer space whenever its dimension exceeds $r$. Consequently, an objective gap certificate alone cannot guarantee exact rank recovery. Establishing rank preservation for numerical solutions requires additional conditions or an appropriate rank-identification procedure.
\end{remark}

\subsection{Rank dependent bounds under covariance comparison}
\label{subsec:tv_variance}

The oracle inequality in Theorem~\ref{thm:lc_oracle} involves the effective dimension of the full covariance operator.
We now derive bounds involving a tangent space effective dimension under additional covariance and thresholding conditions.
Let $\mathcal A_\Gamma H=\Gamma H$, where $\Gamma$ is a positive, self-adjoint, trace class operator on $\mathcal H_K$.
Assume that, for constants $0<a_-\leq a_+<\infty$,
\begin{equation}\label{eq:tv_covariance_comparison}
a_-\mathcal A_\Gamma\preceq\mathcal A\preceq a_+\mathcal A_\Gamma
\end{equation}
in quadratic form order on the coefficient Hilbert space.

This comparison permits nonseparable dependence among the functional predictors.
In particular, it includes the separable covariance model $\mathcal A H=\Gamma H\Sigma$, where $\Sigma$ is a symmetric matrix satisfying $a_-I_m\preceq\Sigma\preceq a_+I_m$, since
\[
\langle H,\mathcal A H\rangle_{\mathrm{HS}}
=\|\Gamma^{1/2}H\Sigma^{1/2}\|_{\mathrm{HS}}^2.
\]
The lower comparison does not impose a positive spectral floor, but it prevents predictor directions from becoming arbitrarily less observable than under the reference covariance $\mathcal A_\Gamma$.

Throughout this subsection, we consider matrix elastic net regularization with $\kappa=c\vartheta$, where $c>0$ is fixed and the induced penalty is $\vartheta F_c$, with $F_c=\mathcal P_{1,c}$.
The estimator remains unrestricted, and neither its rank nor its singular subspaces are supplied to the algorithm.
The tangent space decomposition is used only in the analysis.

Let $B_0=U\operatorname{diag}(s_j)V^*$ have rank $0\leq r\leq m$, and put $P=UU^*$ and $Q=VV^*$.
Define the tangent space and its Hilbert--Schmidt orthogonal projection, respectively, by
\[
\mathscr T_0=\{H:(I-P)H(I-Q)=0\},
\]
and
\[
\Pi_0H=PH+HQ-PHQ.
\]
When $B_0=0$, we use the empty singular value decomposition and set $P=Q=0$, $\mathscr T_0=\{0\}$, and $\Pi_0=0$.
The tangent space is closed, and its use in the analysis does not impose any restriction on the estimator.

Write $\mathcal A_0=\Pi_0\mathcal A|_{\mathscr T_0}$ and $\Gamma_P=(P\Gamma P)|_{\operatorname{Ran}P}$.
For $\xi>0$, define $N_\Gamma(\xi)=\operatorname{Tr}\{\Gamma(\Gamma+\xi I)^{-1}\}$ and $D_0(\xi)=\operatorname{Tr}_{\mathscr T_0} \{\mathcal A_0(\mathcal A_0+\xi I)^{-1}\}$.
Here $D_0(\xi)$ is the effective dimension of the covariance operator compressed to the tangent space.
For the reference covariance $\mathcal A_\Gamma H=\Gamma H$, the corresponding effective dimension is
\begin{equation}\label{eq:tv_reference_dimension}
D_I(\xi) =rN_\Gamma(\xi)  +(m-r)\operatorname{Tr} \{\Gamma_P(\Gamma_P+\xi I)^{-1}\},
\end{equation}
where the second trace is taken over $\operatorname{Ran}P$.

The covariance comparison \eqref{eq:tv_covariance_comparison} yields
\begin{equation}\label{eq:tv_dimension_bound}
\begin{aligned}
D_I(\xi/a_-)
&\leq D_0(\xi)\leq D_I(\xi/a_+),\\
D_0(\xi)
&\leq rN_\Gamma(\xi/a_+) +(m-r)\min\{r,N_\Gamma(\xi/a_+)\},\\
D_0(\xi)
&\leq N(\xi)\leq mN_\Gamma(\xi/a_+).
\end{aligned}
\end{equation}
These bounds remain valid when $\mathcal A\Pi_0\neq\Pi_0\mathcal A$.

Let $\Pi_\perp=I-\Pi_0$ and define $v_\perp=\operatorname{Tr}(\Pi_\perp\mathcal A\Pi_\perp)$.
The covariance trace on the orthogonal complement of the tangent space satisfies
\begin{equation}\label{eq:tv_normal_trace}
v_\perp\leq
\min\left\{
a_+(m-r)\operatorname{Tr}\bigl((I-P)\Gamma(I-P)\bigr),
\operatorname{Tr}(\mathcal A)
\right\}.
\end{equation}
The normal trace bound \eqref{eq:tv_normal_trace} controls the threshold in \eqref{eq:tv_threshold_condition}, while $D_0(\xi)$ enters the stochastic error bound.
Indeed, the supporting inequality \eqref{eq:tv_support_proof} in the proof separates the error perpendicular to the tangent space.
The estimator does not require knowledge of $P$, $Q$, $\Gamma$, or $\Sigma$.

Finally, define the canonical active subgradient and its regularized squared norm by
\[
\begin{aligned}
V_c
&=U\operatorname{diag}\{p_{1,c}'(s_j)\}V^*,\\
b_c(\xi)
&=\|(\mathcal A+\xi I)^{-1/2}V_c\|_{\mathrm{HS}}^2.
\end{aligned}
\]
When $B_0=0$, we take $V_c=0$.

\begin{theorem}\label{thm:tv_bound}
Suppose that the observations are independent and identically distributed and satisfy Assumptions~\ref{ass:noise}--\ref{ass:fourth} and \eqref{eq:tv_covariance_comparison}. Let $\widetilde B$ be a measurable approximate minimizer of $\|\widetilde Y-\mathcal D_nB\|_n^2+\vartheta F_c(B)$ with objective gap at most $\Delta\geq0$, where $c,\vartheta>0$ are deterministic.

Fix $R\geq\|B_0\|_{\mathrm{op}}$ and $0<\delta<1/4$, and set $\xi=c\vartheta/(1+6cR)$ and $h=h_{n,\delta}(\xi)$, where $h_{n,\delta}$ is defined in \eqref{eq:lc_stochastic}. Suppose that
\begin{equation}\label{eq:tv_threshold_condition}
h\leq\frac12,
\qquad
\vartheta\geq2\sigma\sqrt{\frac{v_\perp}{n\delta}}.
\end{equation}
Then, with probability at least $1-4\delta-\mathbb P(\|\widetilde B\|_{\mathrm{op}}>R)$,
\begin{equation}\label{eq:tv_probability}
\begin{aligned}
\|\widetilde B-B_0\|_\xi^2
\leq{}&
\frac{8\sigma^2D_0(\xi)/(n\delta)+2\vartheta^2b_c(\xi)}
{(1-h)^2}\\
&+\frac{2\Delta}{1-h},
\end{aligned}
\end{equation}
where $\|H\|_\xi^2=\|\mathcal A^{1/2}H\|_{\mathrm{HS}}^2+\xi\|H\|_{\mathrm{HS}}^2$. The threshold condition remains sufficient if $v_\perp$ is replaced by $\operatorname{Tr}(\mathcal A)$ or any known upper bound on that trace.
\end{theorem}

\begin{corollary}\label{cor:tv_rates}
Suppose that the observations are independent and identically distributed and satisfy Assumptions~\ref{ass:noise}--\ref{ass:radius}, the covariance comparison \eqref{eq:tv_covariance_comparison}, and the source condition \eqref{eq:sr_source}. Assume that $\lambda_j(\Gamma)\leq d_\Gamma j^{-b}$ for some $b>1$, with fixed $c,m,R_0,S_0,a_-,a_+$ and moment and spectral constants. The source condition and covariance comparison imply
\begin{equation}\label{eq:tv_separable_source}
b_c(\xi)\leq\frac{a_+}{a_-}S_0^2,
\qquad \xi>0.
\end{equation}

Let $\vartheta_n\to0$, $n\vartheta_n^2\to\infty$, and $\kappa_n=c\vartheta_n$. Set $R=2(\sqrt m R_0+cR_0^2)+R_0+3$, $\xi_n=c\vartheta_n/(1+6cR)$, and $d_{n,r}=\vartheta_n^2+D_0(\xi_n)/n$. If a measurable approximate minimizer $\widetilde B_n$ has objective gap $\Delta_n=O_p(d_{n,r})$, then, writing $\widetilde e_n=\widetilde B_n-B_0$,
\begin{equation}\label{eq:tv_rates}
\begin{aligned}
\|\mathcal A^{1/2}\widetilde e_n\|_{\mathrm{HS}}^2
&=O_p(d_{n,r}),\\
\|\widetilde e_n\|_{\mathrm{HS}}^2
&=O_p(d_{n,r}/\vartheta_n),\\
|\widetilde e_n|_q^2
&=O_p(d_{n,r}\vartheta_n^{q-1}),
\qquad 0\leq q\leq1.
\end{aligned}
\end{equation}
Moreover,
\begin{equation}\label{eq:tv_rate_dimension}
d_{n,r}\leq\vartheta_n^2+
\frac{C_b r\vartheta_n^{-1/b}+r(m-r)}{n},
\end{equation}
where $C_b$ depends only on the fixed spectral, covariance comparison, and radius constants. In particular, an objective gap of order $O_p(\vartheta_n^2)$ is sufficient and does not require knowledge of the true rank.

If $\mathcal T\preceq L_q\mathcal A^q$ for some $0<q\leq1$, the corresponding intermediate loss bound also applies to ordinary squared $L^2$ coefficient error. For the deterministic choice $\vartheta_n=n^{-b/(2b+1)}$, the bounds become
\[
\begin{aligned}
\|\mathcal A^{1/2}\widetilde e_n\|_{\mathrm{HS}}^2
&=O_p\left(n^{-2b/(2b+1)}\right),\\
|\widetilde e_n|_q^2
&=O_p\left(n^{-b(1+q)/(2b+1)}\right),
\qquad 0\leq q\leq1.
\end{aligned}
\]
\end{corollary}

\begin{remark}
The tangent space $\mathscr T_0$ is determined by $B_0$ and is used only in the analysis, without restricting the estimator. Under the reference covariance $\mathcal A_\Gamma$, the effective dimension in \eqref{eq:tv_reference_dimension} accounts for variation in both the shared coefficient functions and their predictor subspace. For example, when $\Gamma=I_d$ and $\Sigma=I_m$ in a finite dimensional RKHS,
\[
D_0(\xi)=\frac{r(d+m-r)}{1+\xi},
\]
compared with $rd/(1+\xi)$ when the right singular subspace is known. Theorem~\ref{thm:tv_bound} uses this tangent space effective dimension to obtain rank dependent stochastic bounds under covariance comparison and suitable thresholding conditions, although covariance concentration still involves the full effective dimension $N(\xi)$. For fixed $m$, the refinement concerns the stochastic dimension factor rather than the convergence exponent. Exact rank recovery requires additional conditions and is studied separately in Section~\ref{sec:rank_analysis}.
\end{remark}

The following example illustrates the covariance comparison for functional predictors whose correlations vary across spectral modes.

\begin{example}\label{ex:tv_correlated}
Let $m=2$ and let $\{\psi_j\}_{j\geq1}$ be a uniformly bounded continuous orthonormal basis of $L^2[0,1]$. Consider the kernel $K(s,t)=\sum_{j\geq1}\rho_j\psi_j(s)\psi_j(t)$, where $\rho_j>0$ and $\sum_j\rho_j<\infty$. Let $\nu_j>0$ satisfy $\sum_j\nu_j<\infty$, and define the centered Gaussian predictors by
\[
X_p(t)=\sum_{j\geq1}\sqrt{\nu_j}\,\zeta_{jp}\psi_j(t),
\qquad p=1,2,
\]
where the vectors $\zeta_j=(\zeta_{j1},\zeta_{j2})^\prime$ are independent with
\[
\zeta_j\sim N_2(0,\Sigma_j),
\qquad
\Sigma_j=
\begin{pmatrix}
1&\eta_j\\
\eta_j&1
\end{pmatrix}.
\]
Take $\eta_j=1/4$ for odd $j$ and $\eta_j=1/2$ for even $j$. With $\phi_j=\sqrt{\rho_j}\psi_j$, define $\Gamma\phi_j=\rho_j\nu_j\phi_j$. Since the eigenvalues of $\Sigma_j$ lie in $[1/2,3/2]$, the integrated covariance satisfies \eqref{eq:tv_covariance_comparison} with $a_-=1/2$ and $a_+=3/2$. The covariance is not separable because the cross-covariance relative to the common marginal covariance varies across spectral modes.

The kernel is continuous, the predictors have finite $L^2$ second moments, and Gaussianity gives Assumption~\ref{ass:fourth} with $M_4=3$. Choosing $\rho_j=j^{-2\alpha}$ and $\nu_j=j^{-2\beta}$ for $\alpha,\beta>1/2$ yields two-sided eigenvalue decay with exponent $b=2(\alpha+\beta)>2$.

The source condition can also be verified under the covariance comparison. Suppose that $\|B_0\|_{\mathrm{HS}}\leq R_0$ and its left singular vectors satisfy \eqref{eq:sr_directions}. Proposition~\ref{prop:sr_directions} provides a subgradient $G_0\in\partial F_c(B_0)$ and an operator $\overline W_0$ such that
\[
G_0=\mathcal A_\Gamma^{1/2}\overline W_0,
\qquad
\|\overline W_0\|_{\mathrm{HS}}
\leq(1+2cR_0)S_U.
\]
Since $a_-\mathcal A_\Gamma\preceq\mathcal A$, the range factorization of \citet{Douglas1966} gives $G_0=\mathcal A^{1/2}W_0$ for some $W_0$ satisfying
\[
\|W_0\|_{\mathrm{HS}}
\leq\frac{(1+2cR_0)S_U}{\sqrt{a_-}}.
\]
Thus \eqref{eq:sr_source} holds, and finite dimensional spectral spans provide nonempty source classes. Uniform source bounds require the comparison constants to remain uniformly bounded away from zero and infinity, respectively.
\end{example}

\subsection{Sharp minimax exponents on a source class}
To establish optimality under the subgradient source condition, we derive minimax lower bounds on a fixed rank-one source class under a columnwise Gaussian design.
These bounds match the prediction and coefficient convergence exponents established in Corollary~\ref{cor:tv_rates} for fixed $m$.

\begin{theorem}\label{thm:source_minimax}
Fix $c,R_0,S_0,\sigma_0>0$ and $m\geq1$. Suppose that the centered Gaussian functional design has coefficient covariance $\mathcal AH=\Gamma H$, where $\Gamma\phi_j=\tau_j\phi_j$ for a complete orthonormal eigenbasis $\{\phi_j\}$, with
\[
d_-j^{-b}\leq\tau_j\leq d_+j^{-b},
\qquad b>2,
\]
for fixed $0<d_-\leq d_+$. Assume independent $N(0,\sigma_0^2)$ errors and a zero intercept. Suppose that, for some $a\in(0,R_0)$,
\begin{equation}\label{eq:source_slack}
\frac{p'_{1,c}(a)}{\sqrt{\tau_1}}<S_0.
\end{equation}
Define the fixed source class
\[
\mathfrak S_1=
\bigl\{B:\operatorname{rank}(B)=1,\ 
\|B\|_{\mathrm{HS}}\leq R_0,\ 
\exists\,G\in\partial F_c(B),\ W
\text{ with }G=\mathcal A^{1/2}W,\ 
\|W\|_{\mathrm{HS}}\leq S_0\bigr\}.
\]
Then, for every $q\in[0,1]$, there exists $C_q>0$, independent of $n$, such that, for all sufficiently large $n$,
\begin{equation}\label{eq:source_minimax}
\begin{aligned}
\inf_{\widetilde B_n}\sup_{B\in\mathfrak S_1}
\mathbb P_B\bigl\{
|\widetilde B_n-B|_q^2
\geq C_q n^{-b(1+q)/(2b+1)}
\bigr\}
\geq\frac14.
\end{aligned}
\end{equation}
The infimum is over all measurable $\mathcal H_K^m$-valued estimators based on the full observations, without a rank constraint.
\end{theorem}

The strict source slack condition \eqref{eq:source_slack} permits perturbations within a fixed source class, a property not guaranteed by nonemptiness alone.
Together with Corollary~\ref{cor:tv_rates}, Theorem~\ref{thm:source_minimax} establishes sharp minimax convergence exponents in probability on this class.
These are $2b/(2b+1)$ for squared prediction loss and $b(1+q)/(2b+1)$ for squared intermediate loss, including Hilbert--Schmidt loss at $q=0$.
The same exponents hold for the corresponding source classes of rank at most any fixed $1\leq r\leq m$, since they contain $\mathfrak S_1$ and the upper bounds hold uniformly for fixed $m$.
Optimality for ordinary squared $L^2$ coefficient loss additionally requires matching upper and lower operator comparisons.

\section{Rank selection and its limits}
\label{sec:rank_analysis}

Recovering the rank of the coefficient operator depends on how much the predictors vary in each of its signal directions.
Under columnwise covariance, we give a sufficient condition for rank recovery in terms of the smallest nonzero singular value of the covariance weighted coefficient.
We first show why this weighting matters by constructing rank one signals of fixed RKHS norm that the estimator selects as zero with probability tending to one.
Throughout this section, $\widehat B_n$ is the exact minimizer of the centered empirical squared loss plus the matrix elastic net penalty $\mathcal P_{\vartheta_n,\kappa_n}$, with deterministic $\vartheta_n,\kappa_n>0$.

\subsection{Selection at zero and uniform prediction}
\label{subsec:sp_tradeoff}
\label{subsec:zero_selection}

Let $Z_i=\iota^*\mathbf X_i$ be the integrated predictor and write $\widetilde Z_i=Z_i-\overline Z$ and $\widetilde Y_i=Y_i-\overline Y$.
Their empirical cross covariance $Q_n=n^{-1}\sum_{i=1}^n\widetilde Y_i\widetilde Z_i$ determines when the fitted coefficient is zero.

\begin{proposition}\label{prop:tp_zero}
For every sample and every $\vartheta_n,\kappa_n>0$, the exact minimizer satisfies
\begin{equation}\label{eq:tp_zero}
\widehat B_n=0 \quad\Longleftrightarrow\quad 2\|Q_n\|_{\mathrm{op}}\leq\vartheta_n.
\end{equation}
Suppose in addition that $B_0=0$, the observations are independent and identically distributed, Assumption~\ref{ass:noise} holds, and $\operatorname{Tr}(\mathcal A)<\infty$.
Then
\begin{equation}\label{eq:tp_null_probability}
\mathbb P_0(\widehat B_n\ne0)
\leq\frac{4\sigma^2(n-1)\operatorname{Tr}(\mathcal A)}{n^2\vartheta_n^2}
\leq\frac{4\sigma^2\operatorname{Tr}(\mathcal A)}{n\vartheta_n^2}.
\end{equation}
Consequently, $\sqrt n\,\vartheta_n\to\infty$ suffices for $\mathbb P_0(\widehat B_n=0)\to1$ for every positive sequence $\kappa_n$.
\end{proposition}

To examine the prediction cost of this threshold, fix $m\geq2$, $b>2$, $R>0$, and a uniformly bounded orthonormal basis $\{\psi_j\}_{j\geq1}$ of continuous functions in $L^2(T)$.
Take $K(s,t)=\sum_{j\geq1}j^{-b/2}\psi_j(s)\psi_j(t)$ and define independent Gaussian predictors by
\begin{equation}\label{eq:sp_design}
X_{ip}(t)=\sum_{j\geq1}j^{-b/4}\xi_{ijp}\psi_j(t),
\end{equation}
where the $\xi_{ijp}$ are independent standard normal variables.
The errors are independent $N(0,\sigma^2)$ variables, independent of the predictors, with $\sigma>0$.
We take the true intercept to be zero and estimate it by centering as in the general model.
The functions $\phi_j=j^{-b/4}\psi_j$ form an orthonormal basis of $\mathcal H_K$.
Writing $\Gamma\phi_j=\tau_j\phi_j$ with $\tau_j=j^{-b}$, the feature covariance satisfies
\begin{equation}\label{eq:sp_covariance}
\mathcal A B=\Gamma B.
\end{equation}
In this design the operator $\mathcal T=\iota^*\iota$ that determines squared $L^2$ coefficient loss equals $\mathcal A^{1/2}$.
For a signal $B_0=s\phi_jv^*$ with $s>0$ and $\|v\|=1$, the population fit is zero exactly when $2s\tau_j\leq\vartheta$.

Write $\mathcal E_{B_0}(B)=\|\mathcal A^{1/2}(B-B_0)\|_{\mathrm{HS}}^2$ for the squared prediction loss of the coefficient and let $\mathcal B_1(R)$ consist of the rank one coefficients with Hilbert--Schmidt norm at most $R$.
The next result concerns the empirical fit under the same predictor distribution for every $n$.

\begin{theorem}\label{thm:sp_alternatives}
Under \eqref{eq:sp_design}, $\mathbb P_0(\widehat B_n=0)\to1$ if and only if $\sqrt n\,\vartheta_n\to\infty$.
Suppose $\vartheta_n\to0$ and $n\vartheta_n^2\to\infty$.
For a fixed unit vector $v\in\mathbb R^m$, set $j_n=\lceil(4R/\vartheta_n)^{1/b}\rceil$ and $B_{0,n}=R\phi_{j_n}v^*$.
Then $B_{0,n}\in\mathcal B_1(R)$ has nonzero singular value $R$, and
\begin{equation}\label{eq:sp_zero_probability}
\mathbb P_{B_{0,n}}(\widehat B_n\ne0)=O\bigl((n\vartheta_n^2)^{-1}\bigr).
\end{equation}
On the event $\{\widehat B_n=0\}$, the losses satisfy
\begin{equation}\label{eq:sp_loss_lower}
\begin{aligned}
\mathcal E_{B_{0,n}}(\widehat B_n)&=R^2\tau_{j_n}\asymp\vartheta_n,\\
\|\widehat\beta_n-\beta_{0,n}\|_2^2&=R^2\sqrt{\tau_{j_n}}\asymp\sqrt{\vartheta_n}.
\end{aligned}
\end{equation}
Put $\eta_n=n^{-b/(b+1)}$.
For this estimator, any deterministic positive tuning that gives $\mathbb P_0(\widehat B_n=0)\to1$ precludes a uniform $O_p(\eta_n)$ bound for squared prediction loss over $\mathcal B_1(R)$.
It also precludes a uniform $O_p(\eta_n^{1/2})$ bound for squared $L^2$ coefficient loss over the same class.
\end{theorem}

For these alternatives the observable singular value is $R\tau_{j_n}\leq\vartheta_n/4$, even though the coefficient singular value stays equal to $R$.
When $0<\kappa_n\leq C\vartheta_n$, the prediction loss in \eqref{eq:sp_loss_lower} attains the order of the upper bound in Corollary~\ref{cor:rc_estimation} on the ball of radius $R$.

\subsection{Observable signals and rank consistency}
\label{subsec:cs_signal}
\label{subsec:rc_consistency}

For positive rank recovery we impose the additional columnwise covariance condition
\begin{equation}\label{eq:cs_covariance}
\mathcal A B=\Gamma B\quad\text{for every }B:\mathbb R^m\to\mathcal H_K,
\end{equation}
where $\Gamma$ is positive, injective, and trace class.
This means that feature coordinates have zero cross-covariances and a common within-coordinate covariance.
It is stronger than the design conditions used for prediction and is not implied by the covariance comparison of Section~\ref{sec:structured_estimation}.
For $B_0$ of rank $r\geq1$, define $d_\Gamma(B_0)=s_r(\Gamma B_0)$.
Injectivity makes this number positive at each fixed $B_0$, but not uniformly positive over an RKHS ball.
The following subgradient bound controls a direction missing from the fitted coefficient.

\begin{lemma}\label{lem:cs_subgradient}
For $G\in\partial\mathcal P_{\vartheta,\kappa}(B)$ with $\vartheta,\kappa>0$ and every $v\in\ker B$,
\begin{equation}\label{eq:cs_subgradient}
\|Gv\|_K\leq\vartheta\|v\|.
\end{equation}
\end{lemma}

This bound gives a population criterion for retaining every signal direction.

\begin{proposition}\label{prop:cs_population}
Under \eqref{eq:cs_covariance}, let $B_*$ minimize $\|\mathcal A^{1/2}(B-B_0)\|_{\mathrm{HS}}^2+\mathcal P_{\vartheta,\kappa}(B)$.
If $\operatorname{rank}(B_0)=r$, then $\operatorname{rank}(B_*)\leq r$.
Equality holds whenever
\begin{equation}\label{eq:cs_population_condition}
d_\Gamma(B_0)>\vartheta/2.
\end{equation}
\end{proposition}

For sample statements retain $N_n=n^{-1}\sum_i\varepsilon_i\widetilde Z_i$ and $\widehat{\mathcal A}_c=n^{-1}\sum_i\widetilde Z_i\otimes\widetilde Z_i$.
The latter acts on the Hilbert space of coefficient operators.
Its operator norm is distinct from the norm of a coefficient map from $\mathbb R^m$ to $\mathcal H_K$.

\begin{theorem}\label{thm:cs_underestimation}
Assume independent and identically distributed observations satisfying Assumptions~\ref{ass:noise}--\ref{ass:fourth}, \eqref{eq:cs_covariance}, $\|B_0\|_{\mathrm{HS}}\leq R_0$, and $0<\kappa_n\leq C\vartheta_n$ for fixed $C<\infty$.
Set $T_A=\operatorname{Tr}(\mathcal A)$, $Q_0=\sqrt mR_0+CR_0^2$, and $M=2(Q_0+R_0)$.
If $r=\operatorname{rank}(B_0)\geq1$ and $a_n=d_\Gamma(B_0)-\vartheta_n/2>0$, then
\begin{equation}\label{eq:cs_probability}
\mathbb P\{\operatorname{rank}(\widehat B_n)<r\}
\leq\frac{16\sigma^2T_A}{n\vartheta_n^2}
+\frac{4\sigma^2T_A+16M^2M_4T_A^2}{na_n^2}
+\frac{4MT_A}{na_n}.
\end{equation}
In particular, if $\vartheta_n\to0$, $n\vartheta_n^2\to\infty$, and
\begin{equation}\label{eq:cs_margin}
d_\Gamma(B_0)\geq(1/2+\epsilon)\vartheta_n
\end{equation}
for fixed $\epsilon>0$, the underestimation probability is $O((n\vartheta_n^2)^{-1})$ uniformly over this radius and margin class with fixed moment and covariance constants.
\end{theorem}

The margin has an explicit form for signals in covariance eigendirections.

\begin{example}
If $\Gamma\phi_j=\tau_j\phi_j$ and $B_0=\sum_{\ell=1}^r s_\ell\phi_{j_\ell}v_\ell^*$ with distinct $j_\ell$, positive $s_\ell$, and orthonormal $v_\ell$, then $d_\Gamma(B_0)=\min_\ell\tau_{j_\ell}s_\ell$.
Thus the margin measures both coefficient size and observability.
The alternatives in Theorem~\ref{thm:sp_alternatives} have $d_\Gamma(B_{0,n})\leq\vartheta_n/4$.
\end{example}

Excluding spurious directions requires a separate perturbation argument, because the empirical covariance generally does not act columnwise even under \eqref{eq:cs_covariance}.
Let $G_*=2\mathcal A(B_0-B_*)$, $G_n=2N_n-2\widehat{\mathcal A}_c(\widehat B_n-B_0)$, and $E_*=N_n-(\widehat{\mathcal A}_c-\mathcal A)(B_*-B_0)$.
These first two operators are penalty subgradients.
The population projection argument gives $\operatorname{rank}(G_*)\leq r$.

\begin{proposition}\label{prop:rc_perturbation}
In this columnwise setting, suppose $\|B_*\|_{\mathrm{op}},\|\widehat B_n\|_{\mathrm{op}}\leq R$, and let $k_R$ be as in \eqref{eq:rc_curvature}.
Then
\begin{equation}\label{eq:rc_gradient_distance}
\|G_n-G_*\|_{\mathrm{op}}
\leq\left(2+\sqrt{\frac{2\|\widehat{\mathcal A}_c\|_{\mathrm{op}}}{k_R}}\right)\|E_*\|_{\mathrm{HS}}.
\end{equation}
If the right side is smaller than $\vartheta$, then $\operatorname{rank}(\widehat B_n)\leq r$.
\end{proposition}

\begin{theorem}\label{thm:rc_consistency}
Suppose the observations are independent and identically distributed, Assumptions~\ref{ass:noise} and~\ref{ass:fourth} hold, and the covariance satisfies the columnwise condition~\eqref{eq:cs_covariance}.
Let $r=\operatorname{rank}(B_0)\geq1$ and suppose that $\|B_0\|_{\mathrm{HS}}\leq R_0$ and $0<\kappa_n\leq C\vartheta_n$ for fixed $R_0,C<\infty$.
Write $T=\operatorname{Tr}(\mathcal A)$, $Q_0=\sqrt mR_0+CR_0^2$, $D=Q_0+R_0$, $R=2Q_0+R_0$, and $H=\|\mathcal A\|_{\mathrm{op}}+1$.
Set $k_n=2\kappa_n/(1+6\kappa_nR/\vartheta_n)$ and $x_n=\vartheta_n/(2+\sqrt{2H/k_n})$.
Then
\begin{equation}\label{eq:rc_over_probability}
\begin{aligned}
\mathbb P\{\operatorname{rank}(\widehat B_n)>r\}
\leq{}&\frac{16\sigma^2T}{n\vartheta_n^2}+\frac{4M_4T^2+2T}{n}\\
&+\frac{4\sigma^2T+16D^2M_4T^2}{nx_n^2}+\frac{4DT}{nx_n}.
\end{aligned}
\end{equation}
If also $\vartheta_n\to0$, $n\kappa_n\vartheta_n^2\to\infty$, and the margin condition~\eqref{eq:cs_margin} holds for fixed $\epsilon>0$, then
\begin{equation}\label{eq:rc_rank_rate}
\mathbb P\{\operatorname{rank}(\widehat B_n)\ne r\}
=O\!\left((n\kappa_n\vartheta_n^2)^{-1}\right)=o(1).
\end{equation}
The conclusion is uniform with fixed radius, moment, covariance, $m,C$, and $\epsilon$ constants.
\end{theorem}

For example, $\kappa_n=c\vartheta_n$ and $\vartheta_n=n^{-a}$ with $c>0$ and $0<a<1/3$ give rank error probability $O(n^{-1+3a})$ under the margin.
Every fixed nonzero $B_0$ eventually satisfies that margin because $d_\Gamma(B_0)>0$.
The calibration is sufficient, and its necessity is not established.
The following estimation bound does not require columnwise covariance or a signal margin.

\begin{corollary}\label{cor:rc_estimation}
For the exact estimator, assume independent and identically distributed observations satisfying Assumptions~\ref{ass:noise}--\ref{ass:fourth}, $\|B_0\|_{\mathrm{HS}}\leq R_0$, $0<\kappa_n\leq C\vartheta_n$, $\vartheta_n\to0$, and $n\vartheta_n^2\to\infty$.
Then
\begin{equation}\label{eq:rc_prediction}
\begin{aligned}
\|\mathcal A^{1/2}(\widehat B_n-B_0)\|_{\mathrm{HS}}^2&=O_p(\vartheta_n),\\
\|\widehat B_n-B_0\|_{\mathrm{HS}}&=O_p(1).
\end{aligned}
\end{equation}
For $0<q\leq1$, squared intermediate error is $O_p(\vartheta_n^q)$, as is ordinary squared $L^2$ error under $\mathcal T\preceq L_q\mathcal A^q$.
The bounds are uniform with fixed radius, moment, trace, and link constants.
\end{corollary}

The source condition provides sharper estimation bounds when combined with the selection calibration.

\begin{corollary}\label{cor:sr_joint}
Under Theorem~\ref{thm:sr_rates}, additionally assume \eqref{eq:cs_covariance}, $r=\operatorname{rank}(B_0)\geq1$, \eqref{eq:cs_margin}, and $n\vartheta_n^3\to\infty$.
Then
\begin{align*}
\mathbb P\{\operatorname{rank}(\widehat B_n)\ne r\}&=O((n\vartheta_n^3)^{-1}),\\
\|\mathcal A^{1/2}e_n\|_{\mathrm{HS}}^2&=O_p(\vartheta_n^2),\\
\|e_n\|_{\mathrm{HS}}^2&=O_p(\vartheta_n),\\
|e_n|_q^2&=O_p(\vartheta_n^{1+q}),\qquad 0\leq q\leq1.
\end{align*}
Under the upper operator link the ordinary squared $L^2$ error is $O_p(\vartheta_n^{1+q})$.
For $\vartheta_n=n^{-a}$ with $0<a<1/3$, these orders become $O(n^{-1+3a})$, $O_p(n^{-2a})$, and $O_p(n^{-a(1+q)})$ for rank error, squared prediction error, and squared $L^2$ error, respectively.
\end{corollary}

The positive results separate an observable margin, which prevents loss of genuine directions, from sufficient curvature and thresholding, which exclude spurious directions.
They preserve all sample directions in the optimization and impose no coercivity on an infinite dimensional tangent space.
Section~\ref{sec:linear_inference} instead studies inference for a fixed linear functional without requiring rank recovery.

\section{Inference for linear functionals}
\label{sec:linear_inference}
We develop confidence intervals for regular linear functionals of the coefficient at the parametric rate, even when the coefficient estimator converges more slowly.
The procedure combines a preliminary coefficient estimator with a bias correction based on an estimated Riesz score.
Related work on functional regression includes confidence intervals for the regression mean \citep{SC2015} and tests of subsets of functional coefficients \citep{XY2021}.
Our approach is also related to bias correction in inverse problems \citep{FHV2017}, augmented minimax linear estimation \citep{HW2021}, and regularized estimation of Riesz representers \citep{CNS2022,Singh2021}.
Using the geometry of the integrated covariance operator, we establish asymptotic normality, consistent variance estimation, and uniform asymptotic coverage without requiring consistent rank recovery or a source condition on the true coefficient.
Throughout this section, the functional predictors are assumed to be fully observed.

\subsection{Target functionals and covariance geometry}
Let $Z=\iota^*\mathbf X$, so that $Z-\mathbb EZ$ has covariance operator $\mathcal A$.
For a fixed $h\in\mathcal H$, we consider the linear functional $\theta_h(B_0)=\langle h,B_0\rangle_{\mathrm{HS}}$.
For example, $\sum_{p=1}^m\int_T w_p(t)\beta_{0p}(t)\,dt$ has representer $h=\iota^*w$ for fixed $w\in L^2(T;\mathbb R^m)$.
For pointwise evaluation $\beta_{0p}(t_0)$, the representer has $p$th component $K(t_0,\cdot)$ and all other components zero.
The inference results below apply to linear functionals whose representers satisfy the regularity condition
\begin{equation}\label{eq:inf_regular}
h\in\operatorname{Ran}(\mathcal A^{1/2}).
\end{equation}
Condition~\eqref{eq:inf_regular} imposes a restriction on the functional rather than on $B_0$.
Let $g_h$ be the unique solution of $h=\mathcal A^{1/2}g_h$ in $(\ker\mathcal A)^\perp$.
Denote by $(\tau_j,e_j)$ the positive eigenpairs of $\mathcal A$, where the $e_j$ form an orthonormal basis of $(\ker\mathcal A)^\perp$, and write $h_j=\langle h,e_j\rangle_{\mathrm{HS}}$.
Condition~\eqref{eq:inf_regular} is equivalent to $h\perp\ker\mathcal A$ and $\sum_jh_j^2/\tau_j<\infty$.
The corresponding Riesz score is
\begin{equation}\label{eq:inf_riesz}
q_h(Z)=\sum_j\frac{h_j}{\tau_j}\langle Z-\mathbb EZ,e_j\rangle_{\mathrm{HS}},
\end{equation}
where the sum extends over the positive eigenvalues and converges in $L^2(P_Z)$.
We have $\mathbb E q_h(Z)=0$ and $\mathbb E\{q_h(Z)^2\}=\|g_h\|_{\mathrm{HS}}^2$.
Moreover, for every $B\in\mathcal H$,
\[
\mathbb E\{q_h(Z)\langle Z-\mathbb EZ,B\rangle_{\mathrm{HS}}\}
=\langle h,B\rangle_{\mathrm{HS}}.
\]
The score $q_h(Z)$ need not admit a representation of the form $\langle Z-\mathbb EZ,v\rangle_{\mathrm{HS}}$ with $v\in\mathcal H$, since \eqref{eq:inf_regular} does not require $h\in\operatorname{Ran}(\mathcal A)$.

To estimate the Riesz score, we use regularized inverses of the covariance operators.
For $\rho>0$, define $v_\rho=(\mathcal A+\rho I)^{-1}h$.
Given a sample of size $s$ with centered empirical feature covariance $\widehat{\mathcal A}_{c,s}$, set $\rho=s^{-1}$ and define $\widehat v_s=(\widehat{\mathcal A}_{c,s}+\rho I)^{-1}h$.

\begin{lemma}\label{lem:inf_resolvent}
Suppose that the observations are independent and identically distributed under the basic functional model, Assumption~\ref{ass:fourth} holds, and $h$ satisfies \eqref{eq:inf_regular}. Then, as $\rho\to0$,
\begin{equation}\label{eq:inf_boundary_bias}
\begin{aligned}
N(\rho)&=o(\rho^{-1/2}),\\
\|h-\mathcal A v_\rho\|_{\mathrm{HS}}&=o(\rho^{1/2}),\\
\|\langle Z-\mathbb EZ,v_\rho\rangle_{\mathrm{HS}}-q_h(Z)\|_{L^2(P_Z)}&\to0.
\end{aligned}
\end{equation}
Moreover, with $\rho=s^{-1}$, as $s\to\infty$,
\begin{equation}\label{eq:inf_directional_covariance}
\|(\mathcal A+\rho I)^{1/2}(\widehat v_s-v_\rho)\|_{\mathrm{HS}}
=O_p\!\left(\sqrt{\frac{N(\rho)}{s}}\right).
\end{equation}
We also have $|\langle\overline Z_s-\mathbb EZ,\widehat v_s\rangle_{\mathrm{HS}}|=O_p(s^{-1/2})$. Consequently,
\[
\|\langle Z-\overline Z_s,\widehat v_s\rangle_{\mathrm{HS}}-q_h(Z)\|_{L^2(P_Z)}=o_p(1),
\]
where the $L^2(P_Z)$ norm is evaluated conditionally on the sample used to construct $\widehat v_s$.
\end{lemma}
The effective dimension bound in \eqref{eq:inf_boundary_bias} follows from the summability condition $\sum_j\sqrt{\tau_j}<\infty$ established in Proposition~\ref{prop:mr_spectral_upper}, without requiring polynomial eigenvalue decay.
The regularization bias is controlled directly, without requiring a polynomial convergence rate for the population regularized score to $q_h$.

\subsection{Bias correction and confidence intervals}
Partition the observations into a fixed number $J\geq2$ of deterministic folds $I_1,\ldots,I_J$, with $|I_\ell|/n\to\pi_\ell\in(0,1)$ for $\ell=1,\ldots,J$.
Let $s_\ell=n-|I_\ell|$ and use the subscript $-\ell$ to denote quantities computed from observations outside $I_\ell$.
For a fixed $R\geq R_0$, let $\widetilde B_{-\ell}$ be a measurable feasible approximate minimizer of
\begin{equation}\label{eq:inf_bounded_pilot}
\min_{\|B\|_{\mathrm{HS}}\leq R}
\left\{
\frac1{s_\ell}\sum_{i\notin I_\ell}
\big[Y_i-\overline Y_{-\ell}-\langle Z_i-\overline Z_{-\ell},B\rangle_{\mathrm{HS}}\big]^2
+s_\ell^{-1/2}P_\ell(B)
\right\},
\end{equation}
with objective gap $\Delta_{-\ell}=O_p(s_\ell^{-1/2})$.
Here $P_\ell$ is any of the induced penalties with bounded shape parameter or, more generally, a nonnegative, convex and weakly lower semicontinuous penalty satisfying $\sup_{\|B\|_{\mathrm{HS}}\leq R_0}P_\ell(B)\leq Q_0$ for some fixed $Q_0<\infty$.
The corresponding intercept estimator is $\widetilde\alpha_{-\ell}=\overline Y_{-\ell}-\langle\overline Z_{-\ell},\widetilde B_{-\ell}\rangle_{\mathrm{HS}}$.
Corollary~\ref{cor:inf_original_pilots} extends the inference results to the original unrestricted estimators under their prediction-rate calibration.

Using the same training observations, set $\rho_\ell=s_\ell^{-1}$ and define
\begin{equation}\label{eq:inf_dual_fit}
\widehat v_{-\ell,h}=(\widehat{\mathcal A}_{c,-\ell}+\rho_\ell I)^{-1}h.
\end{equation}
For $i\in I_\ell$, define the estimated Riesz score $\widehat q_{i,h}=\langle Z_i-\overline Z_{-\ell},\widehat v_{-\ell,h}\rangle_{\mathrm{HS}}$ and the residual $\widehat\varepsilon_i=Y_i-\widetilde\alpha_{-\ell}-\langle Z_i,\widetilde B_{-\ell}\rangle_{\mathrm{HS}}$.
The bias-corrected estimator of $\theta_h(B_0)$ is
\begin{equation}\label{eq:inf_estimator}
\widehat\theta_h=\sum_{\ell=1}^J\frac{|I_\ell|}{n}
\left\{\langle h,\widetilde B_{-\ell}\rangle_{\mathrm{HS}}
+\frac{1}{|I_\ell|}\sum_{i\in I_\ell}\widehat q_{i,h}\widehat\varepsilon_i\right\}.
\end{equation}
We estimate the asymptotic variance of $\sqrt n\{\widehat\theta_h-\theta_h(B_0)\}$ by
\begin{equation}\label{eq:inf_variance}
\widehat V_h=\frac1n\sum_{i=1}^n\widehat q_{i,h}^{\,2}\widehat\varepsilon_i^{\,2}.
\end{equation}
In \eqref{eq:inf_estimator}, the coefficient and score fits may use the same training sample because separate observations are used to evaluate the correction.
This independence permits the conditional second-moment bound \eqref{eq:inf_validation_product} in the proof.

\begin{theorem}\label{thm:inf_clt}
Suppose that the observations are independent and identically distributed under the basic functional model, Assumptions~\ref{ass:noise}--\ref{ass:radius} hold, and $h$ satisfies \eqref{eq:inf_regular}. Consider the estimator defined by \eqref{eq:inf_bounded_pilot}--\eqref{eq:inf_variance} and suppose $V_h=\mathbb E\{\varepsilon^2q_h(Z)^2\}>0$. Then
\begin{equation}\label{eq:inf_expansion}
\sqrt n\{\widehat\theta_h-\theta_h(B_0)\}
=\frac1{\sqrt n}\sum_{i=1}^n\varepsilon_iq_h(Z_i)+o_p(1).
\end{equation}
Moreover, $\widehat V_h\to V_h$ in probability and
\begin{equation}\label{eq:inf_student}
\frac{\sqrt n\{\widehat\theta_h-\theta_h(B_0)\}}{\sqrt{\widehat V_h}}
\xrightarrow{d}N(0,1).
\end{equation}
For a fixed joint law of $(\mathbf X,\varepsilon)$ and a fixed target $h$, if the objective-gap bounds hold uniformly over $\|B_0\|_{\mathrm{HS}}\leq R_0$ and $\alpha_0\in\mathbb R$, then the remainder in \eqref{eq:inf_expansion} and the variance consistency are uniform over this class. In particular, for $0<\gamma<1$,
\begin{equation}\label{eq:inf_uniform_coverage}
\sup_{\substack{\|B_0\|_{\mathrm{HS}}\leq R_0\\\alpha_0\in\mathbb R}}
\left|\mathbb P_{\alpha_0,B_0}\!\left\{
|\widehat\theta_h-\theta_h(B_0)|\leq z_{1-\gamma/2}\sqrt{\widehat V_h/n}
\right\}-(1-\gamma)\right|\to0,
\end{equation}
where $z_{1-\gamma/2}$ is the $(1-\gamma/2)$ quantile of the standard normal distribution.
\end{theorem}

The following corollary extends the inference results to the original unrestricted estimators.

\begin{corollary}\label{cor:inf_original_pilots}
The conclusions of Theorem~\ref{thm:inf_clt} remain valid if each bounded pilot is replaced by a measurable unrestricted approximate minimizer satisfying the conditions of Theorem~\ref{thm:shared_prediction_rate} on its training sample, with $\mu_{-\ell}=c s_\ell^{-b/(b+1)}$ and $\Delta_{-\ell}=O_p(\mu_{-\ell})$. Uniform coverage holds when the objective-gap bounds hold uniformly and the penalty growth constants are fixed. For either pilot construction, the same conclusions hold if $\widehat v_{-\ell,h}$ is replaced by an approximate solution $\widetilde v_{-\ell,h}$ satisfying
\begin{equation}\label{eq:inf_solve_residual}
\|h-(\widehat{\mathcal A}_{c,-\ell}+\rho_\ell I)\widetilde v_{-\ell,h}\|_{\mathrm{HS}}
=O_p(s_\ell^{-1}),
\end{equation}
provided that this residual bound also holds uniformly for the uniform conclusions.
\end{corollary}

The dual estimator in \eqref{eq:inf_dual_fit} admits a finite dimensional representation.
Define the operator $\mathsf D_{-\ell}:\mathcal H\to\mathbb R^{s_\ell}$ by $\mathsf D_{-\ell}B=s_\ell^{-1/2}(\langle Z_i-\overline Z_{-\ell},B\rangle_{\mathrm{HS}})_{i\notin I_\ell}$.
Since $\widehat{\mathcal A}_{c,-\ell}=\mathsf D_{-\ell}^*\mathsf D_{-\ell}$, we have
\begin{equation}\label{eq:inf_finite_dual}
\widehat v_{-\ell,h}=\rho_\ell^{-1}
\left\{h-\mathsf D_{-\ell}^*(\mathsf D_{-\ell}\mathsf D_{-\ell}^*+\rho_\ell I)^{-1}\mathsf D_{-\ell}h\right\}.
\end{equation}
The linear solve in \eqref{eq:inf_finite_dual} uses only the training observations, and its accuracy can be checked by the residual in \eqref{eq:inf_solve_residual}.
The projection argument in Proposition~\ref{prop:mr_representer} also gives a finite dimensional representation for the constrained spectral pilots.
Thus the inference procedure requires neither estimation of population eigenfunctions nor rank selection.

The following result extends the inference procedure to several linear functionals.

\begingroup\setlength{\emergencystretch}{1.5em}
\begin{corollary}\label{cor:inf_joint}
Let $d$ be fixed and let $h_1,\ldots,h_d$ satisfy \eqref{eq:inf_regular}. Under the conditions of Theorem~\ref{thm:inf_clt} or Corollary~\ref{cor:inf_original_pilots} for these targets, define $\widehat\theta=(\widehat\theta_{h_1},\ldots,\widehat\theta_{h_d})'$ and $\theta_0=(\theta_{h_1}(B_0),\ldots,\theta_{h_d}(B_0))'$. Let $q=(q_{h_1}(Z),\ldots,q_{h_d}(Z))'$ and $\Sigma=\mathbb E(\varepsilon^2qq')$. Then
\[
\sqrt n(\widehat\theta-\theta_0)\xrightarrow{d}N_d(0,\Sigma),
\]
and $\widehat\Sigma=n^{-1}\sum_{i=1}^n\widehat\varepsilon_i^{\,2}\widehat q_i\widehat q_i'$ is consistent, where $\widehat q_i=(\widehat q_{i,h_1},\ldots,\widehat q_{i,h_d})'$. If $\Sigma$ is positive definite, then
\[
n(\widehat\theta-\theta_0)'\widehat\Sigma^{-1}(\widehat\theta-\theta_0)\xrightarrow{d}\chi_d^2.
\]
The corresponding confidence ellipsoid has asymptotically correct coverage uniformly over $\|B_0\|_{\mathrm{HS}}\leq R_0$ and $\alpha_0\in\mathbb R$ under the uniformity conditions of Theorem~\ref{thm:inf_clt} or Corollary~\ref{cor:inf_original_pilots}.
\end{corollary}
\endgroup

\subsection{The information bound when rank is unknown}
Condition~\eqref{eq:inf_regular} is the usual range condition for regular estimation in inverse problems \citep{Trabs2015}.
We establish its necessity when the coefficient rank is unknown.
An estimator $T_n$ is asymptotically linear at $(\alpha_0,B_0)$ if
\[
\sqrt n\{T_n-\theta_h(B_0)\}
=\frac1{\sqrt n}\sum_{i=1}^n\varphi(\mathbf X_i,\varepsilon_i)+o_p(1)
\]
for a mean zero square integrable influence function $\varphi$.
The estimator is regular along a path $(\alpha_t,B_t)$ through $(\alpha_0,B_0)$ if, for every fixed $a\in\mathbb R$, the limiting distribution of $\sqrt n\{T_n-\theta_h(B_{a/\sqrt n})\}$ under $(\alpha_{a/\sqrt n},B_{a/\sqrt n})$ coincides with its limiting distribution at $(\alpha_0,B_0)$.
The following result requires regularity only along paths with rank-one coefficient increments.

\begin{theorem}\label{thm:inf_rank_information}
Fix a design satisfying the basic functional model and suppose the errors are independent of the predictors and distributed as $N(0,\sigma_0^2)$, with $\sigma_0>0$. Let $\|B_0\|_{\mathrm{HS}}<R_0$ and $\operatorname{rank}(B_0)=r$. Suppose an asymptotically linear estimator of $\theta_h(B_0)$ with influence function $\varphi$ is regular along every path
\begin{equation}\label{eq:inf_rank_paths}
\begin{aligned}
B_t&=B_0+tH,\\
\alpha_t&=\alpha_0-t\langle\mathbb EZ,H\rangle_{\mathrm{HS}},
\end{aligned}
\end{equation}
where $H:\mathbb R^m\to\mathcal H_K$ has rank one. Then condition~\eqref{eq:inf_regular} is necessary and
\begin{equation}\label{eq:inf_information}
\mathbb E\varphi^2\geq\sigma_0^2\|g_h\|_{\mathrm{HS}}^2,
\end{equation}
with equality if and only if $\varphi=\varepsilon q_h(Z)$ almost surely. Under the assumptions of Theorem~\ref{thm:inf_clt}, the proposed estimator attains this bound and is regular along these paths. Since each path has coefficient rank at most $\min(m,r+1)$, the same information bound applies within a model allowing one additional rank above that of $B_0$.
\end{theorem}

The information bound shows that low rank alone does not reduce the asymptotic variance bound when the rank is unknown.
An oracle with known coefficient subspaces restricts the admissible local alternatives and therefore defines a different information problem.

The following example illustrates the distinction between \eqref{eq:inf_regular} and stronger range conditions.

\begin{example}\label{ex:inf_boundary}
Consider a columnwise design with $\Gamma\phi_j=j^{-b}\phi_j$ for $b>2$. For a fixed unit vector $v\in\mathbb R^m$, let
\[
h=\sum_{j\geq2}\frac{j^{-(b+1)/2}}{\log(j+1)}\phi_jv^*.
\]
Then $h\in\operatorname{Ran}(\mathcal A^{1/2})$, since $\sum_{j\geq2}\{j\log^2(j+1)\}^{-1}<\infty$. However, for every $\delta>0$, the squared norm of a putative preimage under $\mathcal A^{1/2+\delta}$ is
\[
\sum_{j\geq2}\frac{j^{2b\delta-1}}{\log^2(j+1)}=\infty.
\]
Consequently, $h\notin\operatorname{Ran}(\mathcal A^{1/2+\delta})$ for every $\delta>0$, although it satisfies the regularity condition of Theorem~\ref{thm:inf_clt}.
\end{example}

\section{Simulation study}\label{sec:simulation}

We compare the three spectral estimators with four functional regression methods that use smoothness, predictor selection, or proportional coefficient shapes.
The design separates two features that need not coincide: how many predictors have nonzero coefficients and how many functions are needed to span those coefficients.
We compare prediction and integrated coefficient error on the same simulated samples.

\subsection{Data generating mechanisms}\label{subsec:simulation_design}

Let $\psi_j(t)=\sqrt{2}\sin(j\pi t)$, $j\geq1$, be the orthonormal sine basis on $[0,1]$, and take $\rho_j=\nu_j=(1+j^2)^{-1}$.
The six predictor curves have expansions $X_{ip}(t)=\sum_{j=1}^{64}x_{ijp}\psi_j(t)$, where the vectors $x_{ij}=(x_{ij1},\ldots,x_{ij6})'$ are independent across subjects and modes, with $x_{ij}\sim N_6(0,\nu_j\Sigma_j)$.
The columnwise design takes $\Sigma_j=I_6$.
In the nonseparable design, $(\Sigma_j)_{pq}=r_j^{|p-q|}$, where $r_j=0.2$ for odd $j$ and $0.6$ for even $j$.
Thus individual predictors have the same marginal covariance in the two designs, but in the second their cross-covariances vary by mode.

We take $\beta_{0p}(t)=\sum_{j=1}^{12}\sqrt{\rho_j}B_{jp}\psi_j(t)$, where the $12\times6$ matrix $B=U\operatorname{diag}(s_1,\ldots,s_r)V'$ describes the coefficient operator in RKHS coordinates.
To obtain $U$ and the active row block $V_{S,\cdot}$, we orthonormalize the columns of independent standard Gaussian matrices of sizes $12\times r$ and $|S|\times r$, respectively, and set all other rows of $V$ to zero.
We put $s_\ell=\ell^{-1/2}/(\sum_{k=1}^r k^{-1})^{1/2}$, so that $\sum_{\ell=1}^r s_\ell^2=1$.
One draw of $B$ for each structure is held fixed across both covariance designs, all sample sizes, and all replications.
All six predictors are active in the dense shared and dense full-rank structures, with coefficient ranks two and six, respectively.
In both sparse structures only predictors $1,3,5$ are active.
Their coefficients are proportional in the sparse shared case (rank one) and linearly independent in the sparse independent case (rank three).
Here independence refers to the coefficient directions, not to the distribution of the predictors.

The response has zero intercept and satisfies $Y_i=\langle\mathbf X_i,\beta_0\rangle_2+\varepsilon_i$ with independent $N(0,V_B/3)$ errors, independent of the curves.
Here $V_B=\sum_{j=1}^{12}\rho_j\nu_j B_{j\cdot}\Sigma_j B_{j\cdot}'$ is the variance of the signal, so the signal-to-noise ratio is three in every setting.
We use $n=100,200,400$, giving 24 settings.
The weights $\rho_j=(1+j^2)^{-1}$ have a Sobolev interpretation.
For $f=\sum_{j\geq1}f_j\psi_j$ in $H_0^1[0,1]$, Parseval's identity gives $\int_0^1 f(t)^2\,dt+\pi^{-2}\int_0^1 f'(t)^2\,dt=\sum_{j\geq1}(1+j^2)f_j^2$.
Thus the infinite sine series with eigenvalues $\rho_j$ reproduces $H_0^1[0,1]$ with this norm and zero values at both endpoints.
The factor $\pi^{-2}$ cancels the $\pi^2$ in the squared derivative norm of each sine mode.

All methods observe the curves at the 257 points $t_k=k/256$, $0\leq k\leq256$.
These give 256 equal subintervals and 255 interior points.
Since the sine functions vanish at both endpoints, their trapezoidal inner products are $256^{-1}\sum_{k=1}^{255}\psi_j(t_k)\psi_\ell(t_k)=\mathbf 1_{\{j=\ell\}}$ for $1\leq j,\ell\leq255$.
The first 255 modes therefore form a complete discrete sine basis on the interior grid, and the spectral estimators use the finite kernel $K(s,t)=\sum_{j=1}^{255}\rho_j\psi_j(s)\psi_j(t)$.
The grid size is a computational convenience: it resolves all 64 predictor modes exactly without restricting the estimation space to the 12 modes used for the true coefficients.
The experiment does not address irregularly sampled curves or kernel misspecification.

\subsection{Fitting and tuning}\label{subsec:simulation_tuning}

We fit the unsquared Frobenius (UF), squared Frobenius (SF), and matrix elastic net (EN) estimators without specifying the rank or support.
We tune the penalty strength for UF and SF and tune both strength and shape for EN.
Group SCAD (gSCAD) penalizes the principal component coefficients of each predictor as a group \citep{L2013}.
The linear version of functional additive regression (LFAR) applies a group penalty to the fitted contribution of each predictor \citep{FJR2015}.
The coefficient shape alignment method (JC) estimates groups of proportional coefficient functions and refits the grouped model \citep{JC2025}.
For penalized functional regression (PFR) \citep{GBCCR2011}, we use a penalized spline fit with predictor-specific smoothing parameters estimated by restricted maximum likelihood.

All seven methods use the same five validation folds.
Within each fold, we estimate centering constants, penalty scales, and data-dependent bases using only the training observations.
We select the configuration with the smallest squared prediction error pooled over the validation observations and refit it on the full sample with an unpenalized intercept.
A configuration must give a fit in every fold to be eligible.
The reproducibility materials record the tuning grids and numerical stopping rules.

\subsection{Prediction and coefficient estimation}\label{subsec:simulation_evaluation}

Each of the 24 settings has 200 matched replications, giving 4,800 simulated data sets and 33,600 converged final fits across the seven methods.

Let $(\mathbf X^*,Y^*)$ be an independent test observation and write $g_0(\mathbf x)=\langle\mathbf x,\beta_0\rangle_2$ and $\widehat g(\mathbf x)=\widehat\alpha+\langle\mathbf x,\widehat\beta\rangle_2$.
As in Corollary~\ref{cor:mr_intercept_rate}, we condition on the training data and any randomization used in fitting.
With $\mathbb E^*$ denoting expectation over the test observation, the excess prediction risk \citep{CY2012} is
\[
\begin{aligned}
R&=\mathbb E^*\bigl[(Y^*-\widehat g(\mathbf X^*))^2\bigr]
   -\mathbb E^*\bigl[(Y^*-g_0(\mathbf X^*))^2\bigr]\\
 &=\mathbb E^*\bigl[(\widehat g(\mathbf X^*)-g_0(\mathbf X^*))^2\bigr].
\end{aligned}
\]
The subtracted term is $V_B/3$, and the equality follows from $\mathbb E(\varepsilon^*\mid\mathbf X^*)=0$.

For $1\leq j\leq64$, let $d_j=(d_{j1},\ldots,d_{j6})'$ with $d_{jp}=\int_0^1\{\widehat\beta_p(t)-\beta_{0p}(t)\}\psi_j(t)\,dt$.
Since the predictors are centered, the true intercept is zero, and distinct modes are uncorrelated, we obtain
\[
R=\widehat\alpha^2+\|\widehat\beta-\beta_0\|_{\mathcal C}^2
 =\widehat\alpha^2+\sum_{j=1}^{64}\nu_j d_j'\Sigma_j d_j.
\]
\begin{table}[!htb]
\centering
\caption{Mean excess prediction risk as a percentage of signal variance ($100R/V_B$) over 200 matched replications. Parentheses give Monte Carlo standard errors; superscripts mark the three lowest unrounded means in each row. C and N denote the columnwise and nonseparable covariances.}
\label{tab:sim_prediction}
\begingroup
\small\setlength{\tabcolsep}{1.5pt}\renewcommand{\arraystretch}{0.99}
\begin{tabular*}{\linewidth}{@{\extracolsep{\fill}}lr*{7}{r}@{}}
\toprule
Design & $n$ & UF & SF & EN & gSCAD & LFAR & JC & PFR \\
\midrule
\multicolumn{9}{@{}l}{\itshape Dense, shared}\\
C & 100 & $11.15^{3}\,(0.26)$ & $11.13^{2}\,(0.27)$ & $\mathbf{10.67}^{1}\,(0.27)$ & $16.23\,(0.48)$ & $18.47\,(0.41)$ & $13.58\,(0.42)$ & $15.20\,(0.27)$ \\
C & 200 & $5.81^{2}\,(0.10)$ & $5.84^{3}\,(0.11)$ & $\mathbf{5.63}^{1}\,(0.11)$ & $7.37\,(0.16)$ & $9.22\,(0.18)$ & $6.79\,(0.14)$ & $7.78\,(0.12)$ \\
C & 400 & $3.45^{2}\,(0.05)$ & $3.45^{3}\,(0.05)$ & $\mathbf{3.29}^{1}\,(0.05)$ & $4.32\,(0.07)$ & $5.12\,(0.07)$ & $4.31\,(0.08)$ & $4.52\,(0.05)$ \\
N & 100 & $10.78^{2}\,(0.29)$ & $10.82^{3}\,(0.32)$ & $\mathbf{10.36}^{1}\,(0.32)$ & $14.45\,(0.40)$ & $16.87\,(0.45)$ & $15.00\,(0.63)$ & $14.92\,(0.27)$ \\
N & 200 & $5.97^{2}\,(0.10)$ & $6.05^{3}\,(0.10)$ & $\mathbf{5.84}^{1}\,(0.10)$ & $8.05\,(0.14)$ & $9.48\,(0.16)$ & $7.25\,(0.13)$ & $8.18\,(0.12)$ \\
N & 400 & $3.45^{3}\,(0.05)$ & $3.43^{2}\,(0.05)$ & $\mathbf{3.26}^{1}\,(0.05)$ & $4.72\,(0.07)$ & $5.54\,(0.07)$ & $4.42\,(0.06)$ & $4.49\,(0.05)$ \\
\addlinespace[2pt]
\multicolumn{9}{@{}l}{\itshape Sparse, shared}\\
C & 100 & $10.03^{3}\,(0.23)$ & $9.97^{2}\,(0.24)$ & $\mathbf{8.93}^{1}\,(0.23)$ & $10.20\,(0.28)$ & $11.15\,(0.32)$ & $40.48\,(2.15)$ & $12.45\,(0.29)$ \\
C & 200 & $5.62^{3}\,(0.10)$ & $5.60^{2}\,(0.10)$ & $\mathbf{4.93}^{1}\,(0.11)$ & $6.32\,(0.13)$ & $6.17\,(0.10)$ & $9.16\,(0.14)$ & $6.48\,(0.12)$ \\
C & 400 & $3.10^{3}\,(0.05)$ & $3.07^{2}\,(0.05)$ & $\mathbf{2.62}^{1}\,(0.05)$ & $3.70\,(0.07)$ & $3.76\,(0.06)$ & $5.23\,(0.08)$ & $3.32\,(0.05)$ \\
N & 100 & $9.77^{2}\,(0.21)$ & $9.87^{3}\,(0.22)$ & $\mathbf{8.85}^{1}\,(0.23)$ & $10.27\,(0.28)$ & $10.49\,(0.28)$ & $33.65\,(2.28)$ & $12.30\,(0.25)$ \\
N & 200 & $5.22^{3}\,(0.10)$ & $5.21^{2}\,(0.10)$ & $\mathbf{4.66}^{1}\,(0.10)$ & $6.02\,(0.12)$ & $6.21\,(0.13)$ & $8.75\,(0.16)$ & $6.13\,(0.12)$ \\
N & 400 & $2.92^{3}\,(0.05)$ & $2.88^{2}\,(0.05)$ & $\mathbf{2.50}^{1}\,(0.05)$ & $3.73\,(0.08)$ & $3.81\,(0.06)$ & $5.22\,(0.07)$ & $3.21\,(0.06)$ \\
\addlinespace[2pt]
\multicolumn{9}{@{}l}{\itshape Sparse, independent}\\
C & 100 & $8.78^{3}\,(0.25)$ & $8.71^{2}\,(0.24)$ & $8.82\,(0.24)$ & $\mathbf{8.39}^{1}\,(0.28)$ & $8.85\,(0.29)$ & $17.49\,(1.23)$ & $10.86\,(0.23)$ \\
C & 200 & $5.04\,(0.10)$ & $5.04^{3}\,(0.09)$ & $5.10\,(0.10)$ & $\mathbf{4.32}^{1}\,(0.12)$ & $4.67^{2}\,(0.13)$ & $5.85\,(0.10)$ & $5.67\,(0.10)$ \\
C & 400 & $2.85\,(0.05)$ & $2.84\,(0.05)$ & $2.82^{3}\,(0.05)$ & $\mathbf{2.31}^{1}\,(0.05)$ & $2.58^{2}\,(0.05)$ & $3.24\,(0.06)$ & $3.00\,(0.06)$ \\
N & 100 & $7.92^{3}\,(0.18)$ & $7.92^{2}\,(0.19)$ & $\mathbf{7.82}^{1}\,(0.19)$ & $8.27\,(0.31)$ & $9.26\,(0.32)$ & $17.31\,(1.17)$ & $9.82\,(0.19)$ \\
N & 200 & $4.80^{3}\,(0.10)$ & $4.81\,(0.09)$ & $4.79^{2}\,(0.09)$ & $\mathbf{4.25}^{1}\,(0.13)$ & $4.86\,(0.13)$ & $5.88\,(0.12)$ & $5.80\,(0.11)$ \\
N & 400 & $2.72^{3}\,(0.05)$ & $2.74\,(0.05)$ & $2.76\,(0.05)$ & $\mathbf{2.21}^{1}\,(0.05)$ & $2.57^{2}\,(0.05)$ & $3.20\,(0.06)$ & $3.17\,(0.05)$ \\
\addlinespace[2pt]
\multicolumn{9}{@{}l}{\itshape Dense, full rank}\\
C & 100 & $8.13^{2}\,(0.23)$ & $\mathbf{8.10}^{1}\,(0.23)$ & $8.33^{3}\,(0.24)$ & $10.83\,(0.36)$ & $14.16\,(0.43)$ & $18.43\,(1.61)$ & $10.58\,(0.22)$ \\
C & 200 & $4.39^{2}\,(0.09)$ & $\mathbf{4.38}^{1}\,(0.09)$ & $4.47^{3}\,(0.09)$ & $6.22\,(0.15)$ & $8.06\,(0.15)$ & $5.71\,(0.12)$ & $5.87\,(0.10)$ \\
C & 400 & $2.60^{2}\,(0.04)$ & $\mathbf{2.60}^{1}\,(0.04)$ & $2.61^{3}\,(0.04)$ & $3.41\,(0.06)$ & $3.99\,(0.06)$ & $3.12\,(0.05)$ & $3.41\,(0.05)$ \\
N & 100 & $7.48^{2}\,(0.18)$ & $\mathbf{7.40}^{1}\,(0.17)$ & $7.56^{3}\,(0.17)$ & $10.73\,(0.27)$ & $13.72\,(0.37)$ & $23.86\,(2.08)$ & $10.44\,(0.21)$ \\
N & 200 & $4.19^{2}\,(0.07)$ & $\mathbf{4.17}^{1}\,(0.07)$ & $4.25^{3}\,(0.07)$ & $6.19\,(0.11)$ & $8.09\,(0.14)$ & $5.29\,(0.10)$ & $5.68\,(0.09)$ \\
N & 400 & $2.51^{3}\,(0.05)$ & $\mathbf{2.48}^{1}\,(0.05)$ & $2.50^{2}\,(0.05)$ & $3.26\,(0.07)$ & $4.18\,(0.07)$ & $2.93\,(0.06)$ & $3.29\,(0.05)$ \\
\bottomrule
\end{tabular*}
\endgroup
\end{table}

We evaluate the projections by trapezoidal quadrature and use the generating covariance only to compute risk after fitting.
Table~\ref{tab:sim_prediction} expresses $R$ as a percentage of the signal variance, $100R/V_B$, so errors can be compared across structures with different signal strengths.
The unscaled mean risk is obtained by multiplying each entry by $V_B/100$.
Table~\ref{tab:sim_coefficient} reports the integrated squared coefficient error $E_\beta=\sum_{p=1}^6\int_0^1\{\widehat\beta_p(t)-\beta_{0p}(t)\}^2\,dt$, evaluated by quadrature and multiplied by 100 for readability.
For each cell mean the Monte Carlo standard error is the sample standard deviation over replications divided by $\sqrt{200}$.
For a paired comparison we apply the same calculation to within-replication differences.

\begin{table}[!htb]
\centering
\caption{Mean integrated squared coefficient error ($100E_\beta$) over 200 matched replications. Parentheses give Monte Carlo standard errors; superscripts mark the three lowest unrounded means in each row. C and N denote the columnwise and nonseparable covariances.}
\label{tab:sim_coefficient}
\begingroup
\small\setlength{\tabcolsep}{1.5pt}\renewcommand{\arraystretch}{0.99}
\begin{tabular*}{\linewidth}{@{\extracolsep{\fill}}lr*{7}{r}@{}}
\toprule
Design & $n$ & UF & SF & EN & gSCAD & LFAR & JC & PFR \\
\midrule
\multicolumn{9}{@{}l}{\itshape Dense, shared}\\
C & 100 & $1.42^{2}\,(0.03)$ & $1.43^{3}\,(0.04)$ & $\mathbf{1.40}^{1}\,(0.04)$ & $1.99\,(0.07)$ & $4.06\,(0.17)$ & $1.84\,(0.15)$ & $2.69\,(0.05)$ \\
C & 200 & $1.07^{2}\,(0.01)$ & $1.08^{3}\,(0.02)$ & $\mathbf{1.06}^{1}\,(0.02)$ & $1.38\,(0.03)$ & $2.84\,(0.14)$ & $1.28\,(0.02)$ & $1.89\,(0.02)$ \\
C & 400 & $0.87^{3}\,(0.01)$ & $0.87^{2}\,(0.01)$ & $\mathbf{0.84}^{1}\,(0.01)$ & $1.15\,(0.01)$ & $2.12\,(0.09)$ & $1.17\,(0.03)$ & $1.47\,(0.01)$ \\
N & 100 & $\mathbf{1.40}^{1}\,(0.05)$ & $1.44^{3}\,(0.08)$ & $1.40^{2}\,(0.08)$ & $2.10\,(0.06)$ & $4.33\,(0.23)$ & $2.92\,(0.44)$ & $2.81\,(0.04)$ \\
N & 200 & $1.07^{2}\,(0.01)$ & $1.08^{3}\,(0.01)$ & $\mathbf{1.06}^{1}\,(0.01)$ & $1.64\,(0.04)$ & $3.22\,(0.17)$ & $1.45\,(0.03)$ & $2.05\,(0.03)$ \\
N & 400 & $0.84^{2}\,(0.01)$ & $0.84^{3}\,(0.01)$ & $\mathbf{0.82}^{1}\,(0.01)$ & $1.28\,(0.02)$ & $2.71\,(0.13)$ & $1.21\,(0.02)$ & $1.57\,(0.02)$ \\
\addlinespace[2pt]
\multicolumn{9}{@{}l}{\itshape Sparse, shared}\\
C & 100 & $1.49^{3}\,(0.02)$ & $1.48^{2}\,(0.02)$ & $\mathbf{1.39}^{1}\,(0.03)$ & $1.96\,(0.04)$ & $4.55\,(0.23)$ & $18.16\,(1.21)$ & $2.72\,(0.06)$ \\
C & 200 & $1.11^{3}\,(0.01)$ & $1.11^{2}\,(0.02)$ & $\mathbf{1.01}^{1}\,(0.02)$ & $1.45\,(0.03)$ & $3.25\,(0.13)$ & $1.98\,(0.04)$ & $1.82\,(0.03)$ \\
C & 400 & $0.77^{3}\,(0.01)$ & $0.76^{2}\,(0.01)$ & $\mathbf{0.67}^{1}\,(0.01)$ & $0.94\,(0.02)$ & $2.39\,(0.08)$ & $1.47\,(0.02)$ & $1.19\,(0.02)$ \\
N & 100 & $1.75^{2}\,(0.04)$ & $1.77^{3}\,(0.04)$ & $\mathbf{1.64}^{1}\,(0.04)$ & $2.27\,(0.06)$ & $5.53\,(0.30)$ & $25.06\,(2.46)$ & $3.49\,(0.08)$ \\
N & 200 & $1.23^{3}\,(0.02)$ & $1.22^{2}\,(0.02)$ & $\mathbf{1.12}^{1}\,(0.02)$ & $1.73\,(0.04)$ & $4.29\,(0.23)$ & $2.62\,(0.13)$ & $2.22\,(0.06)$ \\
N & 400 & $0.85^{3}\,(0.02)$ & $0.83^{2}\,(0.01)$ & $\mathbf{0.72}^{1}\,(0.01)$ & $1.17\,(0.03)$ & $3.41\,(0.17)$ & $2.19\,(0.05)$ & $1.39\,(0.03)$ \\
\addlinespace[2pt]
\multicolumn{9}{@{}l}{\itshape Sparse, independent}\\
C & 100 & $2.17^{2}\,(0.14)$ & $\mathbf{2.14}^{1}\,(0.12)$ & $2.22^{3}\,(0.14)$ & $2.60\,(0.10)$ & $6.23\,(0.46)$ & $10.23\,(1.62)$ & $4.25\,(0.10)$ \\
C & 200 & $\mathbf{1.57}^{1}\,(0.02)$ & $1.58^{2}\,(0.02)$ & $1.66^{3}\,(0.07)$ & $1.79\,(0.05)$ & $3.73\,(0.23)$ & $1.82\,(0.02)$ & $2.81\,(0.05)$ \\
C & 400 & $\mathbf{1.15}^{1}\,(0.01)$ & $1.16^{3}\,(0.02)$ & $1.16^{2}\,(0.02)$ & $1.34\,(0.02)$ & $3.06\,(0.17)$ & $1.40\,(0.03)$ & $1.96\,(0.03)$ \\
N & 100 & $2.29^{2}\,(0.04)$ & $2.29^{3}\,(0.04)$ & $\mathbf{2.29}^{1}\,(0.05)$ & $2.90\,(0.15)$ & $7.34\,(0.55)$ & $13.93\,(2.22)$ & $4.94\,(0.11)$ \\
N & 200 & $\mathbf{1.81}^{1}\,(0.05)$ & $1.83^{2}\,(0.05)$ & $1.83^{3}\,(0.04)$ & $1.92\,(0.05)$ & $4.91\,(0.49)$ & $2.50\,(0.08)$ & $3.57\,(0.09)$ \\
N & 400 & $\mathbf{1.32}^{1}\,(0.02)$ & $1.34^{2}\,(0.03)$ & $1.35^{3}\,(0.03)$ & $1.37\,(0.03)$ & $3.44\,(0.23)$ & $1.72\,(0.05)$ & $2.37\,(0.05)$ \\
\addlinespace[2pt]
\multicolumn{9}{@{}l}{\itshape Dense, full rank}\\
C & 100 & $2.53^{2}\,(0.11)$ & $\mathbf{2.53}^{1}\,(0.11)$ & $2.60^{3}\,(0.11)$ & $3.40\,(0.17)$ & $12.17\,(1.49)$ & $17.02\,(3.31)$ & $4.56\,(0.10)$ \\
C & 200 & $\mathbf{1.87}^{1}\,(0.04)$ & $1.88^{2}\,(0.04)$ & $1.93^{3}\,(0.04)$ & $2.73\,(0.12)$ & $7.91\,(0.62)$ & $2.45\,(0.06)$ & $3.35\,(0.07)$ \\
C & 400 & $1.46^{2}\,(0.01)$ & $\mathbf{1.46}^{1}\,(0.01)$ & $1.47^{3}\,(0.01)$ & $1.89\,(0.03)$ & $4.42\,(0.23)$ & $1.76\,(0.03)$ & $2.37\,(0.03)$ \\
N & 100 & $2.77^{2}\,(0.15)$ & $\mathbf{2.73}^{1}\,(0.14)$ & $2.78^{3}\,(0.15)$ & $4.35\,(0.27)$ & $15.76\,(1.74)$ & $40.67\,(6.21)$ & $5.50\,(0.16)$ \\
N & 200 & $2.01^{2}\,(0.03)$ & $\mathbf{2.00}^{1}\,(0.02)$ & $2.04^{3}\,(0.03)$ & $3.19\,(0.14)$ & $8.69\,(0.44)$ & $3.08\,(0.06)$ & $3.86\,(0.10)$ \\
N & 400 & $1.56^{2}\,(0.02)$ & $\mathbf{1.55}^{1}\,(0.02)$ & $1.57^{3}\,(0.02)$ & $2.28\,(0.06)$ & $6.29\,(0.39)$ & $2.20\,(0.07)$ & $2.74\,(0.05)$ \\
\bottomrule
\end{tabular*}
\endgroup
\end{table}

EN had the smallest mean prediction error in all 12 shared settings, followed by UF and SF in varying order (Table~\ref{tab:sim_prediction}).
The difference was larger for the sparse rank-one truth.
Averaging the six paired SF-minus-EN differences within each replication gave a mean advantage for EN of $0.277$ percentage points of signal variance (Monte Carlo standard error $0.021$) in the dense shared case and $0.686$ ($0.022$) in the sparse shared case.
At $n=400$ with sparse sharing, PFR was the closest external comparator under both covariance designs.
Its mean risk exceeded that of EN by $0.695$ ($0.034$) percentage points in the columnwise design and $0.712$ ($0.038$) in the nonseparable design.
EN also had the smallest mean coefficient error in 11 of the 12 shared settings (Table~\ref{tab:sim_coefficient}).
In the remaining setting, dense sharing with nonseparable covariance at $n=100$, the mean coefficient error for UF was lower by only $0.003$ on the $100E_\beta$ scale (paired standard error $0.036$).

For sparse independent coefficients, gSCAD had the lowest mean prediction error in five of six settings, including both covariance designs at $n=200$ and $400$.
In the exception (nonseparable covariance, $n=100$), EN's mean was lower by $0.456$ percentage points (paired standard error $0.264$).
Here a group penalty can discard three irrelevant predictors without imposing any relation among the three active coefficient functions.
Averaging the two designs, gSCAD selected the exact active set in $42.5\%$, $78.5\%$, and $89.0\%$ of fits at $n=100,200,400$, respectively.
This pattern is consistent with a benefit from predictor selection, although the comparison cannot separate selection from the effects of basis truncation and shrinkage.
All three spectral estimators had smaller mean integrated coefficient error than gSCAD in each of these six settings.
Prediction weights coefficient errors by the covariance of the curves, so the two losses need not favor the same fit.

For the dense full-rank truth, SF had the lowest mean prediction error in all six settings.
Its advantage over UF was small: the mean paired difference $100(R_{\rm UF}-R_{\rm SF})/V_B$, averaged over the six settings within each replication, was $0.031$ percentage points (standard error $0.013$).
SF had the smallest mean coefficient error in five settings, and UF in the sixth.
These comparisons concern four fixed coefficient matrices under prediction-based tuning; they do not estimate the exponents in the rate theorems.

\section{Applications}
\label{sec:applications}

We ask whether several instruments can contribute to prediction through a few common temporal patterns.
The first study estimates acetone concentration from a complete laboratory recording, while the second forecasts tomorrow's ozone from today's measurements at five stations.
In both applications the spectral estimators use $H^1[0,1]$ with squared norm $\|f\|_K^2=\int_0^1 f(t)^2\,dt+\pi^{-2}\int_0^1 f'(t)^2\,dt$.
The first term controls the size of the coefficient function and the second penalizes rapid variation over time.
We impose no endpoint restrictions: there is no reason for a sensor or station to make zero contribution at the beginning or end of its observation period.
In the orthonormal cosine basis $1,\sqrt{2}\cos(j\pi t)$, $j\geq1$, the factor $\pi^{-2}$ gives kernel eigenvalues $(1+j^2)^{-1}$ starting at $j=0$ for the constant function.
The infinite sine and cosine kernels thus have the same eigenvalue decay, but only the simulation truncates the expansion and requires zero endpoint values.

Under the change of variable $x=\pi t$, the standard squared $H^1[0,\pi]$ norm of $f(\cdot/\pi)$ equals $\pi\|f\|_K^2$.
Rescaling the kernel in \citet[Section~2.2, equation~(12)]{T2019} and using symmetry gives the full reproducing kernel used here,
\[
K(s,t)=\frac{\pi\cosh\{\pi\min(s,t)\}\cosh\{\pi(1-\max(s,t))\}}{\sinh(\pi)}.
\]

We rescale each time grid to $[0,1]$, evaluate the kernel at all grid points, and use the trapezoidal rule for the integrals in the fitted loss.
The intercept is unpenalized.
We select tuning parameters by validation and estimate centering constants and data-dependent bases anew on the fitting observations at each stage.
For each of the seven methods in Section~\ref{subsec:simulation_tuning}, Table~\ref{tab:applications_rmse} reports the root mean squared error (RMSE) on the held-out observations, without clipping the predictions.

To describe sharing, we also examine the singular values of the fitted coefficient curves in the trapezoidal $L^2$ inner product.
The leading shape's share is its squared singular value divided by the sum of all squared singular values, so it describes the coefficients rather than the fraction of response variation explained.

\begin{table}[htbp]
\centering
\caption{Test RMSE for acetone concentration (8 exposures, in volume-percentage points) and next-afternoon ozone (67 days, in parts per billion). Boldface marks the smallest RMSE in each column.}
\label{tab:applications_rmse}\label{tab:acetone_prediction}
\begin{tabular*}{0.79\linewidth}{@{\extracolsep{\fill}}lrr@{}}
\toprule
Method & Acetone & Ozone \\
\midrule
UF & \textbf{0.13107} & 13.384 \\
SF & 0.13116 & 13.378 \\
EN & 0.13121 & \textbf{13.346} \\
\midrule
gSCAD & 0.17895 & 13.518 \\
LFAR & 0.15701 & 14.285 \\
JC & 0.21603 & 13.915 \\
PFR & 0.52641 & 13.659 \\
\bottomrule
\end{tabular*}
\end{table}

\subsection{Acetone concentration from a gas sensor array}
\label{sec:application_acetone}

In the experiment of \citet{ZFFGMP2015a}, 16 metal-oxide sensors recorded changes in resistance during 58 exposures to acetone, ethanol, mixtures of the two, or air.
The public data of \citet{ZFFGMP2015b} give the nominal acetone concentration in the prepared dilution, in volume percent.
We predict it from the 16 resistance curves, without using the gas label or ethanol concentration.
Each curve contains 7,500 readings over five minutes at 25~Hz.
We average consecutive blocks of 100 relative resistance readings, $(R(t)-R(0))/R(0)$, giving 75 time points per sensor and retaining the recovery period.
We keep the five batches intact and in chronological order.
The first three batches (39 exposures on days 1 and 2) provide the training data and the fourth batch (11 exposures on day 3) provides the validation data.
We refit on these 50 exposures before predicting the eight in the final batch on day 4.
The selected JC fit used two pooled components per sensor and assigned the 16 sensors to four groups.

UF had the smallest test RMSE, although SF had the lowest validation error among the proposed fits (Table~\ref{tab:applications_rmse}).
The three spectral fits gave nearly identical test RMSEs, ranging from $0.13107$ to $0.13121$ percentage points.
Using the mean concentration of the first 50 exposures as a constant prediction gave an RMSE of $0.42553$ percentage points.
Doubling the grid to 150 points at the selected tuning multipliers changed each proposed method's RMSE by less than $0.00006$ percentage points.
The first temporal shape accounted for $84.5\%$ to $85.7\%$ of the summed squared coefficient norms across the three proposed fits.
The first two shapes together accounted for more than $99.99\%$ in each fit.
Thus two temporal shapes summarized nearly all of the fitted coefficient variation across sensors.

\subsection{Forecasting next-afternoon ozone in Sacramento}
\label{sec:application_ozone}

We use one day's readings at five stations to forecast ozone at Del Paso Manor the following afternoon.
We constructed daily records for five Sacramento County stations from the hourly ozone files in the Air Quality System \citep{EPA2026air}.
The response is the mean ozone concentration at Del Paso Manor over the seven hourly intervals beginning at 12:00 through 18:00 local standard time.
For each forecast, the predictors are the preceding day's ozone curves at Del Paso Manor, North Highlands, T Street, Elk Grove, and Folsom, with 15 hourly readings per station from 06:00 through 20:00.
The forecast can therefore be made at the end of the preceding day.

We retained June--August response dates with complete, unflagged readings for all predictors and the response.
Starting with summer 2005, we tuned by forecasting 2006, 2007, and 2008 in turn, each time fitting to the earlier summers and giving every validation day equal weight.
The three validation summers contributed 56, 65, and 21 days, respectively.
We then refitted on all 195 eligible days from 2005--2008 and predicted the 67 eligible days out of 92 in summer 2009.
We added LFAR, gSCAD, and PFR to the ozone comparison after the initial analysis, using the same validation summers and test dates.
For JC, validation selected a single pooled functional principal component.

EN had the lowest test RMSE ($13.346$~ppb), with SF and UF within $0.038$~ppb (Table~\ref{tab:applications_rmse}).
The next lowest RMSEs were $13.518$~ppb for gSCAD and $13.659$~ppb for PFR.
Using the preceding afternoon's mean at Del Paso Manor as a persistence forecast gave an RMSE of $14.327$~ppb.

In each spectral fit, a single temporal shape closely approximated the five coefficient curves after rescaling for each station.
The leading shape accounted for $98.5\%$ of the sum of the squared $L^2$ coefficient norms for SF and $96.7\%$ for UF.
For EN, validation selected the largest candidate value, $u=30$.
At this value, the five fitted curves were proportional to numerical precision, so that $\widehat\beta_p(t)=a_p g(t)$ on the hourly grid.
Thus EN used the same function $g$ to weight the 15 hourly readings at each station and combined the resulting summaries with station weights $a_p$.
The reading at 18:00 on the preceding day received the largest absolute weight at every station.
With all other readings held fixed, a $10$~ppb increase in the 18:00 reading at Del Paso Manor raises the forecast for the following afternoon by $0.55$~ppb.
The same increase at Elk Grove raises that forecast by $0.40$~ppb.
The proportionality of the fitted curves does not establish that the population coefficient operator has rank one.

\section{Discussion}
\label{sec:discussion}

The number of predictors contributing to a response can be much larger than the number of functions needed to describe their effects.
In the acetone study, for example, two temporal shapes accounted for more than $99.99\%$ of the summed squared norms of the 16 fitted coefficient functions for each of the three penalties.
In the ozone study, the five station coefficients fitted by the matrix elastic net were, to numerical precision, multiples of a single daily profile.
The common shapes describe when the measurements contribute to the fitted response, and their weights describe how that contribution varies across instruments.

The two sparse coefficient structures in the simulation study illustrate why rank and predictor support must be distinguished.
Both involved the same three active predictors.
When their coefficients were proportional, the matrix elastic net improved both prediction and coefficient estimation relative to the Frobenius penalties.
When the three coefficients were linearly independent, the differences among the spectral fits were small.
The dense designs showed a similar dependence on the extent of sharing, with a modest prediction advantage for the matrix elastic net at rank two and for the squared Frobenius penalty at full rank.
These comparisons concern four fixed coefficient matrices.
Even at a fixed rank, the orientation of the coefficient span relative to the predictor covariance can affect prediction.

The theory explains why both rank and covariance matter.
On a fixed RKHS ball, the spectrum of the integrated predictor covariance determines the minimax prediction rate under the stated moment and spectral conditions.
A two-sided comparison with the inclusion operator gives the corresponding minimax rate for squared $L^2$ coefficient error.
For the matrix elastic net, a source condition yields faster rates.
Under the covariance comparison in Section~\ref{sec:structured_estimation}, the bound on the effective dimension has two terms.
Estimating $r$ shared functions contributes $r$ copies of the reference effective dimension, while estimating their weights contributes at most $r(m-r)$ additional degrees of freedom.
With $m$ fixed, this distinction affects the size of the bound even when its exponent in $n$ is already sharp at rank one.

What can be inferred from a fitted span depends on the question being asked.
For exact rank recovery under columnwise covariance, the relevant signal is the smallest nonzero singular value of $\Gamma B_0$, rather than of $B_0$ alone.
A direction that contributes little to prediction may still be indispensable for determining rank.
For a regular linear functional, it suffices to estimate the score for that particular target.
The resulting confidence intervals remain valid across changes in rank, and in the Gaussian model the information bound is already attained without knowing the coefficient subspaces.

\appendix

\section{Proofs}\label{app:merged_proofs}
All covariance operators act on the coefficient Hilbert space unless otherwise specified. Sample centering is retained throughout the proofs.

\begingroup\setlength{\emergencystretch}{1.5em}
\begin{proof}[Proof of Proposition~\ref{prop:mr_existence}]
Identify $\beta$ with the operator $B=B_\beta$ having columns $\beta_p$.
For $v\in\mathbb R^m$, the identity $v'W_\beta v=\|Bv\|_K^2$ gives
$\ker W_\beta=\ker B$. Taking orthogonal complements in $\mathbb R^m$
shows that $\operatorname{Ran}W_\beta\subseteq\operatorname{Ran}L$ is
equivalent to $\ker L\subseteq\ker B$. Choose orthonormal eigenvectors
$u_j$ of $L$ with eigenvalues $l_j\geq0$, and write $b_j=Bu_j$.
Thus $b_j=0$ whenever $l_j=0$.

Let $T:\mathbb R^m\to\mathcal H_K$ have columns $g_j=Tu_j$ in this
eigenbasis. We have
\[
2\langle B,T\rangle_{\mathrm{HS}}
-\operatorname{Tr}(LT^*T)
=
\sum_{j=1}^m
\left\{
2\langle b_j,g_j\rangle_K
-l_j\|g_j\|_K^2
\right\}.
\]
If $l_j>0$, completing
the square gives
\[
2\langle b_j,g_j\rangle_K-l_j\|g_j\|_K^2
=\frac{\|b_j\|_K^2}{l_j}-l_j\|g_j-b_j/l_j\|_K^2.
\]
The supremum of this term is $\|b_j\|_K^2/l_j$. If $l_j=0$ and
$b_j=0$, the term vanishes for every $g_j$. If $l_j=0$ and $b_j\ne0$,
taking $g_j=t b_j$ and letting $t\to\infty$ makes the term unbounded.
All $m$ coordinates can be chosen independently. Consequently
\[
J(\beta,L)=\sup_T
\{2\langle B,T\rangle_{\rm HS}-\operatorname{Tr}(LT^*T)\}.
\]
For each fixed $T$, the expression inside the supremum is affine in $(B,L)$ and continuous under weak convergence of $B$ and matrix norm convergence of $L$. Since the pointwise supremum of affine functions is convex and the pointwise supremum of continuous functions is lower semicontinuous, $J$ has both properties in the stated topology.

Let
\[
\Phi(\beta,L) = \ell_n(\beta)+\lambda J(\beta,L)+G(L)
\]
denote the joint objective in \eqref{eq:mr_joint}. Since $J(0,0)=G(0)=0$, we have $\Phi(0,0)=\ell_n(0)<\infty$. Choose a finite constant $C>\Phi(0,0)$. After discarding finitely many terms, any minimizing sequence $(\beta_k,L_k)$ satisfies $\Phi(\beta_k,L_k)\le C$. Since all terms in the objective are nonnegative,
\[
J(\beta_k,L_k)\le C/\lambda.
\]
For the unsquared Frobenius penalty, $\|L_k\|_F\le C/\gamma$. For the matrix elastic net penalty, the nonnegativity of $\gamma_T\operatorname{Tr}(L_k)$ gives $\|L_k\|_F\le(C/\gamma_F)^{1/2}$. For every feasible pair,
\[
\|B\|_{\rm HS}^2
=\sum_{l_j>0}l_j\frac{\|b_j\|_K^2}{l_j}
\leq\|L\|_{\rm op}J(\beta,L).
\]
This gives a uniform bound on $B$ along the minimizing sequence. Since the space of symmetric $m\times m$ matrices is finite dimensional, a subsequence of $L$ converges in matrix norm to some $L_*\succeq0$. The coefficient space is a Hilbert space and hence reflexive, so a further subsequence of $B$ converges weakly to some $B_*$. The positive semidefiniteness of $L_*$ follows from $v^\prime L_*v=\lim_k v^\prime L_kv\ge0$ for every $v\in\mathbb R^m$. Each fitted value is a bounded linear functional of $B$, so weak convergence implies convergence of the finite vector of fitted values and hence of the squared loss. By the lower semicontinuity of $J$ and continuity of $G$,
\[
\Phi(B_*,L_*)
\le \liminf_{k\to\infty}\Phi(B_k,L_k)
=\inf_{B,\,L\succeq0}\Phi(B,L).
\]
The reverse inequality follows from feasibility, so $(B_*,L_*)$ attains the minimum.

Suppose two pairs $(\beta_1,L_1)$ and $(\beta_2,L_2)$ minimize $\Phi$. By joint convexity, their midpoint is also a minimizer. Since each summand of $\Phi$ is convex, its midpoint gap is nonnegative, and the sum of these gaps is zero. Hence every gap must vanish. For the matrix elastic net family, the midpoint gap of $\gamma_F\|L\|_F^2$ equals $\gamma_F\|L_1-L_2\|_F^2/4$. Since $\gamma_F>0$, this gives $L_1=L_2=L$. On the feasible subspace associated with $L$, $J(\cdot,L)$ is a positive definite quadratic form, with weights $1/l_j$ in the positive eigendirections of $L$. Its midpoint gap equals $J(\beta_1-\beta_2,L)/4$ and must therefore vanish. Consequently, $\beta_1=\beta_2$. When $L=0$, the range condition already forces both coefficients to vanish. 

It remains to establish uniqueness for the unsquared Frobenius family. Write $f_i=\mathcal D_n B_i$ for the centered fitted vectors corresponding to the two minimizing pairs. The midpoint gap of the squared loss equals $\|f_1-f_2\|_n^2/4$ and must vanish. Hence $f_1=f_2$.

If either matrix is zero, feasibility forces its coefficient and fitted vector to vanish. The other fitted vector must then also vanish. If the other matrix were nonzero, its objective value would exceed $\Phi(0,0)$ because its matrix penalty is strictly positive. Thus both matrices, and consequently both coefficients, must be zero.

Now suppose both matrices are nonzero. Vanishing of the midpoint gap of the unsquared Frobenius penalty gives equality in the Frobenius triangle inequality, so $\langle L_1,L_2\rangle_F=\|L_1\|_F\|L_2\|_F$. By the equality condition in Cauchy--Schwarz, $L_2=cL_1$ for some $c>0$. The two matrices have the same range, so both coefficients are feasible for $L_1$. Define $\|\beta\|_1^2=J(\beta,L_1)$ on this feasible subspace. Scaling the positive eigenvalues gives $J(\beta,cL_1)=c^{-1}\|\beta\|_1^2$. Therefore, the midpoint gap of $J$ is
\[
\frac12\|\beta_1\|_1^2+\frac1{2c}\|\beta_2\|_1^2
-\frac{\|\beta_1+\beta_2\|_1^2}{2(1+c)}
=\frac{\|c\beta_1-\beta_2\|_1^2}{2c(1+c)}.
\]
Since this gap must vanish, $\beta_2=c\beta_1$. By linearity of the fitted vector and the equality $f_1=f_2$, we obtain $(c-1)f_1=0$. If $c\ne1$, both fitted vectors vanish, and the feasible pair $(0,0)$ has strictly smaller objective value because the matrix penalties are positive. This contradicts minimality. Hence $c=1$, which gives $L_1=L_2$ and $\beta_1=\beta_2$.
\end{proof}
\endgroup

\begin{proof}[Proof of Proposition~\ref{prop:mr_elimination}]
Fix $\beta$ and write $W_\beta=\sum_j w_jv_jv_j'$ with $w_j\ge0$. For any $L\succeq0$ satisfying $\operatorname{Ran}(W_\beta)\subseteq\operatorname{Ran}(L)$, let $d_j=v_j'Lv_j$. If $w_j>0$, then $v_j=w_j^{-1}W_\beta v_j\in\operatorname{Ran}(W_\beta)\subseteq\operatorname{Ran}(L)$. Since $L^{1/2}(L^\dagger)^{1/2}$ is the orthogonal projection onto $\operatorname{Ran}(L)$, it acts as the identity on $v_j$. Hence Cauchy--Schwarz inequality yields
\[
1=\big|\langle L^{1/2}v_j,(L^\dagger)^{1/2}v_j\rangle\big|^2
\leq d_j\,v_j'L^\dagger v_j.
\]
In particular, $d_j>0$ whenever $w_j>0$. Multiplying the preceding inequality by $w_j$ and summing gives $J(\beta,L)\ge\sum_{j:w_j>0}w_j/d_j$. Define $D=\sum_{j=1}^m d_jv_jv_j'$. Since $d_j\ge0$ for every $j$ and $d_j>0$ whenever $w_j>0$, the matrix $D$ is positive semidefinite and satisfies $\operatorname{Ran}(W_\beta)\subseteq\operatorname{Ran}(D)$. Thus $D$ is feasible and $J(\beta,D)=\sum_{j:w_j>0}w_j/d_j$.

Moreover, $\operatorname{Tr}(D)=\sum_j d_j=\operatorname{Tr}(L)$. Since the Frobenius norm is invariant under orthogonal transformations,
\[
\|L\|_F^2-\|D\|_F^2=\sum_{i\ne j}|v_i'Lv_j|^2\ge0.
\]
Hence replacing $L$ by $D$ does not increase $J(\beta,L)$, $\operatorname{Tr}(L)$, or $\|L\|_F$.

Since both penalty families are strictly increasing in the Frobenius norm when the trace is fixed, replacing $L$ by $D$ cannot increase the objective and strictly decreases it whenever $L$ has a nonzero off-diagonal entry in the chosen eigenbasis of $W_\beta$. Hence every minimizing $L$ is diagonal in the chosen eigenbasis of $W_\beta$, although it need not be diagonal in the original predictor coordinates. For $w_j=0$, the corresponding diagonal entry $d_j$ does not contribute to $J(\beta,L)$, whereas any positive value increases the matrix penalty. Consequently, every minimizer satisfies $d_j=0$ whenever $w_j=0$.

For the unsquared Frobenius family, first suppose $W_\beta\ne0$ and set $S=\sum_j w_j^{2/3}$ and $t=(\sum_j d_j^2)^{1/2}>0$. For $w_j>0$, we have $w_j^{2/3}=(w_j/d_j)^{2/3}(d_j^2)^{1/3}$. Hölder's inequality with conjugate exponents $3/2$ and $3$ gives
\[
S\leq\left(\sum_{w_j>0}\frac{w_j}{d_j}\right)^{2/3}t^{2/3}.
\]
Consequently, the joint penalty is bounded below by $\lambda S^{3/2}/t+\gamma t$. Its derivative with respect to $t$ vanishes at $t=\sqrt{\lambda/\gamma}\,S^{3/4}$. Since the second derivative is $2\lambda S^{3/2}/t^3>0$, this is the unique minimizing radius.

Equality in Hölder's inequality requires $w_j/d_j$ to be proportional to $d_j^2$ on the positive coordinates. Hence $d_j=c_0w_j^{1/3}$ for some $c_0>0$, and $t=c_0S^{1/2}$. Substituting the minimizing radius yields $c_0=\sqrt{\lambda/\gamma}\,S^{1/4}$. Since $W_\beta^{1/3}=\sum_j w_j^{1/3}v_jv_j'$ and $S=\operatorname{Tr}(W_\beta^{2/3})$, the unique minimizing matrix is
\[
L_*(\beta)=a\{\operatorname{Tr}(W_\beta^{2/3})\}^{1/4}W_\beta^{1/3},
\qquad a=\sqrt{\lambda/\gamma}.
\]
These diagonal entries attain the lower bound and uniquely determine the minimizing matrix. Since $w_j=s_j(B)^2$, the minimum penalty value is
\[
2\sqrt{\lambda\gamma}\,S^{3/4}
=2\sqrt{\lambda\gamma}
\left(\sum_j s_j(B)^{4/3}\right)^{3/4}.
\]
Comparing the minimum penalty value with $\mu P_F(\beta)$ gives $\mu=2\sqrt{\lambda\gamma}$, while the minimizing matrix has scale $a=\sqrt{\lambda/\gamma}$. This establishes the parameterization for the unsquared Frobenius family. 

For the matrix elastic net family, the diagonal objective separates across the eigenvalues of $W_\beta$. For $w>0$, consider $f(d)=\lambda w/d+\gamma_Fd^2+\gamma_Td$ over $d>0$. Since $f''(d)=2\lambda w/d^3+2\gamma_F>0$, while $f'(d)$ increases from $-\infty$ to $+\infty$, the unique minimizer satisfies $2\gamma_Fd^3+\gamma_Td^2=\lambda w$.

Set $a=(\lambda/(2\gamma_F))^{1/3}$, write $d=al$, and define $\mu=3\gamma_Fa^2$ and $u=\gamma_Ta/\mu$. Using $\lambda=2\gamma_Fa^3$, we obtain
\[
f(al)=\mu\left(\frac{2w}{3l}+\frac{l^2}{3}+ul\right).
\]
In particular, $\mu=3\lambda^{2/3}\gamma_F^{1/3}/2^{2/3}$. The critical equation becomes $l^3+(3u/2)l^2=w$, whose left-hand side is strictly increasing for $l>0$. At its unique positive solution, $w/l=l^2+(3u/2)l$, and substitution gives $f(al)=\mu(l^2+2ul)$. For $w=0$, the unique minimizer is $d=0$, consistent with $l_u(0)=0$. Summing over all eigenvalues therefore yields $\mu\Psi_u(\beta)$.

When $\gamma_T=0$, the positive root is $l=w^{1/3}$, so the formula also covers the squared Frobenius endpoint. Equal eigenvalues of $W_\beta$ yield equal minimizing diagonal entries. Consequently, the minimizing matrix is uniquely determined by spectral functional calculus and is independent of the orthonormal basis chosen within any eigenspace.

In either family, the minimizing diagonal entries satisfy $d_j>0$ if and only if $w_j>0$. When $\beta=0$, we have $J(0,L)=0$ for every $L\succeq0$, and $G(L)$ is uniquely minimized at $L=0$. Consequently, $\operatorname{rank}L_*(\beta)=\operatorname{rank}W_\beta=\operatorname{rank}B_\beta$ for every $\beta$.

Since $\ell_n(\beta)$ does not depend on $L$, minimizing the joint objective over $L$ for fixed $\beta$ yields $\ell_n(\beta)+\mu P(\beta)$, with the inner minimum attained uniquely at $L_*(\beta)$. Thus, every minimizer of the profiled criterion lifts to a joint minimizer, and the coefficient of every joint minimizer minimizes the profiled criterion. Proposition~\ref{prop:mr_existence} establishes existence and uniqueness of the joint minimizer, and therefore of the profiled minimizer.
\end{proof}

\begin{proof}[Proof of Proposition~\ref{prop:mr_geometry}]
Convexity follows from joint convexity of $J$ and convexity of $G$. For any $\beta_1,\beta_2\in\mathcal H$, let $L_1=L_*(\beta_1)$ and $L_2=L_*(\beta_2)$, as established in Proposition~\ref{prop:mr_elimination}. For $0\le\theta\le1$, set $\beta_\theta=\theta\beta_1+(1-\theta)\beta_2$ and $L_\theta=\theta L_1+(1-\theta)L_2$. Since $L_\theta\succeq0$, joint convexity gives
\[
\begin{aligned}
\mu P(\beta_\theta)
&\le \lambda J(\beta_\theta,L_\theta)+G(L_\theta)\\
&\le \theta\{\lambda J(\beta_1,L_1)+G(L_1)\}\\
&\quad +(1-\theta)\{\lambda J(\beta_2,L_2)+G(L_2)\}\\
&=\mu\{\theta P(\beta_1)+(1-\theta)P(\beta_2)\}.
\end{aligned}
\]
Since $\mu>0$, the profiled penalty $P$ is convex.  Moreover, $P_F(\beta)=\|B_\beta\|_{S_{4/3}}$ and $\Psi_0(\beta)=\Omega(\beta)=\|B_\beta\|_{S_{4/3}}^{4/3}$. Applying finite dimensional norm inequalities to the singular values of $B_\beta$ gives the stated bounds for $P_F$ and $\Omega$.

Since $u\ge0$, removing the nonnegative term $ul$ from the variational definition of $h_u$ gives $\Psi_u(\beta)\ge\Omega(\beta)$. For the upper bound, choosing $l=w_j^{1/3}$ for each positive eigenvalue $w_j$ of $W_\beta$ yields $h_u(s_j)\le w_j^{2/3}+uw_j^{1/3}$. Summing over the eigenvalues gives
\[
\Psi_u(\beta)\le\operatorname{Tr}(W_\beta^{2/3})+u\operatorname{Tr}(W_\beta^{1/3}).
\]
Applying the finite dimensional norm inequalities establishes the stated upper bound. Continuity follows from continuity of the finite Gram matrix and its eigenvalues, together with continuity of $l_u$ at zero and on $(0,\infty)$. Since the profiled penalties are convex and norm-continuous, they are also weakly lower semicontinuous.

For $s>0$, write $l=l_u(s^2)$. Implicit differentiation of $l^3+(3u/2)l^2=s^2$ gives $dl/ds=2s/[3l(l+u)]$. Differentiating the minimized objective with respect to $s$ gives $h_u'(s)=4s/(3l)$. Differentiating once more and using the defining equation for $l$ yields
\[
h_u''(s)=\frac{4}{3l}-\frac{8s^2}{9l^3(l+u)}=\frac{4}{9(l+u)}>0.
\]
For $u>0$, the defining equation implies $l/s\to\sqrt{2/(3u)}$ as $s\to0$, giving $h_u'(0+)=2\sqrt{2u/3}$. For $u=0$, the same derivative limit follows from $h_0(s)=s^{4/3}$. Finally, $l/s^{2/3}\to1$ as $s\to\infty$, which implies $h_u(s)/s^{4/3}\to1$.

To establish the dimension constants, write $S=\|B\|_{\mathrm{HS}}$ and $s_j=s_j(B)$. For $0<d<2$, Hölder's inequality with conjugate exponents $2/d$ and $2/(2-d)$ gives
\[
\sum_{j=1}^m s_j^d\le m^{1-d/2}S^d.
\]
Taking $d=4/3$ gives the upper bound for $\Omega$ with factor $m^{1/3}$, and raising the inequality to the power $3/4$ gives the upper bound for $P_F$ with factor $m^{1/4}$. Taking $d=2/3$ gives the factor $m^{2/3}$ in the upper bound for $\Psi_u$.

For the lower bounds, suppose $S>0$ and set $x_j=s_j/S$. Since $\sum_j x_j^2=1$ and $0\le x_j\le1$, we have $x_j^{4/3}\ge x_j^2$. Summing over $j$ gives $\Omega(\beta)\ge S^{4/3}$ and hence $P_F(\beta)\ge S$. Together with $\Psi_u(\beta)\ge\Omega(\beta)$, this establishes the stated lower bounds. When $S=0$, all bounds hold trivially.
\end{proof}

\begin{proof}[Proof of Proposition~\ref{prop:mr_concentration}]
Write $x_j=s_j(B)^2$, padding with zeros to obtain $r$ entries, so that $\sum_{j=1}^r x_j=S^2$. Define $g_u(x)=h_u(\sqrt{x})$ for $x\geq0$. The variational definition gives $g_u(0)=0$. For $x>0$, choosing $l=x^{1/3}$ yields $0\leq g_u(x)\leq x^{2/3}+ux^{1/3}$, which establishes continuity at zero.

For $x>0$, put $l=l_u(x)>0$. Implicit differentiation of $l^3+(3u/2)l^2=x$ gives $l_u'(x)=1/\{3l(l+u)\}$. Since $g_u(x)=l^2+2ul$, the chain rule yields $g_u'(x)=2/(3l)$ and
\[
g_u''(x)=-\frac{2}{9l^3(l+u)}<0.
\]
Thus $g_u$ is strictly concave on $(0,\infty)$ and extends concavely to $[0,\infty)$. Using $x=l^2(l+3u/2)$ gives
\[
g_u(x)-xg_u'(x)=\frac{l^2}{3}+ul>0.
\]
Consequently, $g_u(x)/x$ is strictly decreasing for $x>0$.

Since $g_u(0)=0$, this monotonicity implies $g_u(x_j)\geq(x_j/S^2)g_u(S^2)$ for every $j$, with strict inequality whenever $0<x_j<S^2$. Summing over $j=1,\ldots,r$ gives the lower bound in \eqref{eq:mr_concentration_psi}, with equality precisely when $B$ has rank one.

By Jensen's inequality and strict concavity of $g_u$,
\[
\sum_{j=1}^r g_u(x_j)\leq r g_u(S^2/r),
\]
with equality precisely when $x_1=\cdots=x_r=S^2/r$. Since $S>0$, this equality condition includes the padded zeros and requires $B$ to have rank exactly $r$, with all its nonzero singular values equal to $S/\sqrt{r}$. This proves \eqref{eq:mr_concentration_psi}, including its equality conditions. When $u=0$, we have $g_0(x)=x^{2/3}$, which gives the corresponding bounds for $\Omega$. Raising these bounds to the power $3/4$ establishes \eqref{eq:mr_concentration_pf} with the same equality conditions. When $r=1$, the lower and upper bounds coincide.

Finally, let $j_1,j_2$ be distinct indices satisfying $x_{j_1}\geq x_{j_2}>0$, and let $0<\delta\leq x_{j_2}$. For $0<t<\delta$, strict concavity gives
\[
\frac{d}{dt}\{g_u(x_{j_1}+t)+g_u(x_{j_2}-t)\}
=g_u'(x_{j_1}+t)-g_u'(x_{j_2}-t)<0.
\]
By continuity at zero, the resulting strict decrease also holds when $\delta=x_{j_2}$. Consequently, replacing $(x_{j_1},x_{j_2})$ by $(x_{j_1}+\delta,x_{j_2}-\delta)$, while leaving the remaining squared singular values unchanged, strictly decreases $\Psi_u$. The same argument with $u=0$ establishes the conclusion for $\Omega$, and the strictly increasing transformation $z\mapsto z^{3/4}$ gives the corresponding result for $P_F$.
\end{proof}

\begin{proof}[Proof of Proposition~\ref{prop:tp_penalty}]

For the matrix elastic net family, where $\gamma_F,\gamma_T>0$, substitute $L=\sqrt{\lambda/\gamma_T}\,M$ into the original joint penalty. With $\vartheta=2\sqrt{\lambda\gamma_T}$ and $\kappa=\lambda\gamma_F/\gamma_T$, this gives the variational representation \eqref{eq:tp_penalty}, without changing the range condition. By the spectral reduction established in the proof of Proposition~\ref{prop:mr_elimination}, the minimizing matrix can be taken diagonal in an eigenbasis of $W=B^*B$. The objective therefore separates into the scalar minimizations in \eqref{eq:tp_scalar}.

For $s>0$, differentiating the scalar objective with respect to $t$ gives
\[
-\frac{\vartheta s^2}{2t^2}+\frac{\vartheta}{2}+2\kappa t=0.
\]
Rearranging yields \eqref{eq:tp_root}. Since its left-hand side is strictly increasing from zero to infinity on $t>0$, the equation has a unique positive solution $t(s)$. Substituting $s^2=t(s)^2+4\kappa t(s)^3/\vartheta$ into the scalar objective gives $p_{\vartheta,\kappa}(s)=\vartheta t(s)+3\kappa t(s)^2$.

Differentiating \eqref{eq:tp_root} gives $t'(s)=s/\{t(s)(1+6\kappa t(s)/\vartheta)\}$. Since $p_{\vartheta,\kappa}(s)=\vartheta t(s)+3\kappa t(s)^2$, the chain rule yields $p_{\vartheta,\kappa}'(s)=\vartheta s/t(s)$. Differentiating once more gives
\[
p_{\vartheta,\kappa}''(s)=\frac{2\kappa}{1+6\kappa t(s)/\vartheta}.
\]
Since $t(s)/s\to1$ as $s\to0$, we obtain $p_{\vartheta,\kappa}'(0+)=\vartheta$ and $p_{\vartheta,\kappa}''(s)\to2\kappa$ as $s\to0$. At $s=0$, the scalar objective is uniquely minimized at $t=0$.

Finally, the relations between the original parameters and $(\vartheta,\kappa)$, together with the parameterization in Proposition~\ref{prop:mr_elimination}, give
\[
\mu=\frac{3\vartheta^{2/3}\kappa^{1/3}}{2^{4/3}},
\qquad
u=\left(\frac{\vartheta^2}{54\kappa^2}\right)^{1/3}.
\]
Consequently, $P_{\vartheta,\kappa}=\mu\Psi_u$, which establishes \eqref{eq:tp_conversion}.
\end{proof}

\begin{proof}[Proof of Proposition~\ref{prop:tp_approximation}]
For $s,t>0$, the arithmetic--geometric mean inequality gives $(s^2/t+t)/2\geq s$, while evaluating the defining objective at $t=s$ gives $p_{\vartheta,\kappa}(s)\leq\vartheta s+\kappa s^2$. Thus $\vartheta s\leq p_{\vartheta,\kappa}(s)\leq\vartheta s+\kappa s^2$, with both inequalities also holding at $s=0$. Define $q(s)=\vartheta s+\kappa s^2-p_{\vartheta,\kappa}(s)$. Since $p_{\vartheta,\kappa}(0)=0$ and $p_{\vartheta,\kappa}'(0+)=\vartheta$, we have $q(0)=q'(0+)=0$. For $s>0$, the defining equation $s^2=t(s)^2\{1+4\kappa t(s)/\vartheta\}$ implies $0<t(s)\leq s$. Using the second derivative in Proposition~\ref{prop:tp_penalty}, we obtain
\[
0\leq q''(s)=\frac{12\kappa^2t(s)/\vartheta}{1+6\kappa t(s)/\vartheta}\leq\frac{12\kappa^2s}{\vartheta}.
\]
Integrating twice and using $q(0)=q'(0+)=0$ gives $0\leq q(s)\leq2\kappa^2s^3/\vartheta$. Summing over the singular values of $B$ yields the stated remainder bound. Since $\sum_j s_j(B)^3\leq\|B\|_{\mathrm{op}}\|B\|_{\mathrm{HS}}^2$, the approximation error on $\|B\|_{\mathrm{op}}\leq R$ is at most $2\kappa^2R\|B\|_{\mathrm{HS}}^2/\vartheta$. For $B\ne0$, its ratio to $\kappa\|B\|_{\mathrm{HS}}^2$ is therefore bounded by $2\kappa R/\vartheta$, which tends to zero under the stated condition. At $B=0$, the approximation error vanishes.
\end{proof}

\begin{proof}[Proof of Lemma~\ref{lem:rc_geometry}]

Write $p=p_{\vartheta,\kappa}$ and $g(s)=p(s)-\vartheta s$. The scalar identities in Proposition~\ref{prop:tp_penalty} give $g(0)=g'(0+)=0$ and
\[
0<g''(s)=\frac{2\kappa}{1+6\kappa t(s)/\vartheta}\leq2\kappa,\qquad s>0.
\]
Thus $g$ is convex and nondecreasing on $[0,\infty)$. For $R(B)=\sum_j g(s_j(B))$, convexity of $g$ and the singular value trace inequality give the supporting subgradient $U\operatorname{diag}\{g'(s_j)\}V^*$, where $B=U\operatorname{diag}(s_j)V^*$ is an SVD.

To establish continuity at rank deficient operators, define $q(x)=g'(\sqrt{x})/\sqrt{x}$ for $x>0$ and set $q(0)=2\kappa$. Since $g'(0+)=0$ and $g''(s)\to2\kappa$ as $s\to0$, we have $g'(s)/s\to2\kappa$. Hence $q$ is continuous on $[0,\infty)$. Spectral calculus gives $\nabla R(B)=Bq(B^*B)$, and continuity of this mapping follows from finite dimensional continuous functional calculus and continuity of $B$ in Hilbert--Schmidt norm.

The supporting inequalities at $B$ and $B+H$ yield
\[
0\leq R(B+H)-R(B)-\langle\nabla R(B),H\rangle_{\mathrm{HS}}
\leq\langle\nabla R(B+H)-\nabla R(B),H\rangle_{\mathrm{HS}}
=o(\|H\|_{\mathrm{HS}}).
\]
Therefore, $R$ is Fr\'echet differentiable, with gradient $\nabla R(B)=U\operatorname{diag}\{g'(s_j)\}V^*$.

Since $\mathcal P(B)=\vartheta\|B\|_*+R(B)$ and $R$ is convex and Fr\'echet differentiable, the convex subdifferential sum rule gives $\partial\mathcal P(B)=\vartheta\partial\|B\|_*+\nabla R(B)$. To characterize the nuclear norm subdifferential, let $B=U\operatorname{diag}(s_j)V^*$ be a reduced singular value decomposition, with $s_j>0$. By operator/nuclear norm duality, $D\in\partial\|B\|_*$ if and only if $\|D\|_{\mathrm{op}}\leq1$ and $\langle D,B\rangle_{\mathrm{HS}}=\|B\|_*$. Since $\langle Dv_j,u_j\rangle\leq1$ for every active singular pair, equality in the dual pairing forces $\langle Dv_j,u_j\rangle=1$. The equality condition in Cauchy--Schwarz inequality then gives $Dv_j=u_j$ and $D^*u_j=v_j$. Consequently, $D=UV^*+W$, where $U^*W=0$, $WV=0$, and $\|W\|_{\mathrm{op}}\leq1$. Conversely, every operator of this form satisfies the dual norm bound and attains equality in the dual pairing. Combining this characterization with $\nabla R(B)=U\operatorname{diag}\{g'(s_j)\}V^*$ establishes \eqref{eq:rc_subgradient}. The active and inactive blocks act between orthogonal subspaces, so at least $\operatorname{rank}(B)$ singular values of every $G\in\partial\mathcal P(B)$ are at least $\vartheta$. When $B=0$, the subdifferential is the operator norm ball of radius $\vartheta$.

For $0<s\leq R$, the root equation gives $t(s)\leq s\leq R$, and hence $p''(s)\geq k_R$. It follows that the scalar function $p(s)-k_Rs^2/2$ is convex and nondecreasing on $[0,R]$, with right derivative $\vartheta$ at zero. Extending this scalar function linearly beyond $R$ preserves convexity and monotonicity. The singular value trace inequality therefore shows that $\mathcal P(B)-k_R\|B\|_{\mathrm{HS}}^2/2$ is convex on the operator norm ball $\|B\|_{\mathrm{op}}\leq R$.

For any $G_B\in\partial\mathcal P(B)$, subtracting $k_RB$ from its representation in \eqref{eq:rc_subgradient} replaces the active weights by $p'(s_j)-k_Rs_j\geq\vartheta$, while the inactive block retains operator norm at most $\vartheta$. The scalar supporting inequalities and the singular value trace inequality consequently give, for every $B,C$ in the ball,
\[
\mathcal P(C)\geq\mathcal P(B)+\langle G_B,C-B\rangle_{\mathrm{HS}}+\frac{k_R}{2}\|C-B\|_{\mathrm{HS}}^2.
\]
Applying this inequality with $B$ and $C$ interchanged and adding the resulting inequalities yields \eqref{eq:rc_monotonicity}.
\end{proof}

\begin{proof}[Proof of Proposition~\ref{prop:mr_representer}]

Let $\Pi_V$ denote the orthogonal projection onto $V$, and write $B^V=\Pi_V B$ for the operator obtained by projecting each coefficient function onto $V$. Since every column of $\widetilde Z_i$ belongs to $V$, we have $\langle\widetilde Z_i,B^V\rangle_{\mathrm{HS}}=\langle\widetilde Z_i,B\rangle_{\mathrm{HS}}$ for every $i=1,\ldots,n$. Thus the fitted values and the centered squared loss are unchanged.

Since $\Pi_V$ is an orthogonal projection, $0\preceq\Pi_V\preceq I$, and consequently
\[
(B^V)^*B^V=B^*\Pi_V B\preceq B^*B.
\]
By the min--max principle, $s_j(B^V)\leq s_j(B)$ for every $j=1,\ldots,m$. Both $P_F$ and $\Psi_u$ are nondecreasing in each singular value, so $P(B^V)\leq P(B)$ for either penalty. Therefore, projecting any minimizer onto $V$ produces another minimizer. By uniqueness, the minimizer satisfies $\widehat B=\Pi_V\widehat B$, and hence every component of $\widehat\beta$ belongs to $V$.

Let $d=\dim V>0$ and let $\{\psi_k\}_{k=1}^d$ be an orthonormal basis of $V$. Write $z_{ip}=\sum_{k=1}^d d_{ipk}\psi_k$, where $d_{ipk}=\langle z_{ip},\psi_k\rangle_K$. Since every coefficient function of the minimizer belongs to $V$, we may write $\beta_p=\sum_{k=1}^d B_{kp}\psi_k$, $p=1,\ldots,m$. By orthonormality, the $i$th fitted centered response is $\sum_{p=1}^m\sum_{k=1}^d d_{ipk}B_{kp}$, and the Gram matrix has entries
\[
(W_\beta)_{pq}=\sum_{k=1}^d B_{kp}B_{kq},\qquad p,q=1,\ldots,m.
\]
Consequently, $W_\beta=B'B$ and $\|\beta\|_{\mathcal H}=\|B\|_F$. Thus the finite coordinate matrix and the original coefficient operator have exactly the same singular values, so the finite dimensional criterion preserves both the fitted loss and the penalty. This representation is exact even when the feature functions $z_{ip}$ are linearly dependent.
\end{proof}

\begin{proof}[Proof of Proposition~\ref{prop:mr_prox}]
By von Neumann's trace inequality, the proximal minimization reduces to the singular values of $Z$. For $P=\Psi_u$, let $z\geq0$ denote an input singular value and consider the scalar minimization
\[
\min_{b,r\geq0}\left\{\frac12(b-z)^2+\tau\left(\frac{2b^2}{3r}+\frac{r^2}{3}+ur\right)\right\},
\]
with the convention that $b^2/r$ is zero when $b=r=0$ and infinite when $b>0$ and $r=0$. For $r>0$, minimization over $b$ gives $b=zr/(r+c_\tau)$, where $c_\tau=4\tau/3$. When $r=0$, the perspective term requires $b=0$. Substitution yields the strictly convex function
\[
g_z(r)=\frac{z^2c_\tau}{2(r+c_\tau)}+\frac{\tau r^2}{3}+\tau ur,\qquad r\geq0.
\]
Its right derivative at zero is $g_z'(0+)=\tau u-z^2/(2c_\tau)$, which is nonnegative when $z\leq\tau c_u$. Strict convexity therefore implies that the unique minimizer is $r=0$ in this case. When $z>\tau c_u$, the minimizer is the unique positive solution of \eqref{eq:mr_prox_psi}. The left-hand side of the root equation is strictly increasing in $r$ and exceeds $z^2$ at $r=z^{2/3}$, so this solution belongs to $(0,z^{2/3})$.

It remains to verify that the scalar proximal updates preserve the ordering of the input singular values. Let $b_1,b_2$ be the scalar proximal solutions corresponding to $z_1,z_2\geq0$. Since $h_u$ is convex on $[0,\infty)$, monotonicity of the subdifferential in the two scalar optimality conditions gives
\[
(b_1-b_2)(z_1-z_2)\geq(b_1-b_2)^2.
\]
Consequently, $z_1\geq z_2$ implies $b_1\geq b_2$. Thus the scalar updates preserve the ordering required by the aligned singular value decomposition.

For $P=P_F$, the duality between Schatten norms gives
\[
\|B\|_{S_{4/3}}=\sup_{\|C\|_{S_4}\leq1}\langle B,C\rangle_F.
\]
Since $P_F$ is the support function of the unit $S_4$ ball, the proximal mapping satisfies
\[
\operatorname{prox}_{\tau P_F}(Z)=Z-\Pi_{\{C:\|C\|_{S_4}\leq\tau\}}(Z).
\]
In particular, the proximal mapping vanishes when $\|Z\|_{S_4}\leq\tau$.

Suppose that $\|Z\|_{S_4}>\tau$. By the singular value trace inequality, the projection onto the radius-$\tau$ $S_4$ ball can be chosen with singular vectors aligned with those of $Z$. Its singular values solve
\[
\min_{x_j\geq0}\left\{\frac12\sum_j(x_j-z_j)^2:\sum_jx_j^4\leq\tau^4\right\}.
\]
The constraint is active because $Z$ lies outside the ball. Since Slater's condition holds, the Karush--Kuhn--Tucker conditions yield a multiplier $\nu>0$ satisfying
\[
x_j+4\nu x_j^3=z_j,\qquad \sum_jx_j^4=\tau^4.
\]
For each $z_j>0$, the first equation has a unique positive solution $x_j(\nu)$, while $z_j=0$ implies $x_j(\nu)=0$. Implicit differentiation gives
\[
\frac{dx_j}{d\nu}=-\frac{4x_j^3}{1+12\nu x_j^2}<0,\qquad z_j>0.
\]
Consequently, $\sum_jx_j(\nu)^4$ is continuous and strictly decreasing from $\|Z\|_{S_4}^4>\tau^4$ to zero as $\nu$ increases from zero to infinity. There is therefore a unique $\nu>0$ satisfying the constraint. Since the projected matrix has singular values $x_j$, the proximal minimizer has singular values $z_j-x_j$, establishing \eqref{eq:mr_prox_pf}.
\end{proof}

\begin{proof}[Proof of Proposition~\ref{prop:mr_algorithm}]
We use the proximal gradient descent argument of \citet{PB2014}, retaining the normalization of the squared loss used here. Proximal optimality and the descent inequality for $f$ give, for any $H$,
\[
F(B^+)-F(H)\leq\frac{\|B-H\|_F^2-\|B^+-H\|_F^2}{2t}-\frac{1/t-L_f}{2}\|B^+-B\|_F^2.
\]
Taking $H=B$ shows that $F(B^+)\leq F(B)$ whenever $0<t\leq1/L_f$, including the endpoint $t=1/L_f$.

Taking $H=B_*$ and summing over $j=0,\ldots,k-1$ gives
\[
\sum_{j=0}^{k-1}\{F(B^{(j+1)})-F(B_*)\}\leq\frac{\|B^{(0)}-B_*\|_F^2}{2t}.
\]
Since the objective values are nonincreasing, the left-hand side is at least $k\{F(B^{(k)})-F(B_*)\}$. This establishes \eqref{eq:mr_algorithm_rate} and shows that $F(B^{(k)})\to F(B_*)$.

Coercivity of $F$ ensures that the iterates remain bounded. Every convergent subsequence has a limit with objective value $F(B_*)$, by continuity of $F$. Since $B_*$ is the unique minimizer, every cluster point equals $B_*$. In finite dimension, boundedness and uniqueness of the cluster point imply $B^{(k)}\to B_*$.

To derive the one step descent inequality, optimality of the proximal update gives $g=(B-B^+)/t-\nabla f(B)\in\mu\partial P(B^+)$. The subgradient inequality applied at $H$, together with the quadratic upper bound for $f(B^+)$ and the convexity inequality for $f(H)$, yields
\[
F(B^+)-F(H)\leq\frac1t\langle B-B^+,B^+-H\rangle_F+\frac{L_f}{2}\|B^+-B\|_F^2.
\]
Applying the three point norm identity to the inner product gives the descent inequality used above.

We next verify the conjugate formulas and the primal dual gap bound. To obtain \eqref{eq:mr_conjugates2}, let $q\geq0$ and maximize $qs-2s^2/(3l)-l^2/3-ul$ over $s,l\geq0$, with the conventions used in defining $h_u$. For $l>0$, maximization over $s$ gives $s=3ql/4$, leaving $(3q^2/8-u)l-l^2/3$. Its maximum over $l\geq0$ is $\tfrac34(3q^2/8-u)_+^2$. Applying this calculation to the singular values of $C$, with the singular vectors aligned by von Neumann's trace inequality, establishes \eqref{eq:mr_conjugates2}. The conjugate of $P_F$ follows from duality between the Schatten $4/3$ and Schatten $4$ norms.

For the dual bound, write $\mathbf r=\mathbf y-\mathscr DB$. Completing the square in the loss and applying Fenchel's inequality gives
\[
\operatorname{Gap}(B,v)=\frac1n\left\|\mathbf r-\frac n2v\right\|^2+\mu\left\{P(B)+P^*(\mathscr D^*v/\mu)-\langle B,\mathscr D^*v/\mu\rangle_F\right\}\geq0.
\]
Both terms are nonnegative. At the minimizer $B_*$, the vector $v_*=2(\mathbf y-\mathscr DB_*)/n$ makes the first term vanish, while the optimality condition $\mathscr D^*v_*\in\mu\partial P(B_*)$ makes the second term vanish. Hence $D(v_*)=F(B_*)$.

Since $B^{(k)}\to B_*$, the corresponding residual dual vectors converge to $v_*$. For $P_F$, the rescaling factors converge to one because $\|\mathscr D^*v_*\|_{S_4}\leq\mu$, and the rescaled vectors remain dual feasible. For $\Psi_u$, no rescaling is required and its conjugate is continuous everywhere. Consequently, the primal dual gaps computed by Algorithm~\ref{alg:mr_fit} converge to zero.

To establish measurability, consider the same proximal gradient iteration in the fixed separable Hilbert space $\mathcal H$, starting from zero and using the step size $t=1/(1+L_f)$. At each iteration, the gradient of the squared loss belongs to $V^m$. Orthogonal projection onto $V^m$ cannot increase the proximal squared distance when its input belongs to $V^m$, and it cannot increase either induced penalty because projection does not increase the singular values. By uniqueness of the proximal minimizer, every iterate therefore remains in $V^m$ and agrees with the finite dimensional iteration under the orthonormal coordinate representation.

The feature functions and $L_f$ depend continuously on the observed data in their natural norms. Moreover, the proximal map of a fixed convex penalty is jointly continuous in its input and positive weight. Indeed, if $b=\operatorname{prox}_{\tau P}(z)$ and $g=(z-b)/\tau$, then $g\in\partial P(b)$ and $b=\operatorname{prox}_{\tau'P}\{z+(\tau'-\tau)g\}$ for every $\tau'>0$. Nonexpansiveness consequently gives
\[
\|\operatorname{prox}_{\tau'P}(z')-b\|
\leq\|z'-z\|+|\tau'-\tau|\|g\|.
\]
Thus every iterate is a measurable function of the sample. Since the iterates converge strongly to the unique minimizer, their limit is also measurable.
\end{proof}

\begin{proof}[Proof of Proposition~\ref{prop:mr_spectral_upper}]
Let $D=\mathcal C^{1/2}\mathcal K_I^{1/2}$. The positive eigenvalues of $\mathcal A$ coincide with those of $D^*D$, so $\tau_j=s_j(D)^2$. For each $j\geq1$, intersect the orthogonal complement of the first $j-1$ eigenvectors of $\mathcal K_I$ with the inverse image, under $\mathcal K_I^{1/2}$, of the orthogonal complement of the first $j-1$ eigenvectors of $\mathcal C$. This subspace has codimension at most $2j-2$, and every $f$ in it satisfies
\[
\|Df\|\leq\sqrt{\nu_j\rho_j}\|f\|.
\]
The singular value min--max principle therefore gives $s_{2j-1}(D)\leq\sqrt{\nu_j\rho_j}$. By monotonicity of singular values, it follows that
\[
\tau_k\leq 2^{2(r+s)}c_Kc_X k^{-2(r+s)},\qquad k\geq1.
\]
This proves the spectral bound without requiring the operators to commute.

Under the basic model assumptions, both $\mathcal C$ and $\mathcal K_I$ are trace class, so their square roots are Hilbert--Schmidt. Let $Dv_j=s_j(D)u_j$ be a singular system corresponding to the positive singular values of $D$. For any finite $k$, Cauchy--Schwarz inequality and the orthonormality of the singular vectors give
\[
\sum_{j=1}^k s_j(D)
=\sum_{j=1}^k\langle\mathcal K_I^{1/2}v_j,\mathcal C^{1/2}u_j\rangle
\leq\|\mathcal K_I^{1/2}\|_{\mathrm{HS}}\|\mathcal C^{1/2}\|_{\mathrm{HS}}.
\]
Taking $k\to\infty$ yields $\sum_j\sqrt{\tau_j}<\infty$. Consequently, an infinite two-sided power law $\tau_j\asymp j^{-b}$ requires $b>2$.
\end{proof}

Let $z_i^0=\iota^*(\mathbf X_i-\mathbb E\mathbf X)$, $\overline z=n^{-1}\sum_{i=1}^n z_i^0$, $z_i=z_i^0-\overline z$, and $\overline\varepsilon=n^{-1}\sum_{i=1}^n\varepsilon_i$. The sample-centered covariance operator and noise term are
\[
\widehat{\mathcal A}_c=\frac1n\sum_{i=1}^n z_i\otimes z_i
\]
and
\[
q_c=\frac1n\sum_{i=1}^n\varepsilon_i z_i^0-\overline\varepsilon\,\overline z.
\]
respectively. For an auxiliary scale $\xi>0$, define
\[
\eta_\xi=\left\|(\mathcal A+\xi I)^{-1/2}(\widehat{\mathcal A}_c-\mathcal A)(\mathcal A+\xi I)^{-1/2}\right\|_{\mathrm{op}}
\]
and
\[
\zeta_\xi=\left\|(\mathcal A+\xi I)^{-1/2}q_c\right\|_{\mathcal H}.
\]
The auxiliary scale $\xi$ need not coincide with the regularization parameter $\mu$ in \eqref{eq:mr_coefficient_estimator}.

\begin{lemma}\label{lem:shared_stochastic_bounds}
Under Assumptions~\ref{ass:noise}--\ref{ass:fourth}, for deterministic $\xi>0$ and $0<\delta<1/4$, the following inequalities hold simultaneously with probability at least $1-4\delta$:
\begin{align}
\eta_\xi&\leq h_{n,\delta}(\xi):=\frac{\sqrt{M_4}N(\xi)}{\sqrt{n\delta}}+\frac{N(\xi)}{n\delta},\label{eq:shared_h}\\
\zeta_\xi&\leq t_{n,\delta}(\xi):=\sigma\sqrt{\frac{N(\xi)}{n\delta}}\left(1+\frac1{\sqrt{n\delta}}\right).\label{eq:shared_t}
\end{align}
\end{lemma}
\begin{proof}[Proof of Lemma~\ref{lem:shared_stochastic_bounds}]
Write $B=\mathcal A+\xi I$, $u_i=B^{-1/2}z_i^0$, and $\overline u=n^{-1}\sum_{i=1}^n u_i$. Then $\mathbb E u_i=0$ and $\mathbb E\|u_i\|^2=N(\xi)$. Applying Assumption~\ref{ass:fourth} to the directions $B^{-1/2}e_j$ of an orthonormal basis and using Cauchy--Schwarz inequality gives
\[
\mathbb E\{\langle u_i,e_j\rangle^2\langle u_i,e_k\rangle^2\}
\leq M_4\mathbb E\langle u_i,e_j\rangle^2\,
\mathbb E\langle u_i,e_k\rangle^2.
\]
Summation and monotone convergence yield $\mathbb E\|u_i\|^4\leq M_4N(\xi)^2$.

In the Hilbert space of Hilbert--Schmidt operators, let $V_i=u_i\otimes u_i-\mathbb E(u_i\otimes u_i)$. Independence and $\mathbb E V_i=0$ imply
\[
\mathbb E\left\|\frac1n\sum_{i=1}^n V_i\right\|_{\mathrm{HS}}^2
=\frac1n\mathbb E\|V_1\|_{\mathrm{HS}}^2
\leq\frac{M_4N(\xi)^2}{n}.
\]
Also, $\mathbb E\|\overline u\|^2=N(\xi)/n$. Since
\[
B^{-1/2}(\widehat{\mathcal A}_c-\mathcal A)B^{-1/2}
=\frac1n\sum_{i=1}^n V_i-\overline u\otimes\overline u,
\]
Markov's inequality, together with $\|\overline u\otimes\overline u\|_{\mathrm{op}}=\|\overline u\|^2$ and the domination of operator norm by Hilbert--Schmidt norm, gives \eqref{eq:shared_h} outside two events of probability at most $\delta$ each.

For the noise term, conditional mean zero and Assumption~\ref{ass:noise} give
\[
\mathbb E\left\|\frac1n\sum_{i=1}^n\varepsilon_i u_i\right\|^2
=\frac1n\mathbb E\{\varepsilon_1^2\|u_1\|^2\}
\leq\frac{\sigma^2N(\xi)}n,
\qquad
\mathbb E\overline\varepsilon^2\leq\frac{\sigma^2}n.
\]
The equality follows because distinct summands have zero cross expectations, while the inequality uses $\mathbb E(\varepsilon_i^2\mid\mathbf X_i)\leq\sigma^2$. Since
\[
B^{-1/2}q_c=\frac1n\sum_{i=1}^n\varepsilon_i u_i-\overline\varepsilon\,\overline u,
\]
two further applications of Markov's inequality give \eqref{eq:shared_t}, using the same event controlling $\overline u$ as above. The union bound over the four events proves the lemma.
\end{proof}

\begin{lemma}\label{lem:shared_localization}
Suppose $\|\beta_0\|_{\mathcal H}\leq R_0$ and let $P$ be a finite, nonnegative, convex penalty satisfying \eqref{eq:shared_penalty_growth}. For $\mu,\xi>0$, suppose $\eta_\xi\leq h\leq1/4$, $\zeta_\xi\leq t$, and $F_{n,\mu}(\widetilde\beta)\leq F_{n,\mu}(\beta_0)+\Delta$, where $\Delta\geq0$. If $R>R_0$ satisfies
\begin{equation}\label{eq:shared_radius}
a(R-R_0)^p-Q_0>
\frac{h\xi R^2+4t^2+2t\sqrt{\xi}R+\Delta}{\mu},
\end{equation}
then $\|\widetilde\beta-\beta_0\|_{\mathcal H}<R$ and
\[
\|\widetilde\beta-\beta_0\|_{\mathcal C}^2
\leq2h\xi R^2+8t^2+4t\sqrt{\xi}R+2\mu Q_0+2\Delta.
\]
\end{lemma}
\begin{proof}[Proof of Lemma~\ref{lem:shared_localization}]
Let $f$ satisfy $F_{n,\mu}(f)\leq F_{n,\mu}(\beta_0)+\Delta$, and write $e=f-\beta_0$, $r=\|e\|_{\mathcal H}$, and $s=\|e\|_{\mathcal C}$. Since $\widetilde Y_i-(\mathcal D_n B_0)_i=\varepsilon_i-\overline\varepsilon$ and $\sum_{i=1}^n z_i=0$, expansion of the centered loss gives
\[
\langle e,\widehat{\mathcal A}_c e\rangle+\mu\{P(f)-P(\beta_0)\}
\leq2\langle q_c,e\rangle+\Delta.
\]
By the definition of $\eta_\xi$, we have $|\langle e,(\widehat{\mathcal A}_c-\mathcal A)e\rangle|\leq h(s^2+\xi r^2)$, and hence $\langle e,\widehat{\mathcal A}_c e\rangle\geq(1-h)s^2-h\xi r^2$. Similarly, the definition of $\zeta_\xi$ and Cauchy--Schwarz inequality give $|\langle q_c,e\rangle|\leq t\sqrt{s^2+\xi r^2}\leq t(s+\sqrt{\xi}r)$. Using $h\leq1/4$ and $2ts\leq s^2/4+4t^2$, we obtain
\begin{equation}\label{eq:shared_basic_inequality}
\tfrac12s^2+\mu\{P(f)-P(\beta_0)\}
\leq h\xi r^2+4t^2+2t\sqrt{\xi}r+\Delta.
\end{equation}

Suppose that $r_*=\|\widetilde\beta-\beta_0\|_{\mathcal H}\geq R$. Set $\theta=R/r_*$ and $f=(1-\theta)\beta_0+\theta\widetilde\beta$. Then $\|f-\beta_0\|_{\mathcal H}=R$, and convexity of $F_{n,\mu}$ gives $F_{n,\mu}(f)\leq(1-\theta)F_{n,\mu}(\beta_0)+\theta F_{n,\mu}(\widetilde\beta)\leq F_{n,\mu}(\beta_0)+\Delta$. The reverse triangle inequality yields $\|f\|_{\mathcal H}\geq R-R_0$, so the penalty growth condition implies $P(f)\geq a(R-R_0)^p$. Applying \eqref{eq:shared_basic_inequality} at this point, using $P(\beta_0)\leq Q_0$, and dropping the nonnegative term $s^2/2$ contradicts \eqref{eq:shared_radius}. Therefore $\|\widetilde\beta-\beta_0\|_{\mathcal H}<R$.

Finally, apply \eqref{eq:shared_basic_inequality} with $f=\widetilde\beta$. Since $P(\widetilde\beta)\geq0$, $P(\beta_0)\leq Q_0$, and $r<R$, we obtain
\[
\|\widetilde\beta-\beta_0\|_{\mathcal C}^2
\leq2h\xi R^2+8t^2+4t\sqrt{\xi}R+2\mu Q_0+2\Delta.
\]
\end{proof}

\begin{proof}[Proof of Theorem~\ref{thm:shared_prediction_rate}]
We apply the stochastic bounds of Lemma~\ref{lem:shared_stochastic_bounds} and the localization argument of Lemma~\ref{lem:shared_localization}.

Fix $0<\delta<1/5$. Since $\Delta_n=O_p(\mu_n)$, there exists a finite constant $D_\delta$ such that $\mathbb P(\Delta_n\leq D_\delta\mu_n)\geq1-\delta$ for all sufficiently large $n$. For exact minimizers, take $D_\delta=0$.

Let $R>\max\{1,R_0\}$ be a fixed radius to be chosen below, and set $\xi_n=\mu_nR^{p-2}$ and $\gamma=(2-p)/b$. By the effective dimension bound,
\[
N(\xi_n)\leq C_bc^{-1/b}R^\gamma n^{1/(b+1)}.
\]
Write $h_n=h_{n,\delta}(\xi_n)$ and $t_n=t_{n,\delta}(\xi_n)$. Since $n\delta\geq1$ for all sufficiently large $n$, the bound on $N(\xi_n)$ gives
\[
\frac{t_n^2}{\mu_n}\leq K_\delta R^\gamma,
\qquad
K_\delta=4\sigma^2C_b\delta^{-1}c^{-(1+1/b)}.
\]
For each fixed $R$, we also have $h_n\to0$, since $1/(b+1)<1/2$.

On the event $\Delta_n\leq D_\delta\mu_n$, the right-hand side of the radius condition \eqref{eq:shared_radius} is bounded by
\[
h_nR^p+4K_\delta R^\gamma+2\sqrt{K_\delta}R^{(p+\gamma)/2}+D_\delta.
\]
Because $b>1$ and $1\leq p\leq2$, we have $\gamma<p$ and $(p+\gamma)/2<p$. We may therefore choose $R$ sufficiently large that
\[
a(R-R_0)^p>Q_0+D_\delta+4K_\delta R^\gamma+2\sqrt{K_\delta}R^{(p+\gamma)/2}+1.
\]
After fixing this radius, take $n$ sufficiently large that $h_n\leq1/4$ and $h_nR^p<1$. These choices verify \eqref{eq:shared_radius}.

By Lemma~\ref{lem:shared_stochastic_bounds}, the inequalities $\eta_{\xi_n}\leq h_n$ and $\zeta_{\xi_n}\leq t_n$ hold simultaneously with probability at least $1-4\delta$. Intersecting this event with $\{\Delta_n\leq D_\delta\mu_n\}$ gives probability at least $1-5\delta$. Lemma~\ref{lem:shared_localization} then yields $\|\widetilde\beta_n-\beta_0\|_{\mathcal H}<R$ and
\[
\frac{\|\widetilde\beta_n-\beta_0\|_{\mathcal C}^2}{\mu_n}
\leq2h_nR^p+8K_\delta R^\gamma+4\sqrt{K_\delta}R^{(p+\gamma)/2}+2Q_0+2D_\delta.
\]
The right-hand side is bounded independently of $n$, since $R$ and $D_\delta$ are fixed and $h_n\to0$. As $\delta$ can be chosen arbitrarily small, this proves $\|\widetilde\beta_n-\beta_0\|_{\mathcal H}=O_p(1)$ and $\|\widetilde\beta_n-\beta_0\|_{\mathcal C}^2=O_p(\mu_n)$. Substituting $\mu_n=cn^{-b/(b+1)}$ gives \eqref{eq:shared_prediction_rate}.

The constants depend only on the fixed model, penalty, and tuning parameters. Consequently, the same argument gives the asserted uniform bounds when these constants are common across the parameter class and, for approximate minimizers, the objective gap condition holds uniformly.
\end{proof}

\begin{proof}[Proof of Corollary~\ref{cor:mr_intercept_rate}]
Let $e_n=\widetilde\beta_n-\beta_0$ and $\overline z=n^{-1}\sum_{i=1}^n\iota^*(\mathbf X_i-\mathbb E\mathbf X)$. The regression model and the definition of the estimated intercept give $\widetilde\alpha_n-\alpha_0=\overline\varepsilon-\langle\overline{\mathbf X},e_n\rangle_2$. Consequently, the difference between the true and fitted regression functions at an independent test covariate $\mathbf X^*$ is $\overline\varepsilon-\langle\overline z,e_n\rangle_{\mathcal H}+\langle\mathbf X^*-\mathbb E\mathbf X,e_n\rangle_2$. Conditional on $\mathcal F_n$, the last term has mean zero and variance $\|e_n\|_{\mathcal C}^2$. The conditional mean-zero assumption on the test error eliminates the remaining cross terms, yielding
\[
\mathcal E_n=\|e_n\|_{\mathcal C}^2+\{\overline\varepsilon-\langle\overline z,e_n\rangle_{\mathcal H}\}^2.
\]

Independence and the moment assumptions give $\mathbb E\overline\varepsilon^2\leq\sigma^2/n$ and $\mathbb E\|\overline z\|_{\mathcal H}^2=\operatorname{Tr}(\mathcal A)/n$. Hence $\overline\varepsilon=O_p(n^{-1/2})$ and $\|\overline z\|_{\mathcal H}=O_p(n^{-1/2})$. By Theorem~\ref{thm:shared_prediction_rate}, $\|e_n\|_{\mathcal H}=O_p(1)$, so Cauchy--Schwarz inequality gives $\langle\overline z,e_n\rangle_{\mathcal H}=O_p(n^{-1/2})$. Therefore the second term in the displayed identity is $O_p(n^{-1})$. Combining this with \eqref{eq:shared_prediction_rate} establishes the stated prediction rate.
\end{proof}

\begin{proof}[Proof of Theorem~\ref{thm:mr_coefficient}]
Let $\{\phi_j\}$ be orthonormal eigenvectors corresponding to the positive eigenvalues $\{\tau_j\}$ of $\mathcal A$, and write $f_j=\langle f,\phi_j\rangle_{\mathcal H}$. For $0<q<1$, H\"older's inequality gives
\[
|f|_q^2=\sum_j(\tau_jf_j^2)^q(f_j^2)^{1-q}
\leq\left(\sum_j\tau_jf_j^2\right)^q\left(\sum_jf_j^2\right)^{1-q}
\leq\|f\|_{\mathcal C}^{2q}\|f\|_{\mathcal H}^{2(1-q)}.
\]
The inequality follows first for finite partial sums and then by monotone convergence. Components in the null space of $\mathcal A$ do not contribute to the left-hand side, so injectivity is unnecessary.

Applying this inequality to $e_n$ and using Theorem~\ref{thm:shared_prediction_rate} gives $|e_n|_q^2=O_p(\mu_n^q)$ for every $0<q\leq1$. Under \eqref{eq:mr_upper_link}, we also have
\[
\|e_n\|_2^2=\langle e_n,\mathcal T e_n\rangle_{\mathcal H}
\leq L_q|e_n|_q^2,
\]
which establishes the ordinary coefficient rate. The uniform conclusions follow from the same deterministic inequalities and the uniform bounds in Theorem~\ref{thm:shared_prediction_rate}, provided that $L_q$ is common to the parameter class.
\end{proof}

\begin{proof}[Proof of Proposition~\ref{prop:mr_identification}]
The inclusion $\iota:\mathcal H\to L^2(T;\mathbb R^m)$ is compact because its squared singular values are the summable eigenvalues of $\mathcal K_I$. For $R<\infty$, define
\[
\omega_R(t)=\sup\{\|f\|_2:\|f\|_{\mathcal H}\leq R,\ \|\mathcal A^{1/2}f\|_{\mathcal H}\leq t\}.
\]
Suppose that $\mathcal A$ is injective. If $\omega_R(t)$ did not tend to zero as $t\to 0$, there would exist a bounded sequence $(f_k)$ in $\mathcal H$ whose prediction seminorm tends to zero while $\|f_k\|_2$ remains bounded away from zero. Passing to a weakly convergent subsequence, say $f_k\rightharpoonup f$, gives $\mathcal A^{1/2}f=0$ because $\mathcal A^{1/2}$ is bounded. Injectivity implies $f=0$, while compactness of $\iota$ gives $\|\iota f_k\|_2\to0$, a contradiction. Hence $\omega_R(t)\to0$.

By Theorem~\ref{thm:shared_prediction_rate}, $\|e_n\|_{\mathcal H}=O_p(1)$ and $\|\mathcal A^{1/2}e_n\|_{\mathcal H}=o_p(1)$. For any $\epsilon,\eta>0$, choose $R$ so that $\mathbb P(\|e_n\|_{\mathcal H}>R)<\epsilon$ for all sufficiently large $n$, and then choose $t>0$ with $\omega_R(t)<\eta$. It follows that
\[
\mathbb P(\|e_n\|_2>\eta)
\leq\mathbb P(\|e_n\|_{\mathcal H}>R)
+\mathbb P(\|\mathcal A^{1/2}e_n\|_{\mathcal H}>t).
\]
Taking the limit superior and then letting $\epsilon\to 0$ proves $\|e_n\|_2=o_p(1)$.

If $\mathcal A$ is not injective, choose $0\ne h\in\ker\mathcal A$ and a nonzero scalar $t$ satisfying $|t|\|h\|_{\mathcal H}\leq R_0$. Since $\mathbb E\langle\mathbf X-\mathbb E\mathbf X,h\rangle_2^2=0$, the parameter pairs $(0,0)$ and $(-t\langle\mathbb E\mathbf X,h\rangle_2,th)$ induce the same conditional response distribution. Their coefficients are distinct in $L^2$, since $\iota$ is injective, but both belong to the RKHS ball. Thus coefficient recovery is not identifiable over this ball.

Finally, injectivity alone does not guarantee a uniform polynomial coefficient rate. To see this, consider $m=1$ and a uniformly bounded continuous orthonormal basis $\{\psi_j\}_{j\geq1}$ of $L^2(T)$. Let $\mathcal K_I\psi_j=j^{-4}\psi_j$ and $\mathcal C\psi_j=e^{-j}\psi_j$. These operators define a continuous RKHS kernel and a trace class covariance, and the resulting operator $\mathcal A$ is injective. The RKHS-orthonormal vectors $\phi_j=j^{-2}\psi_j$ satisfy
\[
\|\phi_j\|_2=j^{-2},
\qquad
\|\mathcal A^{1/2}\phi_j\|_{\mathcal H}^2=j^{-4}e^{-j}.
\]
Take centered Gaussian predictors with covariance $\mathcal C$ and independent Gaussian errors of variance $\sigma^2>0$. For $j_n=\lceil2\log n\rceil$, consider the two coefficients $0$ and $R_0\phi_{j_n}$. Their sample distributions have Kullback--Leibler divergence
\[
\frac{nR_0^2j_n^{-4}e^{-j_n}}{2\sigma^2}\to0,
\]
whereas their $L^2$ distance is $R_0j_n^{-2}$, of order $(\log n)^{-2}$. The two-point testing bound therefore rules out a uniform $O_p(n^{-a})$ coefficient rate over the RKHS ball for every fixed $a>0$.
\end{proof}

\begin{proof}[Proof of Proposition~\ref{prop:mr_power_link}]
Let $\{\psi_j\}_{j\geq1}$ be the orthonormal eigenbasis of the scalar kernel integral operator, with corresponding eigenvalues $\{\rho_j\}_{j\geq1}$. The functions $\sqrt{\rho_j}\psi_j$, placed in each component, form an orthonormal basis of $\mathcal H$ and are eigenvectors of $\mathcal T$ with eigenvalues $\rho_j$. Since $\mathcal K_I$ has the same positive eigenvalues on the corresponding $L^2$ eigenvectors, spectral calculus gives
\[
\iota^*\mathcal K_I^v\iota=\mathcal T^{1+v},\qquad v>0.
\]
Indeed, both sides act on each RKHS basis vector by multiplication by $\rho_j^{1+v}$, and the identity extends to $\mathcal H$ by completeness.

Pulling back \eqref{eq:mr_one_sided_power} therefore gives
\[
c_-\mathcal T^{1+s/r}\preceq\mathcal A.
\]
The eigenvalue min--max principle implies
\[
\tau_k\geq c_-\rho_{\lceil k/m\rceil}^{1+s/r}
\gtrsim k^{-2(r+s)}.
\]
On the other hand, Proposition~\ref{prop:mr_spectral_upper} and the assumed eigenvalue upper bounds for $\mathcal K_I$ and $\mathcal C$ give $\tau_k\lesssim k^{-2(r+s)}$. Hence $\tau_k\asymp k^{-2(r+s)}$.

Set $q=r/(r+s)\in(0,1)$. Applying the Loewner--Heinz inequality to the preceding operator comparison yields
\[
c_-^q\mathcal T\preceq\mathcal A^q,
\]
or equivalently $\mathcal T\preceq c_-^{-q}\mathcal A^q$. Theorem~\ref{thm:mr_coefficient}, with $b=2(r+s)$, then gives
\[
\|\widetilde\beta_n-\beta_0\|_2^2
=O_p\left(n^{-2r/\{2(r+s)+1\}}\right)
\]
under the stated assumptions on the regularization parameters and optimization error.

Under \eqref{eq:mr_two_sided_power}, the same pullback argument gives
\[
c_-\mathcal T^{1+s/r}
\preceq\mathcal A
\preceq c_+\mathcal T^{1+s/r}.
\]
Applying the Loewner--Heinz inequality to both inequalities yields
\[
c_-^q\mathcal T\preceq\mathcal A^q
\preceq c_+^q\mathcal T,
\]
which is equivalent to the asserted two-sided comparison.
\end{proof}

\begin{proof}[Proof of Theorem~\ref{thm:mr_minimax}]
Let $\{\phi_j\}_{j\geq1}$ be RKHS-orthonormal eigenvectors corresponding to the positive eigenvalues $\{\tau_j\}_{j\geq1}$ of $\mathcal A$. Set $\kappa=\left(16R_0^2d_+/\sigma_0^2\right)^{1/(b+1)}$, $k=\lceil\kappa n^{1/(b+1)}\rceil$, and $a_k=R_0/\sqrt{k}$, and define
\[
\beta_\theta=a_k\sum_{j=1}^k\theta_j\phi_{k+j},
\qquad
\theta\in\{-1,1\}^k.
\]
By orthonormality, $\|\beta_\theta\|_{\mathcal H}^2=ka_k^2=R_0^2$, so every alternative belongs to $\mathcal B(R_0)$.

Since the predictor distribution is common to all alternatives and the errors are independent Gaussian variables with variance $\sigma_0^2$, the Kullback--Leibler divergence between two sample distributions is
\[
\operatorname{KL}\bigl(P_\beta^{(n)},P_{\beta'}^{(n)}\bigr)
=\frac{n}{2\sigma_0^2}\|\beta-\beta'\|_{\mathcal C}^2.
\]
For neighboring vertices $\theta$ and $\theta'$ differing in exactly one coordinate, the spectral upper bound gives
\[
\operatorname{KL}\bigl(P_{\beta_\theta}^{(n)},P_{\beta_{\theta'}}^{(n)}\bigr)
=\frac{2na_k^2\tau_{k+j}}{\sigma_0^2}
\leq\frac{2nR_0^2d_+}{\sigma_0^2k^{b+1}}
\leq\frac18.
\]
By Pinsker's inequality, the total variation distance between neighboring distributions is at most $1/4$.

For an arbitrary $\mathcal H$-valued estimator $\widehat\beta$, decode the sign of each coefficient $\langle\widehat\beta,\phi_{k+j}\rangle_{\mathcal H}$, assigning zero to the positive sign, and let $H_\theta$ denote the number of incorrectly decoded signs. For each coordinate, pair vertices that agree in all other coordinates, following the hypercube testing argument of \citet{T2009}. The sum of the two testing error probabilities for any such pair is at least $1-1/4=3/4$. Averaging over the $2^{k-1}$ pairs and then over coordinates yields
\[
2^{-k}\sum_\theta\mathbb E_\theta H_\theta\geq\frac{3k}{8}.
\]
Since $0\leq H_\theta\leq k$, we also have
\[
2^{-k}\sum_\theta\mathbb E_\theta H_\theta
\leq\frac{k}{8}
+k\,2^{-k}\sum_\theta P_{\beta_\theta}^{(n)}(H_\theta>k/8).
\]
Consequently,
\[
2^{-k}\sum_\theta P_{\beta_\theta}^{(n)}(H_\theta>k/8)
\geq\frac14.
\]
Each incorrectly decoded sign contributes at least $a_k^2$ to the squared error in its RKHS coordinate. By the spectral lower bound, for every $0\leq q\leq1$,
\[
|\widehat\beta-\beta_\theta|_q^2
\geq a_k^2d_-^q(2k)^{-bq}H_\theta.
\]
For $q=0$, this inequality uses only the selected positive spectral coordinates and remains valid even if $\mathcal A$ has a nontrivial kernel. Since $k\leq2\kappa n^{1/(b+1)}$ for all sufficiently large $n$, the event $H_\theta>k/8$ implies
\[
|\widehat\beta-\beta_\theta|_q^2
>
\frac{R_0^2d_-^q}{8\,2^{bq}(2\kappa)^{bq}}
n^{-bq/(b+1)}.
\]
Thus we may take
\[
c_q=\frac{R_0^2d_-^q}{8\,2^{bq}(2\kappa)^{bq}}.
\]
In particular, $c_0=R_0^2/8$. Replacing the average probability by its supremum over the alternatives and then taking the infimum over estimators proves \eqref{eq:mr_minimax_bound}.

For the extension to arbitrary prediction rules, define
\[
h_j(x)=\frac{\langle x,\phi_j\rangle_2}{\sqrt{\tau_j}}.
\]
Since the predictors are centered, the functions $\{h_j\}_{j\geq1}$ are orthonormal in $L^2(P_X)$. Let $g$ be an arbitrary jointly measurable prediction rule. On realizations where $g\in L^2(P_X)$, Bessel's inequality gives
\[
\|g-g_{\beta_\theta}\|_{L^2(P_X)}^2
\geq
\sum_{j=1}^k\tau_{k+j}
\left\{
\frac{\langle g,h_{k+j}\rangle_{L^2(P_X)}}{\sqrt{\tau_{k+j}}}
-a_k\theta_j
\right\}^2,
\]
where $g_{\beta_\theta}(x)=\langle x,\beta_\theta\rangle_2$. Decoding the signs of the displayed coefficients and applying the preceding testing argument gives the same lower bound for squared prediction loss. If $g\notin L^2(P_X)$, its loss is infinite and the conclusion holds automatically. The experiment with intercept fixed at zero is also a submodel of the regression model with unknown intercept.

Finally, suppose that $\ell_q\mathcal A^q\preceq\mathcal T$ for some $0<q\leq1$. For an arbitrary $L^2(T;\mathbb R^m)$-valued estimator $\widehat\beta$, let $\widehat\beta_V$ be its orthogonal projection in $L^2$ onto $V_k=\operatorname{span}\{\phi_{k+1},\ldots,\phi_{2k}\}$. Every alternative $\beta_\theta$ belongs to $V_k$, and therefore
\[
\|\widehat\beta-\beta_\theta\|_2^2
\geq\|\widehat\beta_V-\beta_\theta\|_2^2
\geq\ell_q|\widehat\beta_V-\beta_\theta|_q^2.
\]
The projected estimator is $\mathcal H$-valued and measurable because $V_k$ is finite dimensional and its $L^2$ Gram matrix is positive definite by injectivity of the inclusion. Applying the established intermediate loss lower bound to $\widehat\beta_V$ proves the ordinary squared $L^2$ lower bound with constant $\ell_qc_q$.
\end{proof}

\begingroup\setlength{\emergencystretch}{1.5em}
\begin{proof}[Proof of Lemma~\ref{lem:lc_curvature}]
For $s>0$, the scalar identities give $h_u'(s)=\frac43\sqrt{l_u(s^2)+\frac32u}$ and $h_u''(s)=\frac{4}{9\{l_u(s^2)+u\}}$. The second identity follows from $s=l_u(s^2)\sqrt{l_u(s^2)+3u/2}$ and $h_u'(s)=4s/\{3l_u(s^2)\}$. Since $l_u$ is increasing, $h_u''(s)\geq k_{R,u}$ for $0<s\leq R$. Write $k=k_{R,u}$ and define $f(s)=h_u(s)-ks^2/2$ on $[0,R]$. The function $f$ is convex and nondecreasing because $f''(s)\geq0$ for $s>0$ and $f'(0+)=2\sqrt{2u/3}\geq0$. This conclusion also holds for $u=0$, where $h_0(s)=s^{4/3}$ and $f'(0+)=0$, despite the unbounded second derivative at the origin.

Let $B=\sum_{j=1}^r s_ja_jb_j^*$ and define $W=V_u(B)-kB$. The positive singular values of $W$ are $w_j=f'(s_j)=h_u'(s_j)-ks_j$, which are nonnegative and nonincreasing in $j$. At zero singular values, choose the supporting slope zero, which is valid because $f$ is convex and nondecreasing on $[0,R]$. Applying the scalar supporting inequality to the ordered singular values of $B$ and $C$ gives
\[
\sum_j f(s_j(C))
\geq \sum_j f(s_j(B))
+\sum_j w_j\{s_j(C)-s_j(B)\},
\]
where the singular values and weights are extended by zeros as needed. By the singular value trace inequality (see \citealp{B1997}),
\[
\langle W,C\rangle_{\mathrm{HS}}
\leq\sum_j w_js_j(C),
\qquad
\langle W,B\rangle_{\mathrm{HS}}
=\sum_j w_js_j(B).
\]
Consequently,
\[
\sum_j f(s_j(C))
\geq\sum_j f(s_j(B))
+\langle W,C-B\rangle_{\mathrm{HS}}.
\]
Since this supporting inequality holds for every pair $B,C$ in the operator norm ball, the spectral function $B\mapsto\sum_j f(s_j(B))$ is convex on that ball. Substituting $W=V_u(B)-kB$ and using
\[
\|C\|_{\mathrm{HS}}^2-\|B\|_{\mathrm{HS}}^2
-2\langle B,C-B\rangle_{\mathrm{HS}}
=\|C-B\|_{\mathrm{HS}}^2
\]
establishes \eqref{eq:lc_support}.

Finally, the formula for $h_u'$ yields
\[
\|V_u(B)\|_{\mathrm{HS}}^2
=\sum_{j=1}^r h_u'(s_j)^2
=\frac{16}{9}\sum_{j=1}^r l_u(s_j^2)+\frac83ur.
\]
The defining relation $s^2=l_u(s^2)^2\{l_u(s^2)+3u/2\}$ implies $l_u(s^2)\leq s^{2/3}$. H\"older's inequality gives
\[
\sum_{j=1}^r l_u(s_j^2)
\leq\sum_{j=1}^r s_j^{2/3}
\leq r^{2/3}\left(\sum_{j=1}^r s_j^2\right)^{1/3},
\]
which proves \eqref{eq:lc_rank_bias}. Since $h_u'(s)>0$ for every $s>0$, the rank of $V_u(B)$ equals $r$. The case $r=0$ follows directly from $V_u(0)=0$.
\end{proof}
\endgroup

\begin{proof}[Proof of Theorem~\ref{thm:lc_oracle}]
Fix a comparator $B$ in the stated ball and write $H=\widehat B-B$, $a=B-B_0$, $e=\widehat B-B_0=H+a$, and $k=k_{R,u}$. Let $M=(\widehat B+B)/2$, which belongs to the same operator norm ball. The quadratic loss identity and Lemma~\ref{lem:lc_curvature} give
\[
F_{n,\mu}(M)\leq\frac12F_{n,\mu}(\widehat B)+\frac12F_{n,\mu}(B)
-\frac14\|\mathcal D_nH\|_n^2-\frac18\mu k\|H\|_{\mathrm{HS}}^2.
\]
Since the objective gap condition implies $F_{n,\mu}(\widehat B)\leq F_{n,\mu}(M)+\Delta$, we obtain
\[
F_{n,\mu}(\widehat B)-F_{n,\mu}(B)
\leq-\frac12\|\mathcal D_nH\|_n^2
-\frac14\mu k\|H\|_{\mathrm{HS}}^2+2\Delta.
\]
Expanding the empirical losses about the true centered model and applying \eqref{eq:lc_support} yields
\begin{align}
\label{eq:lc_proof_basic}
\|\mathcal D_ne\|_n^2
+\frac12\|\mathcal D_nH\|_n^2
+\frac34\mu k\|H\|_{\mathrm{HS}}^2
\leq{}&
\|\mathcal D_na\|_n^2
+2\left\langle N_n-\frac{\mu}{2}V_u(B),H\right\rangle_{\mathrm{HS}}
+2\Delta.
\end{align}
The coefficient $3/4$ combines the curvature contribution from the midpoint inequality with the supporting inequality for the penalty.

On the event $\eta_\xi\leq h$, the covariance deviation bound gives, for every coefficient operator $D$,
\[
\left|\|\mathcal D_nD\|_n^2-\|\mathcal A^{1/2}D\|_{\mathrm{HS}}^2\right|
\leq h\left\{\|\mathcal A^{1/2}D\|_{\mathrm{HS}}^2
+\xi\|D\|_{\mathrm{HS}}^2\right\}.
\]
Applying the lower bound to $e$ and $H$ and the upper bound to $a$ in \eqref{eq:lc_proof_basic}, and using $\|e\|_{\mathrm{HS}}^2\leq2\|H\|_{\mathrm{HS}}^2+2\|a\|_{\mathrm{HS}}^2$ and $\xi=\mu k$, gives
\begin{align*}
&(1-h)\mathcal R(\widehat B)
+\frac{1-h}{2}\|\mathcal A^{1/2}H\|_{\mathrm{HS}}^2
+\left(\frac34-\frac52h\right)\xi\|H\|_{\mathrm{HS}}^2\\
&\leq(1+h)\mathcal R(B)+3h\xi\|a\|_{\mathrm{HS}}^2
+2\left\langle N_n-\frac{\mu}{2}V_u(B),H\right\rangle_{\mathrm{HS}}
+2\Delta.
\end{align*}
Since $h\leq1/8$, both coefficients of the regularized $H$ terms are at least $7/16$. Define
\[
w=\left\|(\mathcal A+\xi I)^{-1/2}
\left(N_n-\frac{\mu}{2}V_u(B)\right)\right\|_{\mathrm{HS}}.
\]
Cauchy--Schwarz inequality and Young's inequality yield
\[
2\left\langle N_n-\frac{\mu}{2}V_u(B),H\right\rangle_{\mathrm{HS}}
\leq2w\|H\|_\xi
\leq\frac14\|H\|_\xi^2+4w^2.
\]
The remaining coefficient of $\|H\|_\xi^2$ on the left is at least $3/16$, so this nonnegative term may be discarded. Finally,
\[
4w^2
\leq8\zeta_\xi^2+2\mu^2\mathfrak b_{u,\xi}(B)
\leq8t^2+2\mu^2\mathfrak b_{u,\xi}(B),
\]
which proves \eqref{eq:lc_oracle}. Since the defining event is independent of the comparator, the inequality holds simultaneously for all $B$ in the stated operator norm ball.
\end{proof}

\begin{proof}[Proof of Corollary~\ref{cor:lc_rate}]
Under the isometric identification of coefficient functions with coefficient operators, $N_n$ coincides with the centered noise vector $q_c$ in Lemma~\ref{lem:shared_stochastic_bounds}. Hence \eqref{eq:lc_stochastic} follows directly from that lemma. For fixed $R$, the choice $\xi=\mu k_{R,u}$ is deterministic. Intersecting the stochastic event with $\{\|\widehat B\|_{\mathrm{op}}\leq R\}$ and applying Theorem~\ref{thm:lc_oracle} establishes the stated probability bound by a union bound, without requiring independence between the events.

For the asymptotic assertion, fix $\epsilon>0$ and choose $\delta<\epsilon/8$. Theorem~\ref{thm:shared_prediction_rate} gives $\|\widehat B_n-B_0\|_{\mathrm{HS}}=O_p(1)$, so a sufficiently large deterministic $R>R_0$ can be chosen such that $\mathbb P(\|\widehat B_n\|_{\mathrm{op}}>R)<\epsilon/2$ for all sufficiently large $n$. For fixed $u$ and $R$, the curvature constant $k_{R,u}>0$ is independent of $n$, and therefore $\xi_n=\mu_n k_{R,u}\asymp\mu_n$. By Assumption~\ref{ass:spectrum},
\[
N(\xi_n)=O(\xi_n^{-1/b})=O(n^{1/(b+1)}).
\]
Since $b>1$, the stochastic bounds imply
\[
h_{n,\delta}(\xi_n)=o(1),
\qquad
t_{n,\delta}(\xi_n)^2=O(\mu_n).
\]
In particular, $h_{n,\delta}(\xi_n)\leq1/8$ for all sufficiently large $n$.

Taking $B=B_0$ in \eqref{eq:lc_oracle} eliminates the approximation terms. Moreover,
\[
\mathfrak b_{u,\xi_n}(B_0)
\leq\xi_n^{-1}\|V_u(B_0)\|_{\mathrm{HS}}^2.
\]
By \eqref{eq:lc_rank_bias}, Assumption~\ref{ass:radius}, and the fixed values of $m$ and $u$, we have $\|V_u(B_0)\|_{\mathrm{HS}}^2=O(1)$. Consequently,
\[
\mu_n^2\mathfrak b_{u,\xi_n}(B_0)
=O(\mu_n^2/\xi_n)=O(\mu_n).
\]
Combining these bounds with $\Delta_n=O_p(\mu_n)$ in \eqref{eq:lc_oracle} yields $\mathcal R(\widehat B_n)=O_p(\mu_n)$. Since the probability of the localization and stochastic event can be made arbitrarily close to one, the conclusion follows.
\end{proof}

\begin{proof}[Proof of Theorem~\ref{thm:sr_rates}]
Put $Q_0=\sqrt m R_0+cR_0^2$ and choose a fixed $R>2Q_0+R_0$. On the event $\|N_n\|_{\mathrm{HS}}\leq\vartheta_n/4$, objective comparison with $B_0$, the bounds $F_c(B_0)\leq Q_0$ and $F_c(B)\geq\|B\|_{\mathrm{HS}}$, and the triangle inequality give
\[
\vartheta_n\|\widehat B_n\|_{\mathrm{HS}}
\leq\frac{\vartheta_n}{2}
\left(\|\widehat B_n\|_{\mathrm{HS}}+R_0\right)
+\vartheta_n Q_0.
\]
Consequently, $\|\widehat B_n\|_{\mathrm{HS}}\leq2Q_0+R_0$ on this event. The conditional noise variance bound gives $\mathbb E\|N_n\|_{\mathrm{HS}}^2\leq\sigma^2\operatorname{Tr}(\mathcal A)/n$. Hence, by Markov's inequality,
\[
\mathbb P(\|\widehat B_n\|_{\mathrm{op}}>R)
\leq\frac{16\sigma^2\operatorname{Tr}(\mathcal A)}
{n\vartheta_n^2}\to0.
\]
Since $\|B_0\|_{\mathrm{op}}\leq R_0<R$, both $B_0$ and $\widehat B_n$ belong to the operator norm ball of radius $R$ with probability tending to one.

By Lemma~\ref{lem:rc_geometry}, $F_c$ is strongly convex on this ball with constant
\[
k=\frac{2c}{1+6cR}>0.
\]
Set $\xi_n=\vartheta_n k/2$ and abbreviate $e=\widehat B_n-B_0$, $\vartheta=\vartheta_n$, and $\xi=\xi_n$. The optimality condition gives $\widehat G\in\partial F_c(\widehat B_n)$ satisfying $2\widehat{\mathcal A}_c e-2N_n+\vartheta\widehat G=0$. Taking its inner product with $e$ and applying the strong monotonicity inequality to $\widehat G$ and the source subgradient $G_0$ yields
\[
2\langle e,\widehat{\mathcal A}_c e\rangle_{\mathrm{HS}}
+\vartheta k\|e\|_{\mathrm{HS}}^2
\leq
2\left\langle N_n-\frac{\vartheta}{2}G_0,e\right\rangle_{\mathrm{HS}}.
\]
On the event $\eta_\xi\leq h<1$, the left side is at least $2(1-h)\|e\|_\xi^2$, where
\[
\|e\|_\xi^2
=\|\mathcal A^{1/2}e\|_{\mathrm{HS}}^2
+\xi\|e\|_{\mathrm{HS}}^2.
\]
Cauchy--Schwarz inequality in the regularized norm therefore gives, including the case $e=0$,
\begin{align}
\|e\|_\xi^2
&\leq
\frac{\left\|(\mathcal A+\xi I)^{-1/2}
\left(N_n-\frac{\vartheta}{2}G_0\right)\right\|_{\mathrm{HS}}^2}
{(1-h)^2}\notag\\
&\leq
\frac{2\zeta_\xi^2+\vartheta^2S_0^2/2}
{(1-h)^2}.
\label{eq:sr_energy}
\end{align}
For the second inequality, the source condition \eqref{eq:sr_source} and spectral calculus imply
\[
\|(\mathcal A+\xi I)^{-1/2}G_0\|_{\mathrm{HS}}
=
\|(\mathcal A+\xi I)^{-1/2}\mathcal A^{1/2}W_0\|_{\mathrm{HS}}
\leq S_0.
\]
Thus the source condition controls the squared regularization contribution in \eqref{eq:sr_energy} by a constant multiple of $\vartheta_n^2$.

By Assumption~\ref{ass:spectrum} and $\xi_n\asymp\vartheta_n$, the effective dimension satisfies $N(\xi_n)=O(\vartheta_n^{-1/b})$. Since $n\vartheta_n^2\to\infty$ and $b>1$, we have
\[
\frac{N(\xi_n)}{\sqrt n}
=O\left(\frac{\vartheta_n^{-1/b}}{\sqrt n}\right)
=o(1).
\]
Lemma~\ref{lem:shared_stochastic_bounds} consequently gives $\eta_{\xi_n}=o_p(1)$ and
\[
\zeta_{\xi_n}^2
=O_p\left(\frac{N(\xi_n)}{n}\right)
=O_p\left(\frac{\vartheta_n^{-1/b}}{n}\right).
\]
Combining these bounds with the localization event and \eqref{eq:sr_energy} yields
\[
\|e\|_{\xi_n}^2
=O_p\left(\vartheta_n^2+\frac{\vartheta_n^{-1/b}}{n}\right)
=O_p(d_n).
\]
Since $\xi_n$ is a fixed positive multiple of $\vartheta_n$, the two nonnegative components of the regularized norm give
\[
\|\mathcal A^{1/2}e\|_{\mathrm{HS}}^2=O_p(d_n),
\qquad
\|e\|_{\mathrm{HS}}^2=O_p(d_n/\vartheta_n).
\]
For $0\leq q\leq1$, spectral interpolation gives
\[
|e|_q^2
\leq
\|\mathcal A^{1/2}e\|_{\mathrm{HS}}^{2q}
\|e\|_{\mathrm{HS}}^{2(1-q)}
=O_p(d_n\vartheta_n^{q-1}).
\]
The asserted ordinary $L^2$ coefficient bound follows from $\mathcal T\preceq L_q\mathcal A^q$. All constants in the localization and stochastic bounds can be chosen uniformly under the stated assumptions, which establishes the uniform assertions.
\end{proof}

\begin{proof}[Proof of Proposition~\ref{prop:sr_directions}]
Let $p_c=p_{1,c}$. By Lemma~\ref{lem:rc_geometry}, we may choose
\[
G_0=\sum_{j=1}^r p_c'(s_j)a_jv_j^*\in\partial F_c(B_0),
\]
with the inactive subgradient block equal to zero. Since $\mathcal A H=\Gamma H$, functional calculus gives $\mathcal A^{1/2}H=\Gamma^{1/2}H$. The range assumptions in \eqref{eq:sr_directions} therefore allow us to define
\[
W_0=\sum_{j=1}^r p_c'(s_j)\Gamma^{-1/2}a_jv_j^*.
\]
Then $\mathcal A^{1/2}W_0=G_0$. By orthonormality of the right singular vectors,
\[
\|W_0\|_{\mathrm{HS}}^2
=\sum_{j=1}^r p_c'(s_j)^2
\|\Gamma^{-1/2}a_j\|_K^2.
\]
Since $p_c'(0+)=1$, $p_c''(s)\leq2c$ for $s>0$, and $s_j\leq R_0$, we obtain
\[
\|W_0\|_{\mathrm{HS}}^2
\leq(1+2cR_0)^2 S_U^2.
\]
This proves \eqref{eq:sr_source} with the stated constant. When $B_0=0$, the choice $G_0=W_0=0$ satisfies the source condition.

The directional range condition is also necessary. Indeed, if $G=\Gamma^{1/2}W\in\partial F_c(B_0)$, the subgradient characterization \eqref{eq:rc_subgradient} gives $Gv_j=p_c'(s_j)a_j$. Since $p_c'(s_j)>0$, necessarily $a_j\in\operatorname{Ran}(\Gamma^{1/2})$, and injectivity yields $Wv_j=p_c'(s_j)\Gamma^{-1/2}a_j$. Consequently,
\[
\|W\|_{\mathrm{HS}}^2
\geq\sum_{j=1}^r p_c'(s_j)^2
\|\Gamma^{-1/2}a_j\|_K^2.
\]
The constructed $W_0$ attains this lower bound because it vanishes on the orthogonal complement of $\operatorname{span}\{v_1,\ldots,v_r\}$.

For the spectral example, if $\Gamma\phi_k=\tau_k\phi_k$ and $a=\sum_{k\geq1}a_k\phi_k$, then $a\in\operatorname{Ran}(\Gamma^{1/2})$ exactly when $\sum_{k\geq1}|a_k|^2/\tau_k<\infty$. In particular, if $\tau_k\asymp k^{-b}$, coefficients proportional to $k^{-t}$ with $1/2<t\leq(b+1)/2$ define a unit vector outside this range. Every subgradient at $B_0=sav^*$ then violates the source representation, although injectivity of $\Gamma$ ensures $\|\Gamma a\|_K>0$.
\end{proof}

\begin{proof}[Proof of Proposition~\ref{prop:sr_computation}]
Write $\vartheta=\vartheta_n$ and put $Q_0=\sqrt m R_0+cR_0^2$. On the event $\|N_n\|_{\mathrm{HS}}\leq\vartheta/4$, objective comparison with $B_0$, together with $F_c(B_0)\leq Q_0$ and $F_c(B)\geq\|B\|_{\mathrm{HS}}$, gives
\[
\vartheta\|\widetilde B_n\|_{\mathrm{HS}}
\leq\frac{\vartheta}{2}
\left(\|\widetilde B_n\|_{\mathrm{HS}}+R_0\right)
+\vartheta Q_0+\Delta_n.
\]
Consequently,
\[
\|\widetilde B_n\|_{\mathrm{HS}}
\leq2Q_0+R_0+\frac{2\Delta_n}{\vartheta}.
\]
By the conditional noise variance bound, $\mathbb E\|N_n\|_{\mathrm{HS}}^2\leq\sigma^2\operatorname{Tr}(\mathcal A)/n$, so the noise event has probability tending to one. Since $\Delta_n=O_p(a_n)$ and $a_n=o(\vartheta_n)$, we have $\Delta_n/\vartheta_n=o_p(1)$. Applying the same argument with $\Delta_n=0$ to the exact minimizer $\widehat B_n$, both estimators belong, with probability tending to one, to a fixed operator norm ball of radius $R>2Q_0+R_0+2$.

On this ball, Lemma~\ref{lem:rc_geometry} gives the strong convexity constant $k=2c/(1+6cR)>0$. Set $\xi=\vartheta k/2$ and $H=\widetilde B_n-\widehat B_n$. Let $\ell_n(B)=\|\widetilde Y-\mathcal D_nB\|_n^2$. The exact minimizer satisfies $\nabla\ell_n(\widehat B_n)+\vartheta\widehat G=0$ for some $\widehat G\in\partial F_c(\widehat B_n)$. The quadratic loss identity and the supporting inequality for $F_c$ therefore give
\[
\begin{aligned}
J_n(\widetilde B_n)-J_n(\widehat B_n)
&\geq
\langle\nabla\ell_n(\widehat B_n),H\rangle_{\mathrm{HS}}
+\langle H,\widehat{\mathcal A}_cH\rangle_{\mathrm{HS}}\\
&\quad+\vartheta\langle\widehat G,H\rangle_{\mathrm{HS}}
+\frac{\vartheta k}{2}\|H\|_{\mathrm{HS}}^2\\
&=
\langle H,\widehat{\mathcal A}_cH\rangle_{\mathrm{HS}}
+\xi\|H\|_{\mathrm{HS}}^2.
\end{aligned}
\]
The objective gap condition implies
\[
\langle H,\widehat{\mathcal A}_cH\rangle_{\mathrm{HS}}
+\xi\|H\|_{\mathrm{HS}}^2
\leq\Delta_n.
\]
On the event $\eta_\xi\leq1/2$, the covariance deviation bound yields
\[
\frac12\left\{
\|\mathcal A^{1/2}H\|_{\mathrm{HS}}^2
+\xi\|H\|_{\mathrm{HS}}^2
\right\}
\leq\Delta_n.
\]
Since $\xi$ is a fixed positive multiple of $\vartheta_n$, Lemma~\ref{lem:shared_stochastic_bounds} and the assumptions of Theorem~\ref{thm:sr_rates} show that this event has probability tending to one. Consequently,
\[
\|\mathcal A^{1/2}H\|_{\mathrm{HS}}^2=O_p(a_n),
\qquad
\|H\|_{\mathrm{HS}}^2=O_p(a_n/\vartheta_n).
\]

Writing $\widetilde e_n=H+(\widehat B_n-B_0)$ and applying the squared triangle inequality, together with Theorem~\ref{thm:sr_rates}, gives
\[
\|\mathcal A^{1/2}\widetilde e_n\|_{\mathrm{HS}}^2
=O_p(d_n+a_n),
\qquad
\|\widetilde e_n\|_{\mathrm{HS}}^2
=O_p\left(\frac{d_n+a_n}{\vartheta_n}\right).
\]
Spectral interpolation gives the asserted intermediate loss bound, and the operator link yields the ordinary squared $L^2$ coefficient bound.

Finally, $d_n=o(\vartheta_n)$ under the tuning conditions of Theorem~\ref{thm:sr_rates}, so the choice $a_n=d_n$ is admissible. If $n\vartheta_n^3\to\infty$, then $d_n=O(\vartheta_n^2)$ because $b>1$, establishing the stated sufficient tolerance. The bounds are uniform under the common assumptions and uniform objective gap control specified in the proposition.
\end{proof}

\begin{proof}[Proof of Theorem~\ref{thm:tv_bound}]
We first establish the effective dimension bounds. All projections below are Hilbert--Schmidt orthogonal. The compression $\mathcal A_0$ is positive, self-adjoint and trace class on the closed space $\mathscr T_0$, so $(\mathcal A_0+\xi I)^{-1}$ is bounded for every $\xi>0$.

Let $\mathcal A_\Gamma H=\Gamma H$ and denote its compression to $\mathscr T_0$ by $\mathcal A_{0,\Gamma}$. Rotating the right singular coordinates so that $Q=\operatorname{diag}(I_r,0)$ shows that $\mathcal A_{0,\Gamma}$ is unitarily equivalent to the direct sum of $r$ copies of $\Gamma$ and $m-r$ copies of $\Gamma_P$. This proves \eqref{eq:tv_reference_dimension}. By the min--max principle,
\[
\operatorname{Tr}\{\Gamma_P(\Gamma_P+\xi I)^{-1}\}
\leq\min\{r,N_\Gamma(\xi)\}.
\]
The covariance comparison \eqref{eq:tv_covariance_comparison} is preserved under compression. Since the map $T\mapsto T(T+\xi I)^{-1}$ is operator monotone on positive operators, taking traces gives
\[
D_I(\xi/a_-)\leq D_0(\xi)\leq D_I(\xi/a_+).
\]
Together with the preceding compression bound, this proves the first two inequalities in \eqref{eq:tv_dimension_bound}. The min--max principle also gives $D_0(\xi)\leq N(\xi)$, while the upper covariance comparison yields $N(\xi)\leq mN_\Gamma(\xi/a_+)$. On $\mathscr T_0^\perp$, the reference covariance is unitarily equivalent to $m-r$ copies of the compression of $\Gamma$ to $\operatorname{Ran}(I-P)$. Hence
\[
v_\perp\leq a_+(m-r)\operatorname{Tr}\{(I-P)\Gamma(I-P)\}.
\]
The inequality $v_\perp\leq\operatorname{Tr}(\mathcal A)$ follows from positivity. None of these arguments requires $\mathcal A\Pi_0=\Pi_0\mathcal A$.

For the centered noise operator $N_n$, define $S_\xi=(\mathcal A_0+\xi I)^{-1}\Pi_0N_n$, $E_\xi=N_n-(\mathcal A+\xi I)S_\xi$ and $t_\xi^2=\langle S_\xi,(\mathcal A+\xi I)S_\xi\rangle_{\mathrm{HS}}$. By construction, $S_\xi\in\mathscr T_0$ and $\Pi_0E_\xi=0$. The residual $E_\xi$ accounts for covariance coupling between tangent and normal directions.

We next establish a deterministic inequality. Put $H=\widetilde B-B_0$ and $H_\perp=(I-P)H(I-Q)$. Let $W$ be the polar factor of $H_\perp$, with $W=0$ when $H_\perp=0$. Then $PW=0$, $WQ=0$, $\|W\|_{\mathrm{op}}\leq1$, and $\langle W,H\rangle_{\mathrm{HS}}=\|H_\perp\|_*$. By Lemma~\ref{lem:rc_geometry}, $V_c+W\in\partial F_c(B_0)$. Since $B_0$ and $\widetilde B$ belong to the operator norm ball of radius $R$, the strong supporting inequality gives
\begin{equation}\label{eq:tv_support_proof}
F_c(\widetilde B)-F_c(B_0)
\geq\langle V_c,H\rangle_{\mathrm{HS}}
+\|H_\perp\|_*
+\frac{k}{2}\|H\|_{\mathrm{HS}}^2,
\end{equation}
where $k=2c/(1+6cR)$.

Objective comparison with $B_0$, expansion of the centered quadratic loss, and $\xi=\vartheta k/2$ yield
\[
\begin{aligned}
&\langle H,\widehat{\mathcal A}_cH\rangle_{\mathrm{HS}}
+\xi\|H\|_{\mathrm{HS}}^2
+\vartheta\|H_\perp\|_*\\
&\qquad\leq
2\langle N_n,H\rangle_{\mathrm{HS}}
-\vartheta\langle V_c,H\rangle_{\mathrm{HS}}
+\Delta.
\end{aligned}
\]
On $\eta_\xi\leq h<1$, the first two terms on the left are bounded below by $(1-h)\|H\|_\xi^2$. Moreover, the definition of $E_\xi$ and its orthogonality to $\mathscr T_0$ give
\[
\langle N_n,H\rangle_{\mathrm{HS}}
=\langle S_\xi,H\rangle_\xi
+\langle E_\xi,H_\perp\rangle_{\mathrm{HS}}.
\]
If $2\|E_\xi\|_{\mathrm{op}}\leq\vartheta$, the inequality $2|\langle E_\xi,H_\perp\rangle_{\mathrm{HS}}|\leq\vartheta\|H_\perp\|_*$ absorbs the normal noise term. Cauchy--Schwarz inequality then gives
\[
(1-h)\|H\|_\xi^2
\leq
\{2t_\xi+\vartheta\sqrt{b_c(\xi)}\}\|H\|_\xi+\Delta.
\]
Young's inequality and $(x+y)^2\leq2x^2+2y^2$ imply
\begin{equation}\label{eq:tv_deterministic}
\|H\|_\xi^2
\leq\frac{8t_\xi^2+2\vartheta^2b_c(\xi)}{(1-h)^2}
+\frac{2\Delta}{1-h}.
\end{equation}

It remains to control $t_\xi$ and $E_\xi$. Let $Z_i$ denote the integrated feature operator and $\overline Z=n^{-1}\sum_iZ_i$. Conditional on the predictors, the errors are centered, uncorrelated across observations, and have variances bounded by $\sigma^2$. Therefore, for every deterministic bounded linear map $L$ from the coefficient Hilbert space into a Hilbert space,
\[
\begin{aligned}
\mathbb E\|LN_n\|^2
&\leq\frac{\sigma^2}{n^2}
\sum_{i=1}^n\mathbb E\|L(Z_i-\overline Z)\|^2\\
&=\frac{\sigma^2(n-1)}{n^2}
\operatorname{Tr}(L\mathcal A L^*)\\
&\leq\frac{\sigma^2}{n}
\operatorname{Tr}(L\mathcal A L^*).
\end{aligned}
\]
Since $S_\xi\in\mathscr T_0$, orthogonal compression gives
\[
t_\xi^2
=\|(\mathcal A_0+\xi I)^{-1/2}\Pi_0N_n\|_{\mathrm{HS}}^2.
\]
Taking $L=(\mathcal A_0+\xi I)^{-1/2}\Pi_0$ in the preceding moment inequality yields
\[
\mathbb E t_\xi^2\leq\frac{\sigma^2D_0(\xi)}{n}.
\]

To control the residual, decompose the coefficient Hilbert space as $\mathscr T_0\oplus\mathscr T_0^\perp$ and write $\mathcal A=(\mathcal A_{ab})_{a,b=1}^2$, where $\mathcal A_{11}=\mathcal A_0$. Put $M=\mathcal A_{11}+\xi I$ and write $N_n=(N_1,N_2)$. Then
\[
E_\xi=(0,N_2-\mathcal A_{21}M^{-1}N_1).
\]
The covariance transform of this residual is
\[
\begin{aligned}
K_\xi
&=\mathcal A_{22}
-2\mathcal A_{21}M^{-1}\mathcal A_{12}\\
&\quad+\mathcal A_{21}M^{-1}\mathcal A_{11}M^{-1}\mathcal A_{12}\\
&=\mathcal A_{22}
-\mathcal A_{21}M^{-1}\mathcal A_{12}
-\xi\mathcal A_{21}M^{-2}\mathcal A_{12}.
\end{aligned}
\]
Both subtracted operators in the final expression are positive semidefinite, so $0\preceq K_\xi\preceq\mathcal A_{22}$. Applying the noise moment bound to the residual transformation gives
\[
\mathbb E\|E_\xi\|_{\mathrm{HS}}^2
\leq\frac{\sigma^2}{n}\operatorname{Tr}(K_\xi)
\leq\frac{\sigma^2v_\perp}{n}.
\]
This calculation remains valid when tangent and normal directions are correlated. At $r=0$, we have $S_\xi=0$ and $E_\xi=N_n$, while at $r=m$ the residual vanishes.

Markov's inequality now implies, with joint probability at least $1-2\delta$,
\[
t_\xi^2\leq\frac{\sigma^2D_0(\xi)}{n\delta},
\qquad
\|E_\xi\|_{\mathrm{op}}^2
\leq\frac{\sigma^2v_\perp}{n\delta}.
\]
The assumed threshold condition ensures $2\|E_\xi\|_{\mathrm{op}}\leq\vartheta$ on this event.

Finally, Lemma~\ref{lem:shared_stochastic_bounds} gives $\eta_\xi\leq h_{n,\delta}(\xi)$ with probability at least $1-2\delta$. Intersecting these events with $\{\|\widetilde B\|_{\mathrm{op}}\leq R\}$ and applying \eqref{eq:tv_deterministic} proves \eqref{eq:tv_probability}, with probability at least $1-4\delta-\mathbb P(\|\widetilde B\|_{\mathrm{op}}>R)$.
\end{proof}

\begin{proof}[Proof of Corollary~\ref{cor:tv_rates}]
We first establish the source bound. By the subgradient formula, $G_0Q=V_c$, even when $G_0$ has a nonzero inactive component. For every coefficient operator $H$, the source condition and covariance comparison give
\[
\begin{aligned}
|\langle V_c,H\rangle_{\mathrm{HS}}|
&=|\langle G_0,HQ\rangle_{\mathrm{HS}}|\\
&\leq S_0\|\mathcal A^{1/2}(HQ)\|_{\mathrm{HS}}\\
&\leq S_0\sqrt{\frac{a_+}{a_-}}
\|\mathcal A^{1/2}H\|_{\mathrm{HS}}.
\end{aligned}
\]
The last inequality follows from $\mathcal A_\Gamma H=\Gamma H$ and the contraction property of right multiplication by $Q$. Taking $H=(\mathcal A+\xi I)^{-1/2}D$ for arbitrary $\|D\|_{\mathrm{HS}}=1$, and using $\|\mathcal A^{1/2}(\mathcal A+\xi I)^{-1/2}\|_{\mathrm{op}}\leq1$, proves \eqref{eq:tv_separable_source}. Thus no separate source condition on $V_c$ is needed.

The eigenvalue assumption implies $N_\Gamma(\xi)\leq C\xi^{-1/b}$, and the covariance comparison yields $N(\xi)\leq C\xi^{-1/b}$, where $C$ denotes a finite constant independent of $n$ and the true singular subspaces. Since $b>1$, the assumptions $\vartheta_n\to0$ and $n\vartheta_n^2\to\infty$ imply
\[
\sqrt n\,\vartheta_n^{1/b}\to\infty,
\qquad
n\vartheta_n^{1+1/b}\to\infty.
\]
Consequently, $h_{n,\delta}(\xi_n)\to0$ for each fixed $\delta>0$. The effective-dimension bound \eqref{eq:tv_dimension_bound} also gives
\[
d_{n,r}\leq\vartheta_n^2+
\frac{C_b r\vartheta_n^{-1/b}+r(m-r)}{n},
\]
proving \eqref{eq:tv_rate_dimension} and $d_{n,r}/\vartheta_n\to0$. Hence $\Delta_n/\vartheta_n=o_p(1)$.

Moreover, the covariance comparison and spectral envelope imply
\[
v_\perp\leq\operatorname{Tr}(\mathcal A)
\leq a_+md_\Gamma\sum_{j\geq1}j^{-b}<\infty.
\]
Thus $\sqrt n\,\vartheta_n\to\infty$ ensures that the sufficient threshold condition in Theorem~\ref{thm:tv_bound} holds eventually, uniformly over the unknown tangent spaces.

It remains to verify localization. The penalty bounds give $F_c(B)\geq\|B\|_*\geq\|B\|_{\mathrm{HS}}$ and $F_c(B_0)\leq Q_0$, where $Q_0=\sqrt m R_0+cR_0^2$. Objective comparison with $B_0$ yields
\[
F_c(\widetilde B_n)
\leq Q_0+
\frac{2\|N_n\|_{\mathrm{HS}}}{\vartheta_n}
(\|\widetilde B_n\|_{\mathrm{HS}}+R_0)
+\frac{\Delta_n}{\vartheta_n}.
\]
The noise moment bound gives $\|N_n\|_{\mathrm{HS}}=O_p(n^{-1/2})$, so $2\|N_n\|_{\mathrm{HS}}/\vartheta_n=o_p(1)$. Since $\Delta_n/\vartheta_n=o_p(1)$, with probability tending to one both quantities are at most $1/2$ and $1$, respectively. On this event,
\[
\|\widetilde B_n\|_{\mathrm{op}}
\leq\|\widetilde B_n\|_{\mathrm{HS}}
\leq2Q_0+R_0+2<R.
\]
Therefore $\mathbb P(\|\widetilde B_n\|_{\mathrm{op}}>R)\to0$, without requiring rank recovery.

Applying Theorem~\ref{thm:tv_bound} with any fixed sufficiently small $\delta>0$, together with \eqref{eq:tv_separable_source} and $\Delta_n=O_p(d_{n,r})$, gives
\[
\|\widetilde B_n-B_0\|_{\xi_n}^2=O_p(d_{n,r}).
\]
Because $\xi_n$ is a fixed positive multiple of $\vartheta_n$, the prediction and Hilbert--Schmidt bounds in \eqref{eq:tv_rates} follow. For $0<q<1$, spectral interpolation gives
\[
|H|_q^2\leq
\|\mathcal A^{1/2}H\|_{\mathrm{HS}}^{2q}
\|H\|_{\mathrm{HS}}^{2(1-q)},
\]
which proves the intermediate rates. The endpoint cases follow directly, and the operator link $\mathcal T\preceq L_q\mathcal A^q$ gives the corresponding ordinary coefficient-loss bound. Finally, $\vartheta_n=n^{-b/(2b+1)}$ yields the asserted polynomial rates, since $\vartheta_n^2$ and $n^{-1}\vartheta_n^{-1/b}$ have the same order and $m$ is fixed.
\end{proof}

The Gaussian construction in \eqref{eq:sp_design} gives a concrete example of the spectral conditions used below. Since $b>2$ and the basis functions are uniformly bounded and continuous, the kernel series converges uniformly and defines a continuous positive semidefinite kernel. The Gaussian predictor series converge in mean square in $L^2(T)$, and their covariance eigenvalues are $j^{-b/2}$. Writing $\phi_j=j^{-b/4}\psi_j$, the integrated features satisfy
\[
z_{ip}=\sum_{j\geq1}j^{-b/2}\xi_{ijp}\phi_j.
\]
Consequently, \eqref{eq:sp_covariance} holds with $\Gamma\phi_j=j^{-b}\phi_j$, and $\operatorname{Tr}(\mathcal A)=m\sum_{j\geq1}j^{-b}<\infty$. Each eigenvalue $j^{-b}$ occurs with multiplicity $m$, so the ordered eigenvalues of $\mathcal A$ have two-sided polynomial decay of exponent $b$. Gaussianity gives the projection fourth moment condition with $M_4=3$, while the independent Gaussian errors satisfy Assumption~\ref{ass:noise}. Moreover, the inclusion operator satisfies $\mathcal T\phi_j=j^{-b/2}\phi_j$ in each coordinate, and hence $\mathcal T=\mathcal A^{1/2}$. The rank-one alternatives $B_{0,n}=R\phi_{j_n}v^*$ considered below, with $\|v\|=1$, belong to the radius-$R$ RKHS sphere.

\begin{proof}[Proof of Theorem~\ref{thm:source_minimax}]
We use a hypercube testing argument as in \citet{T2009}, with the additional requirement that all alternatives belong to the same fixed source class. Fix a unit vector $v\in\mathbb R^m$ and write $p'=p'_{1,c}$. By the continuity of $p'$ and the strict inequality \eqref{eq:source_slack}, there exists a fixed $h>0$ such that $p'(\sqrt{a^2+h})^2 \left\{\frac1{\tau_1}+\frac{2^b h}{d_-a^2}\right\} \leq S_0^2$ and $a^2+h\leq R_0^2$. For an integer $k\geq1$, set $\delta_k^2=hk^{-(b+1)}$. For each $\omega\in\{-1,1\}^k$, define $f_\omega=a\phi_1+\delta_k\sum_{j=1}^k\omega_j\phi_{k+j}$ and $B_\omega=f_\omega v^*$. These operators have rank one and a common singular value $s_k=\|f_\omega\|_K=(a^2+k\delta_k^2)^{1/2}\leq R_0$. Their canonical active subgradients and source witnesses are $G_\omega=\frac{p'(s_k)}{s_k}f_\omega v^*$ and $W_\omega=\frac{p'(s_k)}{s_k}\Gamma^{-1/2}f_\omega v^*$. The subgradient formula gives $G_\omega\in\partial F_c(B_\omega)$, and the finite spectral expansion ensures that $G_\omega=\mathcal A^{1/2}W_\omega$. Moreover,
\[
\begin{aligned}
\|W_\omega\|_{\mathrm{HS}}^2
&=\frac{p'(s_k)^2}{s_k^2}
\left\{\frac{a^2}{\tau_1}
+\delta_k^2\sum_{j=1}^k\tau_{k+j}^{-1}\right\}\\
&\leq p'(\sqrt{a^2+h})^2
\left\{\frac1{\tau_1}
+\frac{2^b h}{d_-a^2}\right\}
\leq S_0^2.
\end{aligned}
\]
Here we used $s_k\geq a$, the monotonicity of $p'$, and $\tau_{k+j}\geq d_-(2k)^{-b}$. Thus every $B_\omega$ belongs to $\mathfrak S_1$, with source and radius bounds independent of $k$ and $n$.

Let $P_\omega^{(n)}$ denote the joint distribution of the observations under $B_\omega$. If $\omega$ and $\omega'$ differ only in coordinate $j$, then $B_\omega-B_{\omega'}=2\delta_k\omega_j\phi_{k+j}v^*$. Since the predictor distribution is common to all alternatives and the errors are independent Gaussian variables,
\[
\begin{aligned}
\operatorname{KL}(P_\omega^{(n)},P_{\omega'}^{(n)})
&=\frac{n}{2\sigma_0^2}
\|\mathcal A^{1/2}(B_\omega-B_{\omega'})\|_{\mathrm{HS}}^2\\
&=\frac{2n\delta_k^2\tau_{k+j}}{\sigma_0^2}\\
&\leq\frac{2hd_+}{\sigma_0^2}nk^{-(2b+1)}.
\end{aligned}
\]
Choose $k=\lceil Ln^{1/(2b+1)}\rceil$, where $L\geq1$ is fixed and satisfies $L^{2b+1}\geq16hd_+/\sigma_0^2$. Each adjacent divergence is then at most $1/8$, so Pinsker's inequality bounds the corresponding total variation distance by $1/4$.

For any measurable coefficient estimator $\widetilde B_n$, define $\widehat\omega_j=1$ if $\langle\widetilde B_nv,\phi_{k+j}\rangle_K\geq0$ and $\widehat\omega_j=-1$ otherwise. Let $H_\omega=\sum_{j=1}^k\mathbf1\{\widehat\omega_j\neq\omega_j\}$ denote the resulting Hamming error. Pairing adjacent vertices and using the total variation bound gives
\[
2^{-k}\sum_{\omega\in\{-1,1\}^k}
\mathbb E_\omega H_\omega\geq\frac{3k}{8}.
\]
Since $0\leq H_\omega\leq k$, we also have
\[
2^{-k}\sum_{\omega\in\{-1,1\}^k}
P_\omega^{(n)}(H_\omega>k/8)\geq\frac14.
\]

Because $\mathcal A$ acts columnwise, the weighted Bessel inequality and the sign decisions yield
\[
\begin{aligned}
|\widetilde B_n-B_\omega|_q^2
&\geq\sum_{j=1}^k\tau_{k+j}^q
|\langle(\widetilde B_n-B_\omega)v,\phi_{k+j}\rangle_K|^2\\
&\geq\delta_k^2d_-^q(2k)^{-bq}H_\omega.
\end{aligned}
\]
Indeed, each incorrectly decoded sign contributes at least $\delta_k^2$ to the corresponding squared coefficient error. On $H_\omega>k/8$, it follows that
\[
|\widetilde B_n-B_\omega|_q^2
>\frac{hd_-^q}{8\,2^{bq}}k^{-b(1+q)}.
\]
For sufficiently large $n$, the choice of $k$ ensures $k\leq2Ln^{1/(2b+1)}$. Hence the preceding loss exceeds $C_qn^{-b(1+q)/(2b+1)}$, where
\[
C_q=\frac{hd_-^q}{8\,2^{bq}(2L)^{b(1+q)}}>0.
\]
The supremum over $\mathfrak S_1$ dominates the average over the hypercube vertices. Combining this observation with the Hamming probability bound proves \eqref{eq:source_minimax} for every measurable estimator and therefore for their infimum.
\end{proof}

\begin{proof}[Proof of Proposition~\ref{prop:tp_zero}]
Write $\mathcal P=\mathcal P_{\vartheta_n,\kappa_n}$.
The reduced singular value decomposition at zero has no active directions, so Lemma~\ref{lem:rc_geometry} gives $\partial\mathcal P(0)=\{G:\|G\|_{\mathrm{op}}\leq\vartheta_n\}$, as in the nuclear norm subgradient formula \citep{Bach2008}.
The gradient of the centered squared loss at zero is $-2Q_n$.
Thus zero minimizes the objective precisely when $2Q_n\in\partial\mathcal P(0)$, which is the inequality in \eqref{eq:tp_zero}.
Uniqueness at the boundary follows from \eqref{eq:tp_scalar}, which gives $p'_{\vartheta_n,\kappa_n}(0+)=\vartheta_n$ and $p''_{\vartheta_n,\kappa_n}(s)>0$ for $s>0$.
Hence $\mathcal P(B)>\vartheta_n\|B\|_*$ for $B\ne0$.
The difference between the objective at $B$ and at zero is at least $\mathcal P(B)-2\langle Q_n,B\rangle_{\mathrm{HS}}$ because the empirical quadratic term is nonnegative.
By duality of the nuclear and operator norms this difference is strictly positive whenever $2\|Q_n\|_{\mathrm{op}}\leq\vartheta_n$ and $B\ne0$.

Under $B_0=0$, centering gives $Q_n=n^{-1}\sum_{i=1}^n\varepsilon_i\widetilde Z_i$.
Independence of the observations gives conditional independence of the errors given the predictors.
By Assumption~\ref{ass:noise}, their conditional means are zero and their conditional variances are at most $\sigma^2$.
The cross terms in the squared norm therefore have conditional expectation zero, giving
\[
\mathbb E_0\bigl(\|Q_n\|_{\mathrm{HS}}^2\mid\mathbf X_1,\ldots,\mathbf X_n\bigr)
\leq\frac{\sigma^2}{n^2}\sum_{i=1}^n\|\widetilde Z_i\|_{\mathrm{HS}}^2.
\]
Writing $\mu_Z=\mathbb E Z_i$, centering subtracts $n\|\overline Z-\mu_Z\|_{\mathrm{HS}}^2$ from $\sum_i\|Z_i-\mu_Z\|_{\mathrm{HS}}^2$.
Taking expectations gives $\mathbb E\sum_i\|\widetilde Z_i\|_{\mathrm{HS}}^2=(n-1)\operatorname{Tr}(\mathcal A)$.
Since $\|Q_n\|_{\mathrm{op}}\leq\|Q_n\|_{\mathrm{HS}}$, \eqref{eq:tp_zero} and Markov's inequality give \eqref{eq:tp_null_probability}.
The bound tends to zero when $\sqrt n\,\vartheta_n\to\infty$.
\end{proof}

\begin{proof}[Proof of Theorem~\ref{thm:sp_alternatives}]
We first verify the covariance structure of the fixed design.
Since $b>2$ and the basis functions are uniformly bounded and continuous, the kernel series converges absolutely and uniformly to a continuous positive semidefinite kernel.
Its RKHS has orthonormal basis $\phi_j=j^{-b/4}\psi_j$ by Proposition~\ref{prop:rkhs_spectral_geometry}, and $\mathbb E\|X_{ip}\|_2^2=\sum_{j\geq1}j^{-b/2}<\infty$ gives mean square convergence of \eqref{eq:sp_design} in $L^2(T)$.
The $j$th RKHS coordinate of the integrated feature $\iota_K^*X_{ip}$ is $\langle X_{ip},\phi_j\rangle_2=j^{-b/2}\xi_{ijp}$.
Independence gives \eqref{eq:sp_covariance}, with eigenvalues $\tau_j=j^{-b}$ repeated $m$ times and trace $T_A=m\sum_{j\geq1}j^{-b}$.
On each column $\iota_K^*\iota_K\phi_j=j^{-b/2}\phi_j$, giving $\mathcal T=\mathcal A^{1/2}$.
Gaussianity gives the projection fourth moment bound with $M_4=3$.

Inequality~\eqref{eq:tp_null_probability} proves sufficiency of $\sqrt n\,\vartheta_n\to\infty$ at zero.
For necessity take $H=\phi_1v^*$ with $\|v\|=1$ and put $z_{i,H}=\langle Z_i,H\rangle_{\mathrm{HS}}$.
Then $z_{i,H}$ is standard normal and independent of $\varepsilon_i$.
Under $B_0=0$ we have $\langle Q_n,H\rangle_{\mathrm{HS}}=n^{-1}\sum_i\varepsilon_i z_{i,H}-\overline\varepsilon\,\overline z_H$, where the last product is $O_p(n^{-1})$.
The central limit theorem yields $\sqrt n\langle Q_n,H\rangle_{\mathrm{HS}}\xrightarrow{d}G$ for $G\sim N(0,\sigma^2)$.
Since $\|H\|_*=1$, selection of zero requires $2|\sqrt n\langle Q_n,H\rangle_{\mathrm{HS}}|\leq\sqrt n\,\vartheta_n$.
Along any subsequence with $\sqrt n\,\vartheta_n\to a<\infty$, its probability has limit superior at most $\mathbb P(2|G|\leq a)<1$.
This proves necessity.

For a coefficient $B_0$ let $c=\mathbb E(YZ)=\mathcal A B_0$ and $v_Y=\mathbb E Y^2=\sigma^2+\|\mathcal A^{1/2}B_0\|_{\mathrm{HS}}^2$.
The pair $(Y,Z)$ is centered and jointly Gaussian.
An orthogonal change of coordinates in the sample index diagonalizes the sample centering projection, whose rank is $n-1$.
The transformed pairs are independent Gaussian copies with the original covariance, so $Q_n$ has the same law as $n^{-1}\sum_{i=1}^{n-1}Y_i Z_i$ with independent copies in the sum.
For every coefficient Hilbert space coordinate $z_k$ of $Z$, the Gaussian fourth moment identity gives $\mathbb E(Y^2z_k^2)=v_Y\mathbb E z_k^2+2\{\mathbb E(Yz_k)\}^2$.
Summing over an orthonormal basis and subtracting $\|c\|_{\mathrm{HS}}^2$ gives the variance of $YZ$.
In particular, $\mathbb E Q_n=(n-1)c/n$ and
\begin{equation}\label{eq:sp_score_moments}
\mathbb E\|Q_n-\mathbb E Q_n\|_{\mathrm{HS}}^2
=\frac{n-1}{n^2}\bigl(v_Y T_A+\|c\|_{\mathrm{HS}}^2\bigr).
\end{equation}

At $B_{0,n}=R\phi_{j_n}v^*$, we have $c=\tau_{j_n}B_{0,n}$ and $v_Y=\sigma^2+R^2\tau_{j_n}$.
Since $\tau_{j_n}\leq1$, the right side of \eqref{eq:sp_score_moments} is at most $C_R/n$, where $C_R=(\sigma^2+R^2)T_A+R^2$.
To cover every positive threshold, set $t_n=\max\{1,(4R/\vartheta_n)^{1/b}\}$.
The definition of $j_n$ gives $t_n\leq j_n\leq2t_n$, and hence
\begin{equation}\label{eq:sp_eigen_interval}
2^{-b}\min\{1,\vartheta_n/(4R)\}\leq\tau_{j_n}\leq\min\{1,\vartheta_n/(4R)\}.
\end{equation}
In particular, $\|\mathbb E Q_n\|_{\mathrm{op}}\leq R\tau_{j_n}\leq\vartheta_n/4$.
On $\{\|Q_n-\mathbb E Q_n\|_{\mathrm{HS}}\leq\vartheta_n/4\}$, criterion~\eqref{eq:tp_zero} selects zero.
Markov's inequality therefore gives $\mathbb P_{B_{0,n}}(\widehat B_n\ne0)\leq16C_R/(n\vartheta_n^2)$, proving \eqref{eq:sp_zero_probability}.

On selection of zero, the squared prediction loss is $\|\mathcal A^{1/2}B_{0,n}\|_{\mathrm{HS}}^2=R^2\tau_{j_n}$.
The squared $L^2$ loss is $R^2\|\phi_{j_n}\|_2^2=R^2\sqrt{\tau_{j_n}}$.
When $\vartheta_n\to0$, \eqref{eq:sp_eigen_interval} gives the orders in \eqref{eq:sp_loss_lower}, with respective lower bounds $R\vartheta_n/2^{b+2}$ and $R^{3/2}\sqrt{\vartheta_n}/2^{b/2+1}$ for all sufficiently large $n$.

Finally suppose only that the deterministic tuning selects zero consistently under the null.
We have proved $\sqrt n\,\vartheta_n\to\infty$, so $\vartheta_n/\eta_n=(\sqrt n\,\vartheta_n)n^{b/(b+1)-1/2}\to\infty$.
As $\eta_n\to0$, inequality~\eqref{eq:sp_eigen_interval} gives $\tau_{j_n}/\eta_n\to\infty$ even for thresholds that do not tend to zero.
The same alternatives belong to $\mathcal B_1(R)$ for every $n$ and are selected as zero with probability tending to one.
For each fixed $M>0$ the probability under $B_{0,n}$ that the squared prediction loss exceeds $M\eta_n$ tends to one, as does the probability that the squared $L^2$ loss exceeds $M\eta_n^{1/2}$.
Taking suprema over $\mathcal B_1(R)$ proves both uniform incompatibility statements.
\end{proof}

\begin{proof}[Proof of Lemma~\ref{lem:cs_subgradient}]
In a reduced singular value decomposition $B=U\operatorname{diag}(s_j)V^*$ the columns of $V$ span $(\ker B)^\perp$.
By \eqref{eq:rc_subgradient}, $G=U\operatorname{diag}\{p'_{\vartheta,\kappa}(s_j)\}V^*+\vartheta W$ with $\|W\|_{\mathrm{op}}\leq1$.
For $v\in\ker B$ we have $V^*v=0$, hence $Gv=\vartheta Wv$ and \eqref{eq:cs_subgradient} follows.
When $B=0$ the first term is empty and the same bound holds on all of $\mathbb R^m$.
\end{proof}

\begin{proof}[Proof of Proposition~\ref{prop:cs_population}]
The population objective is weakly lower semicontinuous, and \eqref{eq:tp_bounds} bounds it below by $\vartheta\|B\|_{\mathrm{HS}}$.
A minimizing sequence therefore has a weakly convergent subsequence in the coefficient Hilbert space, and its limit attains the minimum.
Injectivity of $\Gamma$ makes the squared prediction loss strictly convex, so the minimizer is unique.

Let $Q$ be the orthogonal projection onto $\operatorname{Ran}(B_0^*)$.
Since $B_0=B_0Q$, splitting the squared prediction loss along the orthogonal right subspaces gives
\[
\|\Gamma^{1/2}(B-B_0)\|_{\mathrm{HS}}^2
=\|\Gamma^{1/2}(BQ-B_0)\|_{\mathrm{HS}}^2+\|\Gamma^{1/2}B(I-Q)\|_{\mathrm{HS}}^2.
\]
Projection from $B$ to $BQ$ cannot increase its singular values and hence cannot increase the penalty.
The last loss term is positive whenever $B(I-Q)\ne0$, by injectivity.
It follows that $B_*=B_*Q$ and $\operatorname{rank}(B_*)\leq r$.

If $r\geq1$ and $\operatorname{rank}(B_*)<r$, the restriction of $B_*$ to the $r$ dimensional space $\operatorname{Ran}Q$ has a unit null vector $v$.
Since $\ker(\Gamma B_0)=\ker B_0$, the smallest singular value of $\Gamma B_0$ on $\operatorname{Ran}Q$ is $d_\Gamma(B_0)$.
Population optimality gives $G_*=2\Gamma(B_0-B_*)\in\partial\mathcal P_{\vartheta,\kappa}(B_*)$.
Applying Lemma~\ref{lem:cs_subgradient} to $v$ yields $2d_\Gamma(B_0)\leq 2\|\Gamma B_0v\|_K=\|G_*v\|_K\leq\vartheta$.
Under \eqref{eq:cs_population_condition} this is impossible, proving equality of the ranks.
\end{proof}

\begin{proof}[Proof of Theorem~\ref{thm:cs_underestimation}]
Write $e=\widehat B_n-B_0$, $\vartheta=\vartheta_n$, $\kappa=\kappa_n$, and $\mathcal P=\mathcal P_{\vartheta,\kappa}$.
Comparison of the centered empirical objective at $\widehat B_n$ and $B_0$ gives
\begin{equation}\label{eq:s6_basic_comparison}
\langle \widehat{\mathcal A}_c e,e\rangle_{\mathrm{HS}}+\mathcal P(\widehat B_n)
\leq 2\langle N_n,e\rangle_{\mathrm{HS}}+\mathcal P(B_0).
\end{equation}
By \eqref{eq:tp_bounds}, $\mathcal P(B_0)\leq\vartheta\sqrt mR_0+\kappa R_0^2\leq\vartheta Q_0$ and $\mathcal P(\widehat B_n)\geq\vartheta\|\widehat B_n\|_{\mathrm{HS}}$.
On the event $\{\|N_n\|_{\mathrm{HS}}\leq\vartheta/4\}$, dropping the nonnegative quadratic on the left gives $\|\widehat B_n\|_{\mathrm{HS}}\leq(\|\widehat B_n\|_{\mathrm{HS}}+R_0)/2+Q_0$.
Consequently $\|\widehat B_n\|_{\mathrm{HS}}\leq2Q_0+R_0$ and $\|e\|_{\mathrm{HS}}\leq M$ on this event.

If $\operatorname{rank}(\widehat B_n)<r$, there is a unit vector $v\in\operatorname{Ran}(B_0^*)\cap\ker\widehat B_n$.
The empirical optimality equation is $2\widehat{\mathcal A}_ce-2N_n+G_n=0$ for a subgradient $G_n\in\partial\mathcal P(\widehat B_n)$.
By \eqref{eq:cs_covariance}, $(\mathcal A e)v=-\Gamma B_0v$.
Applying the optimality equation and Lemma~\ref{lem:cs_subgradient} in the direction $v$ gives
\[
d_\Gamma(B_0)\leq\|\Gamma B_0v\|_K
\leq\vartheta/2+\|N_n\|_{\mathrm{HS}}
+\|\widehat{\mathcal A}_c-\mathcal A\|_{\mathrm{op}}\|e\|_{\mathrm{HS}}.
\]
The norm bounds hold for every unit vector on each sample, including the missing direction chosen from that sample.
Thus, on the radius event just proved, underestimation implies $\|N_n\|_{\mathrm{HS}}+M\|\widehat{\mathcal A}_c-\mathcal A\|_{\mathrm{op}}\geq a_n$.

For the probability bounds put $z_i=Z_i-\mathbb EZ_i$, $\overline z=n^{-1}\sum_i z_i$, and $S_n=n^{-1}\sum_i z_i\otimes z_i$.
The centered covariance satisfies $\widehat{\mathcal A}_c=S_n-\overline z\otimes\overline z$.
For any two coordinates $z_{ij},z_{ik}$ of $z_i$ in an orthonormal basis, the Cauchy--Schwarz inequality and Assumption~\ref{ass:fourth} give $\mathbb E(z_{ij}^2z_{ik}^2)\leq M_4\mathbb E(z_{ij}^2)\mathbb E(z_{ik}^2)$.
Summing gives $\mathbb E\|z_i\|_{\mathrm{HS}}^4\leq M_4T_A^2$.
Independence gives $\mathbb E\|\overline z\|_{\mathrm{HS}}^2=T_A/n$ and
\[
\mathbb E\|S_n-\mathcal A\|_{\mathrm{HS}}^2
=n^{-1}\mathbb E\|z_i\otimes z_i-\mathcal A\|_{\mathrm{HS}}^2
\leq n^{-1}M_4T_A^2,
\]
where the Hilbert--Schmidt norm in this display is the norm of an operator on the coefficient Hilbert space.
The conditional variance calculation used for \eqref{eq:tp_null_probability}, applied to $N_n=n^{-1}\sum_i\varepsilon_i\widetilde Z_i$ at any $B_0$, gives $\mathbb E\|N_n\|_{\mathrm{HS}}^2\leq\sigma^2(n-1)T_A/n^2$.

For $d,x>0$, the event $\{\|N_n\|_{\mathrm{HS}}+d\|\widehat{\mathcal A}_c-\mathcal A\|_{\mathrm{op}}\geq x\}$ requires at least one of $\|N_n\|_{\mathrm{HS}}\geq x/2$, $\|S_n-\mathcal A\|_{\mathrm{op}}\geq x/(4d)$, or $\|\overline z\|_{\mathrm{HS}}^2\geq x/(4d)$.
The three moment bounds and Markov's inequality give
\begin{equation}\label{eq:s6_tail}
\mathbb P\bigl\{\|N_n\|_{\mathrm{HS}}+d\|\widehat{\mathcal A}_c-\mathcal A\|_{\mathrm{op}}\geq x\bigr\}
\leq\frac{4\sigma^2T_A+16d^2M_4T_A^2}{nx^2}+\frac{4dT_A}{nx}.
\end{equation}
The radius event fails with probability at most $16\sigma^2T_A/(n\vartheta^2)$.
Adding this bound to \eqref{eq:s6_tail} with $d=M$ and $x=a_n$ proves \eqref{eq:cs_probability}.
Under \eqref{eq:cs_margin}, $a_n\geq\epsilon\vartheta_n$, and eventually $\vartheta_n\leq1$.
Each term in \eqref{eq:cs_probability} is then $O((n\vartheta_n^2)^{-1})$ with constants uniform over the stated class.
\end{proof}

\begin{proof}[Proof of Proposition~\ref{prop:rc_perturbation}]
Let $\Delta=\widehat B_n-B_*$ and $u=\|E_*\|_{\mathrm{HS}}$.
Subtracting the population and empirical optimality equations gives $2\widehat{\mathcal A}_c\Delta+G_n-G_*=2E_*$.
Taking the inner product with $\Delta$ and applying the strong monotonicity bound \eqref{eq:rc_monotonicity} on the specified ball yields
\[
2\langle\widehat{\mathcal A}_c\Delta,\Delta\rangle_{\mathrm{HS}}
\leq2u\|\Delta\|_{\mathrm{HS}}-k_R\|\Delta\|_{\mathrm{HS}}^2
\leq u^2/k_R.
\]
The spectral inequality $\widehat{\mathcal A}_c^2\preceq\|\widehat{\mathcal A}_c\|_{\mathrm{op}}\widehat{\mathcal A}_c$ gives $\|\widehat{\mathcal A}_c\Delta\|_{\mathrm{HS}}^2\leq\|\widehat{\mathcal A}_c\|_{\mathrm{op}}u^2/(2k_R)$.
Substituting this bound into $G_n-G_*=2E_*-2\widehat{\mathcal A}_c\Delta$ and using $\|G_n-G_*\|_{\mathrm{op}}\leq\|G_n-G_*\|_{\mathrm{HS}}$ proves \eqref{eq:rc_gradient_distance}.

With $Q$ the projection onto $\operatorname{Ran}(B_0^*)$, Proposition~\ref{prop:cs_population} and its proof give $B_*=B_*Q$.
Hence $G_*=2\Gamma(B_0-B_*)=G_*Q$ has rank at most $r$.
If $r<m$, the singular value inequality gives $s_{r+1}(G_n)\leq\|G_n-G_*\|_{\mathrm{op}}$.
If $\operatorname{rank}(\widehat B_n)>r$, Lemma~\ref{lem:rc_geometry} gives $s_{r+1}(G_n)\geq\vartheta$.
A bound strictly below $\vartheta$ in \eqref{eq:rc_gradient_distance} therefore excludes overestimation.
For $r=m$ the rank bound follows directly from the dimension of the domain.
\end{proof}

\begin{proof}[Proof of Theorem~\ref{thm:rc_consistency}]
Use the constants $T,Q_0,D,R,H,k_n,x_n$ of the theorem.
Comparing the population objective at $B_*$ and $B_0$ and using \eqref{eq:tp_bounds} gives $\vartheta_n\|B_*\|_{\mathrm{HS}}\leq\mathcal P_{\vartheta_n,\kappa_n}(B_0)\leq\vartheta_nQ_0$.
In particular, $\|B_*-B_0\|_{\mathrm{HS}}\leq D$.
The sample comparison \eqref{eq:s6_basic_comparison} gives $\|\widehat B_n\|_{\mathrm{HS}}\leq R$ on $\{\|N_n\|_{\mathrm{HS}}\leq\vartheta_n/4\}$.
The complementary probability is at most $16\sigma^2T/(n\vartheta_n^2)$.

From $\widehat{\mathcal A}_c=S_n-\overline z\otimes\overline z$ and the moment bounds in the proof of Theorem~\ref{thm:cs_underestimation}, we obtain
\[
\begin{aligned}
\mathbb P\{\|\widehat{\mathcal A}_c-\mathcal A\|_{\mathrm{op}}>1\}
&\leq\mathbb P\{\|S_n-\mathcal A\|_{\mathrm{op}}>1/2\}
+\mathbb P\{\|\overline z\|_{\mathrm{HS}}^2>1/2\}\\
&\leq(4M_4T^2+2T)/n.
\end{aligned}
\]
On the complementary event, $\|\widehat{\mathcal A}_c\|_{\mathrm{op}}\leq H$.
Also $\|E_*\|_{\mathrm{HS}}\leq\|N_n\|_{\mathrm{HS}}+D\|\widehat{\mathcal A}_c-\mathcal A\|_{\mathrm{op}}$.
On the intersection of the radius and covariance events with $\{\|E_*\|_{\mathrm{HS}}<x_n\}$, Proposition~\ref{prop:rc_perturbation} gives rank at most $r$, because $(2+\sqrt{2H/k_n})x_n=\vartheta_n$.
Adding the two exceptional probabilities above and applying \eqref{eq:s6_tail} with $d=D$ and $x=x_n$ proves \eqref{eq:rc_over_probability}.

For the asymptotic conclusion, $0<\kappa_n\leq C\vartheta_n$ gives $2\kappa_n/(1+6CR)\leq k_n\leq2\kappa_n$.
Since $\vartheta_n\to0$, we have $x_n\to0$ and $x_n^{-2}=O((\kappa_n\vartheta_n^2)^{-1})$.
All the terms in \eqref{eq:rc_over_probability} are therefore $O((n\kappa_n\vartheta_n^2)^{-1})$.
Moreover, $n\kappa_n\vartheta_n^2\to\infty$ implies $n\vartheta_n^2\to\infty$ because $\kappa_n\to0$.
Theorem~\ref{thm:cs_underestimation} and \eqref{eq:cs_margin} bound the underestimation probability by $O((n\vartheta_n^2)^{-1})$.
Adding the two probabilities proves \eqref{eq:rc_rank_rate}.
The stated uniformity follows from the common bounds on the radius, moments, covariance, and tuning ratio and the fixed margin constant $\epsilon$.
\end{proof}

\begin{proof}[Proof of Corollary~\ref{cor:rc_estimation}]
Write $e_n=\widehat B_n-B_0$, $T_A=\operatorname{Tr}(\mathcal A)$, and $Q_0=\sqrt mR_0+CR_0^2$.
The objective comparison \eqref{eq:s6_basic_comparison} and its radius bound use only \eqref{eq:tp_bounds}, the noise bound, and $\kappa_n\leq C\vartheta_n$.
They give $\|\widehat B_n\|_{\mathrm{HS}}\leq2Q_0+R_0$ except on an event of probability at most $16\sigma^2T_A/(n\vartheta_n^2)$.
Thus $\|e_n\|_{\mathrm{HS}}=O_p(1)$.
The same second and fourth moment calculations give $\|N_n\|_{\mathrm{HS}}=O_p(n^{-1/2})$ and $\|\widehat{\mathcal A}_c-\mathcal A\|_{\mathrm{op}}=O_p(n^{-1/2})$ under the present assumptions.
Dropping the fitted penalty from \eqref{eq:s6_basic_comparison} and comparing the population and empirical quadratics yields
\[
\|\mathcal A^{1/2}e_n\|_{\mathrm{HS}}^2
\leq 2\|N_n\|_{\mathrm{HS}}\|e_n\|_{\mathrm{HS}}+\vartheta_n Q_0
+\|\widehat{\mathcal A}_c-\mathcal A\|_{\mathrm{op}}\|e_n\|_{\mathrm{HS}}^2.
\]
Since $n^{-1/2}=o(\vartheta_n)$, the right side is $O_p(\vartheta_n)$, proving \eqref{eq:rc_prediction}.
The spectral interpolation inequality used in Theorem~\ref{thm:mr_coefficient} gives $|e_n|_q^2\leq\|\mathcal A^{1/2}e_n\|_{\mathrm{HS}}^{2q}\|e_n\|_{\mathrm{HS}}^{2(1-q)}$ for $0<q<1$, with the prediction bound itself at $q=1$.
The link $\mathcal T\preceq L_q\mathcal A^q$ gives $\|\widehat\beta_n-\beta_0\|_2^2\leq L_q|e_n|_q^2$.
All probability bounds used here have common constants over the specified classes, proving uniformity.
\end{proof}

\begin{proof}[Proof of Corollary~\ref{cor:sr_joint}]
Theorem~\ref{thm:sr_rates} sets $\kappa_n=c\vartheta_n$ with $c>0$ fixed.
Hence $n\kappa_n\vartheta_n^2=cn\vartheta_n^3\to\infty$ and Theorem~\ref{thm:rc_consistency} gives the claimed rank error probability.
For the source bound, $b>1$ implies $2+1/b<3$, so $n\vartheta_n^{2+1/b}\geq n\vartheta_n^3\to\infty$ once $\vartheta_n\leq1$.
It follows that $n^{-1}\vartheta_n^{-1/b}=o(\vartheta_n^2)$ and $d_n=\vartheta_n^2+n^{-1}\vartheta_n^{-1/b}=O(\vartheta_n^2)$.
Substitution into \eqref{eq:sr_prediction}, \eqref{eq:sr_hs}, and \eqref{eq:sr_intermediate} proves the three estimation bounds.
The upper operator link gives the stated $L^2$ rate, and setting $\vartheta_n=n^{-a}$ gives the displayed powers of $n$.
\end{proof}

\begin{proof}[Proof of Lemma~\ref{lem:inf_resolvent}]
Let $T_\rho=\mathcal A+\rho I$. By Proposition~\ref{prop:mr_spectral_upper}, $\sum_j\sqrt{\tau_j}<\infty$. Since
\[
0\leq\frac{\sqrt\rho\,\tau_j}{\tau_j+\rho}\leq\frac{\sqrt{\tau_j}}{2},
\]
dominated convergence gives $\sqrt\rho N(\rho)\to0$ as $\rho\to0$.

Write $g_h=\sum_jg_je_j$, so that $h_j=\sqrt{\tau_j}g_j$ and $\sum_jg_j^2<\infty$. The squared regularization bias satisfies
\[
\rho^{-1}\|h-\mathcal A v_\rho\|_{\mathrm{HS}}^2
=\sum_j\frac{\rho\tau_j}{(\tau_j+\rho)^2}g_j^2\to0,
\]
by dominated convergence, since each multiplier tends to zero and is bounded by $1/4$. Moreover, the random variables $\langle Z-\mathbb EZ,e_j\rangle_{\mathrm{HS}}/\sqrt{\tau_j}$ form an orthonormal system in $L^2(P_Z)$. Consequently,
\[
\|\langle Z-\mathbb EZ,v_\rho\rangle_{\mathrm{HS}}-q_h(Z)\|_{L^2(P_Z)}^2
=\sum_j\left(\frac{\rho}{\tau_j+\rho}\right)^2g_j^2\to0.
\]
We also have $\|\mathcal A^{1/2}v_\rho\|_{\mathrm{HS}}\leq\|g_h\|_{\mathrm{HS}}$.

To control the empirical inverse, define
\[
S_s=\frac1s\sum_{i=1}^s(Z_i-\mathbb EZ)\otimes(Z_i-\mathbb EZ).
\]
The centered empirical covariance satisfies
\[
\widehat{\mathcal A}_{c,s}
=S_s-(\overline Z_s-\mathbb EZ)\otimes(\overline Z_s-\mathbb EZ).
\]
For every deterministic $v\in\mathcal H$, Assumption~\ref{ass:fourth} and the Cauchy--Schwarz inequality give
\begin{equation}\label{eq:inf_mixed_moment}
\begin{aligned}
&\mathbb E\{\|T_\rho^{-1/2}(Z-\mathbb EZ)\|_{\mathrm{HS}}^2
\langle Z-\mathbb EZ,v\rangle_{\mathrm{HS}}^2\}\\
&\qquad\leq M_4N(\rho)\|\mathcal A^{1/2}v\|_{\mathrm{HS}}^2.
\end{aligned}
\end{equation}
Indeed, expanding the squared norm in the eigenbasis of $\mathcal A$ and applying the fourth moment bound termwise gives the stated inequality. The same argument yields $\mathbb E\|T_\rho^{-1/2}(Z-\mathbb EZ)\|_{\mathrm{HS}}^4\leq M_4N(\rho)^2$. By independence,
\[
\mathbb E\|T_\rho^{-1/2}(S_s-\mathcal A)T_\rho^{-1/2}\|_{\mathrm{HS}}^2
\leq\frac{M_4N(\rho)^2}{s}.
\]
Also, $\mathbb E\|T_\rho^{-1/2}(\overline Z_s-\mathbb EZ)\|_{\mathrm{HS}}^2=N(\rho)/s$. Hence, defining $E_s=T_\rho^{-1/2}(\widehat{\mathcal A}_{c,s}-\mathcal A)T_\rho^{-1/2}$, we obtain
\[
\|E_s\|_{\mathrm{op}}
=O_p\left(\frac{N(\rho)}{\sqrt s}+\frac{N(\rho)}s\right)
=o_p(1)
\]
for $\rho=s^{-1}$. Thus the event $\mathcal G_s=\{\|E_s\|_{\mathrm{op}}\leq1/2\}$ has probability tending to one, and on this event $\|(I+E_s)^{-1}\|_{\mathrm{op}}\leq2$.

For the directional covariance bound, \eqref{eq:inf_mixed_moment} gives
\[
\mathbb E\|T_\rho^{-1/2}(S_s-\mathcal A)v_\rho\|_{\mathrm{HS}}^2
\leq\frac{M_4N(\rho)\|g_h\|_{\mathrm{HS}}^2}{s}.
\]
Since $\mathbb E|\langle\overline Z_s-\mathbb EZ,v_\rho\rangle_{\mathrm{HS}}|^2\leq\|g_h\|_{\mathrm{HS}}^2/s$, the centering contribution satisfies
\[
\begin{aligned}
&\|T_\rho^{-1/2}(\overline Z_s-\mathbb EZ)\|_{\mathrm{HS}}
|\langle\overline Z_s-\mathbb EZ,v_\rho\rangle_{\mathrm{HS}}|\\
&\qquad=O_p\left(\frac{\sqrt{N(\rho)}}s\right).
\end{aligned}
\]
On $\mathcal G_s$, the resolvent identity yields
\[
T_\rho^{1/2}(\widehat v_s-v_\rho)
=-(I+E_s)^{-1}T_\rho^{-1/2}(\widehat{\mathcal A}_{c,s}-\mathcal A)v_\rho.
\]
Combining the preceding bounds proves \eqref{eq:inf_directional_covariance}. Furthermore, by the Cauchy--Schwarz inequality,
\[
\begin{aligned}
&|\langle\overline Z_s-\mathbb EZ,\widehat v_s-v_\rho\rangle_{\mathrm{HS}}|\\
&\quad\leq\|T_\rho^{-1/2}(\overline Z_s-\mathbb EZ)\|_{\mathrm{HS}}
\|T_\rho^{1/2}(\widehat v_s-v_\rho)\|_{\mathrm{HS}}\\
&\quad=O_p\{N(\rho)/s\}=o_p(s^{-1/2}).
\end{aligned}
\]
Together with $|\langle\overline Z_s-\mathbb EZ,v_\rho\rangle_{\mathrm{HS}}|=O_p(s^{-1/2})$, this establishes the centering bound.

Finally, conditional on the training sample, the squared distance between the fitted score and $q_h$ is
\[
\begin{aligned}
&\|\langle Z-\overline Z_s,\widehat v_s\rangle_{\mathrm{HS}}-q_h(Z)\|_{L^2(P_Z)}^2\\
&\quad=\|\langle Z-\mathbb EZ,\widehat v_s\rangle_{\mathrm{HS}}-q_h(Z)\|_{L^2(P_Z)}^2\\
&\qquad+|\langle\overline Z_s-\mathbb EZ,\widehat v_s\rangle_{\mathrm{HS}}|^2.
\end{aligned}
\]
The first term converges to zero in probability by \eqref{eq:inf_directional_covariance}, $N(s^{-1})/s\to0$, and the population score approximation. The second term converges to zero in probability by the centering bound.
\end{proof}

\begin{proof}[Proof of Theorem~\ref{thm:inf_clt}]
We first establish the convergence rates of the constrained pilot. Consider a training sample of size $s$ and write $e=\widetilde B-B_0$ and $N_s=s^{-1}\sum_{i=1}^s\varepsilon_i(Z_i-\overline Z_s)$. By feasibility, $\|e\|_{\mathrm{HS}}\leq2R$. Since $B_0$ is feasible and the penalty is nonnegative, the approximate minimization inequality gives
\[
\langle\widehat{\mathcal A}_{c,s}e,e\rangle_{\mathrm{HS}}
\leq2\langle N_s,e\rangle_{\mathrm{HS}}+s^{-1/2}Q_0+\Delta.
\]
By Assumption~\ref{ass:noise} and conditional independence of the errors, $\mathbb E\|N_s\|_{\mathrm{HS}}^2\leq\sigma^2\operatorname{Tr}(\mathcal A)/s$. Moreover, Assumption~\ref{ass:fourth} and the Cauchy--Schwarz inequality give $\mathbb E\|Z-\mathbb EZ\|_{\mathrm{HS}}^4\leq M_4\{\operatorname{Tr}(\mathcal A)\}^2$. Independence therefore gives an $O_p(s^{-1/2})$ bound for the uncentered empirical covariance error in Hilbert--Schmidt norm. Since $\mathbb E\|\overline Z_s-\mathbb EZ\|_{\mathrm{HS}}^2=\operatorname{Tr}(\mathcal A)/s$, the sample mean correction is $O_p(s^{-1})$. Consequently, $\|\widehat{\mathcal A}_{c,s}-\mathcal A\|_{\mathrm{op}}=O_p(s^{-1/2})$, and
\begin{equation}\label{eq:inf_pilot_bound}
\begin{aligned}
\|\mathcal A^{1/2}e\|_{\mathrm{HS}}^2
&\leq4R\|N_s\|_{\mathrm{HS}}+s^{-1/2}Q_0+\Delta\\
&\quad+4R^2\|\widehat{\mathcal A}_{c,s}-\mathcal A\|_{\mathrm{op}}\\
&=O_p(s^{-1/2}).
\end{aligned}
\end{equation}
Thus $\|e\|_{\mathrm{HS}}=O_p(1)$ and $a_s:=\|\mathcal A^{1/2}e\|_{\mathrm{HS}}=O_p(s^{-1/4})$. These bounds hold uniformly over the coefficient and intercept class when the objective-gap bounds are uniform.

We now establish the asymptotic expansion for any pilot satisfying these two rates with a profiled intercept. Suppressing the fold index, set $\rho=s^{-1}$ and define $c_s=\langle\overline Z_s-\mathbb EZ,\widehat v_s\rangle_{\mathrm{HS}}$ and $d_s=\widetilde\alpha-\alpha_0+\langle\mathbb EZ,e\rangle_{\mathrm{HS}}$. Profiling the intercept gives
\[
d_s=\overline\varepsilon_s-\langle\overline Z_s-\mathbb EZ,e\rangle_{\mathrm{HS}},
\]
where $\overline\varepsilon_s=s^{-1}\sum_{i=1}^s\varepsilon_i$. The bounds on $\|e\|_{\mathrm{HS}}$ and $\mathbb E\|\overline Z_s-\mathbb EZ\|_{\mathrm{HS}}^2$, together with Assumption~\ref{ass:noise}, imply $d_s=O_p(s^{-1/2})$. By Lemma~\ref{lem:inf_resolvent}, $c_s=O_p(s^{-1/2})$. For an independent observation, the fitted score and residual satisfy
\[
\begin{aligned}
\widehat q(Z)&=\langle Z-\mathbb EZ,\widehat v_s\rangle_{\mathrm{HS}}-c_s,\\
\widehat\varepsilon&=\varepsilon-\langle Z-\mathbb EZ,e\rangle_{\mathrm{HS}}-d_s.
\end{aligned}
\]
Let $P$ denote expectation over an independent observation conditional on the training sample and let $P_\ell$ denote the empirical average over the validation fold $I_\ell$. Since $P(\varepsilon\widehat q)=0$, $P\widehat q=-c_s$, and $P\{\widehat q\langle Z-\mathbb EZ,e\rangle_{\mathrm{HS}}\}=\langle\mathcal A\widehat v_s,e\rangle_{\mathrm{HS}}$, we obtain
\begin{equation}\label{eq:inf_fold_decomposition}
\begin{aligned}
&\langle h,\widetilde B\rangle_{\mathrm{HS}}+P_\ell(\widehat q\widehat\varepsilon)-\theta_h(B_0)\\
&\quad=P_\ell(\varepsilon q_h)+\langle h-\mathcal A\widehat v_s,e\rangle_{\mathrm{HS}}+d_sc_s\\
&\qquad+(P_\ell-P)\{\varepsilon(\widehat q-q_h)\}\\
&\qquad-(P_\ell-P)\{\widehat q\langle Z-\mathbb EZ,e\rangle_{\mathrm{HS}}\}
-d_s(P_\ell-P)\widehat q.
\end{aligned}
\end{equation}

We control the population regularization bias and the error from estimating the inverse separately. By Lemma~\ref{lem:inf_resolvent},
\[
|\langle h-\mathcal A v_\rho,e\rangle_{\mathrm{HS}}|
\leq\|h-\mathcal A v_\rho\|_{\mathrm{HS}}\|e\|_{\mathrm{HS}}
=o_p(s^{-1/2}).
\]
For the error from estimating the inverse, \eqref{eq:inf_directional_covariance} gives
\[
\begin{aligned}
|\langle\mathcal A(\widehat v_s-v_\rho),e\rangle_{\mathrm{HS}}|
&\leq a_s\|\mathcal A^{1/2}(\widehat v_s-v_\rho)\|_{\mathrm{HS}}\\
&=O_p\left(a_s\sqrt{\frac{N(\rho)}s}\right)\\
&=o_p(s^{-1/2}),
\end{aligned}
\]
where the last equality follows from $a_s=O_p(s^{-1/4})$ and $N(s^{-1})=o(\sqrt s)$. Since $d_sc_s=O_p(s^{-1})$, the conditional bias in \eqref{eq:inf_fold_decomposition} is $o_p(n^{-1/2})$.

For the centered validation terms, Assumption~\ref{ass:noise} and Lemma~\ref{lem:inf_resolvent} give
\[
P\{\varepsilon^2(\widehat q-q_h)^2\}
\leq\sigma^2\|\widehat q-q_h\|_{L^2(P_Z)}^2=o_p(1).
\]
Moreover, Assumption~\ref{ass:fourth} and the Cauchy--Schwarz inequality imply
\begin{equation}\label{eq:inf_validation_product}
\begin{aligned}
P\{\widehat q^{\,2}\langle Z-\mathbb EZ,e\rangle_{\mathrm{HS}}^2\}
&\leq2M_4\|\mathcal A^{1/2}\widehat v_s\|_{\mathrm{HS}}^2a_s^2
+2c_s^2a_s^2\\
&=o_p(1),
\end{aligned}
\end{equation}
since $\|\mathcal A^{1/2}\widehat v_s\|_{\mathrm{HS}}=O_p(1)$ by Lemma~\ref{lem:inf_resolvent}. We also have $d_s^2P\widehat q^{\,2}=o_p(1)$. As $|I_\ell|/n\to\pi_\ell\in(0,1)$, the conditional variance of $\sqrt n(P_\ell-P)$ applied to each of the three validation terms is bounded by a fixed multiple of its conditional second moment. Conditional Chebyshev inequalities therefore show that these terms are $o_p(n^{-1/2})$. Since the number of folds is fixed, their conclusions hold jointly without requiring independence between the fitted folds. Weighting \eqref{eq:inf_fold_decomposition} by $|I_\ell|/n$ and summing over $\ell$ proves \eqref{eq:inf_expansion}.

To establish variance consistency, let $\widehat\psi_i=\widehat q_{i,h}\widehat\varepsilon_i$ and $\psi_i=\varepsilon_iq_h(Z_i)$. Conditional on the training sample,
\[
\widehat\psi-\psi
=\varepsilon(\widehat q-q_h)-\widehat q\langle Z-\mathbb EZ,e\rangle_{\mathrm{HS}}-d_s\widehat q.
\]
The preceding conditional second moment bounds imply $P(\widehat\psi-\psi)^2=o_p(1)$. Conditional Markov inequalities and the fixed number of folds give $n^{-1}\sum_{i=1}^n(\widehat\psi_i-\psi_i)^2=o_p(1)$. The variables $\psi_i$ are independent and identically distributed with mean zero and variance $V_h\leq\sigma^2\|g_h\|_{\mathrm{HS}}^2<\infty$. Hence the law of large numbers gives $n^{-1}\sum_{i=1}^n\psi_i^2\to V_h$ in probability. By the Cauchy--Schwarz inequality,
\[
\begin{aligned}
\left|\widehat V_h-\frac1n\sum_{i=1}^n\psi_i^2\right|
&\leq\frac1n\sum_{i=1}^n(\widehat\psi_i-\psi_i)^2\\
&\quad+2\left\{\frac1n\sum_{i=1}^n(\widehat\psi_i-\psi_i)^2\right\}^{1/2}
\left(\frac1n\sum_{i=1}^n\psi_i^2\right)^{1/2}\\
&=o_p(1).
\end{aligned}
\]
This proves $\widehat V_h\to V_h$ in probability. The central limit theorem, \eqref{eq:inf_expansion}, and Slutsky's theorem establish \eqref{eq:inf_student}.

Finally, for the uniform conclusions, fix the joint law of $(\mathbf X,\varepsilon)$ and the target $h$. The covariance bounds and the population regularization bias bounds do not depend on $B_0$ or $\alpha_0$. Under the uniform objective-gap bounds, \eqref{eq:inf_pilot_bound} and the subsequent intercept and remainder bounds hold uniformly over $\|B_0\|_{\mathrm{HS}}\leq R_0$ and $\alpha_0\in\mathbb R$. Since the leading term $n^{-1/2}\sum_{i=1}^n\psi_i$ has the same distribution throughout this class, the uniform asymptotic expansion and uniform variance consistency, together with the continuity of the limiting normal distribution, prove \eqref{eq:inf_uniform_coverage}.
\end{proof}

\begingroup\setlength{\emergencystretch}{1.5em}
\begin{proof}[Proof of Corollary~\ref{cor:inf_original_pilots}]
For a training sample of size $s$, Theorem~\ref{thm:shared_prediction_rate} gives $\|e\|_{\mathrm{HS}}=O_p(1)$ and $a_s=O_p(s^{-b/(2b+2)})$, where $e=\widetilde B-B_0$ and $a_s=\|\mathcal A^{1/2}e\|_{\mathrm{HS}}$. Since $b>1$, these rates imply the two pilot bounds established in the proof of Theorem~\ref{thm:inf_clt}, which therefore applies to the unrestricted estimators. The uniform conclusions follow from the corresponding uniform bounds in Theorem~\ref{thm:shared_prediction_rate}.

For an approximate dual fit computed on the training sample, let $r_s=h-(\widehat{\mathcal A}_{c,s}+\rho I)\widetilde v_s$, where $\rho=s^{-1}$ and $T_\rho=\mathcal A+\rho I$. On the event $\mathcal G_s$ defined in the proof of Lemma~\ref{lem:inf_resolvent}, the resolvent factorization gives
\[
\begin{aligned}
\|T_\rho^{1/2}(\widetilde v_s-\widehat v_s)\|_{\mathrm{HS}}
&\leq2\|T_\rho^{-1/2}r_s\|_{\mathrm{HS}}\\
&\leq2\rho^{-1/2}\|r_s\|_{\mathrm{HS}}
=O_p(s^{-1/2}).
\end{aligned}
\]
Consequently, the additional bias satisfies
\[
\begin{aligned}
|\langle\mathcal A(\widetilde v_s-\widehat v_s),e\rangle_{\mathrm{HS}}|
&\leq a_s\|T_\rho^{1/2}(\widetilde v_s-\widehat v_s)\|_{\mathrm{HS}}\\
&=o_p(s^{-1/2}).
\end{aligned}
\]
Similarly, the additional centering error satisfies
\[
\begin{aligned}
&|\langle\overline Z_s-\mathbb EZ,\widetilde v_s-\widehat v_s\rangle_{\mathrm{HS}}|\\
&\quad\leq\|T_\rho^{-1/2}(\overline Z_s-\mathbb EZ)\|_{\mathrm{HS}}
\|T_\rho^{1/2}(\widetilde v_s-\widehat v_s)\|_{\mathrm{HS}}\\
&\quad=O_p\left(\frac{\sqrt{N(\rho)}}s\right)
=o_p(s^{-1/2}).
\end{aligned}
\]
The approximate fitted scores therefore retain their conditional $L^2(P_Z)$ convergence and bounded prediction norm. Hence the conditional moment bounds in the proof of Theorem~\ref{thm:inf_clt} remain valid, establishing the asymptotic expansion and variance consistency. These bounds hold uniformly when the pilot and residual bounds hold uniformly.
\end{proof}
\endgroup

\begin{proof}[Proof of Corollary~\ref{cor:inf_joint}]
The expansion \eqref{eq:inf_expansion} remains valid without the condition $V_h>0$. Applying it to each of the finitely many targets gives
\[
\sqrt n(\widehat\theta-\theta_0)
=\frac1{\sqrt n}\sum_{i=1}^n\varepsilon_iq(Z_i)+o_p(1).
\]
Since $\varepsilon_iq(Z_i)$ are independent and identically distributed with mean zero and finite covariance matrix $\Sigma$, the multivariate central limit theorem gives the asserted normal limit.

The variance consistency argument in the proof of Theorem~\ref{thm:inf_clt} yields
\[
\frac1n\sum_{i=1}^n
\{\widehat\varepsilon_i\widehat q_{i,h_k}-\varepsilon_iq_{h_k}(Z_i)\}^2=o_p(1)
\]
for every $k=1,\ldots,d$. The Cauchy--Schwarz inequality and the law of large numbers therefore give $\widehat\Sigma\to\Sigma$ in probability. If $\Sigma$ is positive definite, then $\widehat\Sigma$ is invertible with probability tending to one, and Slutsky's theorem gives the chi-squared limit.

Under the stated uniformity conditions, the vector remainder and covariance consistency hold uniformly over the coefficient and intercept class. Since the leading term has the same distribution throughout this class, continuity of the limiting chi-squared distribution gives uniform coverage of the confidence ellipsoid.
\end{proof}

\begin{proof}[Proof of Theorem~\ref{thm:inf_rank_information}]
Let $P_0$ denote the law at $(\alpha_0,B_0)$ and $P_{t,H}$ the law along the path \eqref{eq:inf_rank_paths}. For any fixed rank-one operator $H$, the path changes the conditional mean by $t\langle Z-\mathbb EZ,H\rangle_{\mathrm{HS}}$ and remains within the coefficient ball for all sufficiently small $|t|$, since $\|B_0\|_{\mathrm{HS}}<R_0$. The log-likelihood ratio at the local displacement $t/\sqrt n$ is
\[
\begin{aligned}
\log\frac{dP_{t/\sqrt n,H}^{\,n}}{dP_0^n}
&=\frac{t}{\sigma_0^2\sqrt n}\sum_{i=1}^n\varepsilon_i\langle Z_i-\mathbb EZ,H\rangle_{\mathrm{HS}}\\
&\quad-\frac{t^2}{2\sigma_0^2n}\sum_{i=1}^n\langle Z_i-\mathbb EZ,H\rangle_{\mathrm{HS}}^2.
\end{aligned}
\]
The corresponding score and information are $S_H=\varepsilon\langle Z-\mathbb EZ,H\rangle_{\mathrm{HS}}/\sigma_0^2$ and $I_H=\|\mathcal A^{1/2}H\|_{\mathrm{HS}}^2/\sigma_0^2$, respectively. The central limit theorem and the law of large numbers establish local asymptotic normality. By the joint central limit theorem for $\varphi$ and $S_H$ and Le Cam's third lemma \citep[Chapter~6]{vdV1998}, the limiting distribution of the asymptotically linear estimator under the local alternative has mean shift $t\mathbb E(\varphi S_H)$. Since the corresponding change in the target at the $\sqrt n$ scale is $t\langle h,H\rangle_{\mathrm{HS}}$, regularity along the path requires
\begin{equation}\label{eq:inf_score_identity}
\mathbb E(\varphi S_H)=\langle h,H\rangle_{\mathrm{HS}}.
\end{equation}
If $I_H=0$, the likelihood ratio is identically one, and regularity again implies \eqref{eq:inf_score_identity}.

Every coefficient operator $H:\mathbb R^m\to\mathcal H_K$ is a sum of at most $m$ rank-one operators. Since both sides of \eqref{eq:inf_score_identity} are linear in $H$, the identity extends to every $H\in\mathcal H$. By the Cauchy--Schwarz inequality,
\begin{equation}\label{eq:inf_score_bound}
|\langle h,H\rangle_{\mathrm{HS}}|
\leq\frac{\sqrt{\mathbb E\varphi^2}}{\sigma_0}
\|\mathcal A^{1/2}H\|_{\mathrm{HS}}.
\end{equation}
In particular, $h\perp\ker\mathcal A$. Using the positive eigenpairs of $\mathcal A$, define $H_N=\sum_{j=1}^N(h_j/\tau_j)e_j$ and $S_N=\sum_{j=1}^Nh_j^2/\tau_j$, with the sums terminating at the last positive eigenvalue when $\mathcal A$ has finite rank and interpreted as zero when there are no positive eigenvalues. Then \eqref{eq:inf_score_bound} gives
\[
S_N\leq\frac{\sqrt{\mathbb E\varphi^2}}{\sigma_0}\sqrt{S_N},
\]
so that $S_N\leq\mathbb E\varphi^2/\sigma_0^2$ for every $N$. Taking the limit gives
\[
\sum_j\frac{h_j^2}{\tau_j}\leq\frac{\mathbb E\varphi^2}{\sigma_0^2}<\infty.
\]
Together with $h\perp\ker\mathcal A$, this establishes \eqref{eq:inf_regular} and \eqref{eq:inf_information}, since $\|g_h\|_{\mathrm{HS}}^2=\sum_jh_j^2/\tau_j$.

To characterize equality, let $\varphi_*=\varepsilon q_h(Z)$. By independence of the errors and predictors and the convergence of \eqref{eq:inf_riesz}, $\varepsilon\langle Z-\mathbb EZ,H_N\rangle_{\mathrm{HS}}$ converges to $\varphi_*$ in $L^2(P_0)$. Applying \eqref{eq:inf_score_identity} to $H_N$ and taking the limit gives $\mathbb E(\varphi\varphi_*)=\sigma_0^2\|g_h\|_{\mathrm{HS}}^2=\mathbb E\varphi_*^2$. Consequently,
\[
\mathbb E\varphi^2
=\sigma_0^2\|g_h\|_{\mathrm{HS}}^2+\mathbb E(\varphi-\varphi_*)^2,
\]
which proves that equality holds if and only if $\varphi=\varphi_*$ almost surely.

For the estimator of Theorem~\ref{thm:inf_clt}, the expansion \eqref{eq:inf_expansion} gives the influence function $\varphi_*$. The Riesz representation identity for $q_h$ implies $\mathbb E(\varphi_*S_H)=\langle h,H\rangle_{\mathrm{HS}}$. By contiguity, the remainder in \eqref{eq:inf_expansion} remains negligible under the local alternatives. Le Cam's third lemma therefore establishes regularity along the paths \eqref{eq:inf_rank_paths}, and the variance of $\varphi_*$ attains the information bound.

Finally, every rank-one perturbation satisfies
\[
\operatorname{rank}(B_0+tH)
\leq\min\{m,\operatorname{rank}(B_0)+\operatorname{rank}(H)\}
=\min(m,r+1).
\]
Thus all paths used to establish the information bound remain within the model of coefficient operators having rank at most $\min(m,r+1)$.
\end{proof}

\section{Vector-valued RKHS}
\label{section3}

We establish the RKHS inclusion and spectral representation results underlying the theoretical developments in the main text. The analysis is carried out for continuous matrix-valued kernels and applies in particular to $K(s,t)I_m$ and $K(s,t)L$.

Throughout this section, let $T=[0,1]$ be equipped with Lebesgue measure and write $L^2=L^2(T;\mathbb R^m)$, with inner product $\langle\mathbf f,\mathbf g\rangle_2=\int_T\mathbf f(t)'\mathbf g(t)\,dt$. Let $\mathbf K:T\times T\to\mathbb R^{m\times m}$ be a continuous symmetric positive semidefinite kernel, so that $\mathbf K(s,t)=\mathbf K(t,s)'$ and
\[
\sum_{i,j=1}^N\mathbf a_i'\mathbf K(t_i,t_j)\mathbf a_j\geq0
\]
for every finite collection of points $t_i\in T$ and vectors $\mathbf a_i\in\mathbb R^m$. Strict positive definiteness is not required. Such a kernel determines a unique vector-valued RKHS $\mathcal H(\mathbf K)$ \citep{MP2005,AD2008,DUV2013}. For $\mathbf a\in\mathbb R^m$, write $\mathbf K_t\mathbf a=\mathbf K(\cdot,t)\mathbf a$. The reproducing property is
\[
\langle\mathbf f,\mathbf K_t\mathbf a\rangle_{\mathbf K}=\mathbf a'\mathbf f(t).
\]
By continuity of $\mathbf K$ and compactness of $T$, we have
\[
\tau_0^2:=\sup_{t\in T}\operatorname{Tr}\{\mathbf K(t,t)\}<\infty.
\]

\begin{lemma}\label{HKsubL2}
Every element of $\mathcal H(\mathbf K)$ is continuous, and the inclusion map $\iota_{\mathbf K}:\mathcal H(\mathbf K)\to L^2$ is bounded and injective. Moreover,
\[
\|\mathbf f\|_2\leq\|\mathbf f\|_\infty\leq\tau_0\|\mathbf f\|_{\mathbf K},
\]
where $\|\mathbf f\|_\infty=\sup_{t\in T}\|\mathbf f(t)\|_{\mathbb R^m}$.
\end{lemma}

\begin{proof}
Let $\mathbf e_1,\ldots,\mathbf e_m$ denote the canonical basis of $\mathbb R^m$. By the reproducing property and the Cauchy--Schwarz inequality,
\[
\|\mathbf f(t)\|_{\mathbb R^m}^2
=\sum_{a=1}^m|\langle\mathbf f,\mathbf K_t\mathbf e_a\rangle_{\mathbf K}|^2
\leq\|\mathbf f\|_{\mathbf K}^2\operatorname{Tr}\{\mathbf K(t,t)\}.
\]
Taking the supremum over $t\in T$ gives the sup norm bound, and the $L^2$ bound follows since $|T|=1$.

By continuity of $\mathbf K$,
\[
\|\mathbf K_s\mathbf e_a-\mathbf K_t\mathbf e_a\|_{\mathbf K}^2
=\mathbf e_a'\{\mathbf K(s,s)-\mathbf K(s,t)-\mathbf K(t,s)+\mathbf K(t,t)\}\mathbf e_a\to0
\]
as $s\to t$. Since $f_a(s)-f_a(t)=\langle\mathbf f,\mathbf K_s\mathbf e_a-\mathbf K_t\mathbf e_a\rangle_{\mathbf K}$, every coordinate of $\mathbf f$ is continuous. Finally, a continuous function on $T$ that vanishes almost everywhere vanishes everywhere, which proves injectivity.
\end{proof}

Let $\iota_{\mathbf K}^*:L^2\to\mathcal H(\mathbf K)$ denote the adjoint of $\iota_{\mathbf K}$ and define the integral operator $L_{\mathbf K}:L^2\to L^2$ by
\[
(L_{\mathbf K}\mathbf f)(s)=\int_T\mathbf K(s,t)\mathbf f(t)\,dt.
\]
By continuity and boundedness of $\mathbf K$, the integral defines a continuous representative of $L_{\mathbf K}\mathbf f$.

\begin{theorem}\label{LKproperty}
For every $\mathbf f\in L^2$,
\[
(\iota_{\mathbf K}^*\mathbf f)(s)=\int_T\mathbf K(s,t)\mathbf f(t)\,dt
\]
and $\|\iota_{\mathbf K}^*\mathbf f\|_{\mathbf K}\leq\tau_0\|\mathbf f\|_2$. Moreover, $L_{\mathbf K}=\iota_{\mathbf K}\iota_{\mathbf K}^*$ is positive, self-adjoint and compact.
\end{theorem}

\begin{proof}
By Lemma~\ref{HKsubL2}, $\|\iota_{\mathbf K}^*\|_{\mathrm{op}}=\|\iota_{\mathbf K}\|_{\mathrm{op}}\leq\tau_0$, which gives the norm bound. For every $s\in T$ and $\mathbf a\in\mathbb R^m$, the reproducing property, the adjoint identity and kernel symmetry give
\[
\begin{aligned}
\mathbf a'(\iota_{\mathbf K}^*\mathbf f)(s)
&=\langle\iota_{\mathbf K}^*\mathbf f,\mathbf K_s\mathbf a\rangle_{\mathbf K}\\
&=\langle\mathbf f,\iota_{\mathbf K}(\mathbf K_s\mathbf a)\rangle_2\\
&=\mathbf a'\int_T\mathbf K(s,t)\mathbf f(t)\,dt.
\end{aligned}
\]
Since this equality holds for every $\mathbf a\in\mathbb R^m$, it establishes the integral representation and the factorization $L_{\mathbf K}=\iota_{\mathbf K}\iota_{\mathbf K}^*$. The latter implies that $L_{\mathbf K}$ is positive and self-adjoint. Finally, continuity of $\mathbf K$ on the compact set $T\times T$ gives
\[
\int_T\int_T\|\mathbf K(s,t)\|_F^2\,ds\,dt<\infty.
\]
Hence $L_{\mathbf K}$ is Hilbert--Schmidt and therefore compact.
\end{proof}
Let $(\rho_k,\bm\psi_k)_{k\in\mathcal I_+}$ denote the positive eigenpairs of $L_{\mathbf K}$, with eigenvalues counted with multiplicity and eigenfunctions orthonormal in $L^2$. The index set $\mathcal I_+$ may be empty, finite or countably infinite. In the infinite case, order the eigenvalues so that $\rho_1\geq\rho_2\geq\cdots>0$ and $\rho_k\to0$. By the spectral theorem, the eigenfunctions form an orthonormal basis of
\[
\mathcal M_{\mathbf K}:=(\ker L_{\mathbf K})^\perp=\overline{\operatorname{Ran}L_{\mathbf K}}.
\]
We choose the continuous representatives $\bm\psi_k=\rho_k^{-1}\iota_{\mathbf K}^*\bm\psi_k$.

\begin{proposition}\label{prop:rkhs_spectral_geometry}
Identifying each RKHS function with its $L^2$ equivalence class, we have
\[
\mathcal H(\mathbf K)=\left\{\mathbf f\in\mathcal M_{\mathbf K}:
\sum_{k\in\mathcal I_+}\frac{|\langle\mathbf f,\bm\psi_k\rangle_2|^2}{\rho_k}<\infty\right\},
\]
with norm
\[
\|\mathbf f\|_{\mathbf K}^2
=\sum_{k\in\mathcal I_+}\frac{|\langle\mathbf f,\bm\psi_k\rangle_2|^2}{\rho_k}.
\]
Moreover, the kernel expansion
\[
\mathbf K(s,t)=\sum_{k\in\mathcal I_+}\rho_k\bm\psi_k(s)\bm\psi_k(t)'
\]
converges absolutely and uniformly entrywise on $T\times T$, and
\[
\sum_{k\in\mathcal I_+}\rho_k
=\int_T\operatorname{Tr}\{\mathbf K(t,t)\}\,dt<\infty.
\]
\end{proposition}

\begin{proof}
Set $\mathbf u_k=\rho_k^{-1/2}\iota_{\mathbf K}^*\bm\psi_k$. By Theorem~\ref{LKproperty},
\[
\langle\mathbf u_j,\mathbf u_k\rangle_{\mathbf K}
=\frac{\langle\bm\psi_j,L_{\mathbf K}\bm\psi_k\rangle_2}{\sqrt{\rho_j\rho_k}}
=\mathbf1_{\{j=k\}}.
\]
Moreover, $\iota_{\mathbf K}\mathbf u_k=\sqrt{\rho_k}\bm\psi_k$. To establish completeness, suppose $\mathbf h\in\mathcal H(\mathbf K)$ is orthogonal to every $\mathbf u_k$. Then $\iota_{\mathbf K}\mathbf h$ is orthogonal to every $\bm\psi_k$. Since $L_{\mathbf K}=\iota_{\mathbf K}\iota_{\mathbf K}^*$ implies $\ker L_{\mathbf K}=\ker\iota_{\mathbf K}^*$, we also have $\iota_{\mathbf K}\mathbf h\perp\ker L_{\mathbf K}$. The spectral theorem therefore gives $\iota_{\mathbf K}\mathbf h=0$, and injectivity yields $\mathbf h=0$. Hence $(\mathbf u_k)_{k\in\mathcal I_+}$ is an orthonormal basis of $\mathcal H(\mathbf K)$.

For $\mathbf f\in\mathcal H(\mathbf K)$, we have
\[
\langle\iota_{\mathbf K}\mathbf f,\bm\psi_k\rangle_2
=\sqrt{\rho_k}\langle\mathbf f,\mathbf u_k\rangle_{\mathbf K}.
\]
Parseval's identity gives the norm formula and the forward inclusion. Conversely, if $\mathbf f\in\mathcal M_{\mathbf K}$ satisfies the weighted summability condition, then the series
\[
\sum_{k\in\mathcal I_+}\rho_k^{-1/2}\langle\mathbf f,\bm\psi_k\rangle_2\mathbf u_k
\]
converges in $\mathcal H(\mathbf K)$, and its image under $\iota_{\mathbf K}$ equals $\mathbf f$. This proves the reverse inclusion.

For the kernel expansion, let $\mathbf e_a$ and $\mathbf e_b$ be canonical basis vectors of $\mathbb R^m$. By reproduction and Parseval's identity,
\[
\begin{aligned}
\mathbf e_a'\mathbf K(s,t)\mathbf e_b
&=\langle\mathbf K_s\mathbf e_a,\mathbf K_t\mathbf e_b\rangle_{\mathbf K}\\
&=\sum_{k\in\mathcal I_+}\rho_k\psi_{k,a}(s)\psi_{k,b}(t),
\end{aligned}
\]
where $\psi_{k,a}$ denotes the $a$th component of $\bm\psi_k$. Taking $s=t$ and summing over the diagonal entries gives
\[
\operatorname{Tr}\{\mathbf K(t,t)\}
=\sum_{k\in\mathcal I_+}\rho_k\|\bm\psi_k(t)\|_{\mathbb R^m}^2.
\]
In the infinite case, define
\[
r_N(t)=\operatorname{Tr}\{\mathbf K(t,t)\}
-\sum_{k=1}^N\rho_k\|\bm\psi_k(t)\|_{\mathbb R^m}^2.
\]
The functions $r_N$ are continuous, nonnegative and decrease pointwise to zero. By Dini's theorem, $\sup_{t\in T}r_N(t)\to0$. The Cauchy--Schwarz inequality gives
\[
\sum_{k>N}\rho_k|\psi_{k,a}(s)\psi_{k,b}(t)|
\leq\sqrt{r_N(s)r_N(t)},
\]
which establishes absolute and uniform convergence entrywise. The finite and empty cases are immediate. Finally, integrating the diagonal identity and applying the monotone convergence theorem gives the trace formula.
\end{proof}


\begin{thebibliography}{99}

\bibitem[Argyriou et al.(2010)]{AMP2010}
Argyriou, A., Micchelli, C. A. and Pontil, M. (2010).
On spectral learning.
\emph{Journal of Machine Learning Research} \textbf{11}, 935--953.

\bibitem[Arov and Dym(2008)]{AD2008}
Arov, D. Z. and Dym, H. (2008).
\textit{J-Contractive Matrix Valued Functions and Related Topics}.
Encyclopedia of Mathematics and its Applications \textbf{116}.
Cambridge University Press, Cambridge.

\bibitem[Bach(2008)]{Bach2008}
Bach, F. R. (2008).
Consistency of trace norm minimization.
\textit{Journal of Machine Learning Research} \textbf{9}, 1019--1048.

\bibitem[Balasubramanian et al.(2025)]{BMS2025}
Balasubramanian, K., M\"{u}ller, H.-G. and Sriperumbudur, B. K. (2025).
Functional linear and single-index models: A unified approach via Gaussian Stein identity.
\textit{Bernoulli} \textbf{31}, 973--1006.

\bibitem[Bhatia(1997)]{B1997}
Bhatia, R. (1997).
\textit{Matrix Analysis}. Graduate Texts in Mathematics \textbf{169}.
Springer, New York.

\bibitem[Cai and Yuan(2012)]{CY2012}
Cai, T. T. and Yuan, M. (2012).
Minimax and adaptive prediction for functional linear regression. \textit{Journal of the American Statistical Association}
\textbf{107}, 1201--1216.

\bibitem[Chernozhukov et al.(2022)]{CNS2022}
Chernozhukov, V., Newey, W. K. and Singh, R. (2022).
Debiased machine learning of global and local parameters using regularized Riesz representers.
\textit{The Econometrics Journal} \textbf{25}, 576--601.

\bibitem[Ciliberto et al.(2015)]{CMPR2015}
Ciliberto, C., Mroueh, Y., Poggio, T. and Rosasco, L. (2015).
Convex learning of multiple tasks and their structure.
In \textit{Proceedings of the 32nd International Conference on Machine Learning},
\textit{Proceedings of Machine Learning Research} \textbf{37}, 1548--1557.

\bibitem[Crambes et al.(2009)]{CKS2009}
Crambes, C., Kneip, A. and Sarda, P. (2009).
Smoothing splines estimators for functional linear regression. \textit{The Annals of Statistics}
\textbf{37}, 35--72.

\bibitem[De Vito et al.(2013)]{DUV2013}
De Vito, E., Umanit\'{a}, V. and Villa, S. (2013).
An extension of Mercer theorem to matrix-valued measurable kernels. \textit{Applied and Computational Harmonic Analysis}
\textbf{34}, 339--351.

\bibitem[Dinuzzo and Fukumizu(2011)]{DF2011}
Dinuzzo, F. and Fukumizu, K. (2011).
Learning low-rank output kernels.
In \textit{Proceedings of the Asian Conference on Machine Learning},
\textit{Proceedings of Machine Learning Research} \textbf{20}, 181--196.

\bibitem[Douglas(1966)]{Douglas1966}
Douglas, R. G. (1966).
On majorization, factorization, and range inclusion of operators on Hilbert space.
\emph{Proceedings of the American Mathematical Society} \textbf{17}, 413--415.

\bibitem[Fan et al.(2015)]{FJR2015}
Fan, Y., James, G. M. and Radchenko, P. (2015).
Functional additive regression. \textit{The Annals of Statistics}
\textbf{43}, 2296--2325.

\bibitem[Flemming and Hofmann(2011)]{FH2011}
Flemming, J. and Hofmann, B. (2011).
Convergence rates in constrained Tikhonov regularization:
equivalence of projected source conditions and variational inequalities.
\textit{Inverse Problems} \textbf{27}, 085001.

\bibitem[Florens et al.(2017)]{FHV2017}
Florens, J.-P., Horowitz, J. L. and Van Keilegom, I. (2017).
Bias-corrected confidence intervals in a class of linear inverse problems.
\textit{Annals of Economics and Statistics} \textbf{128}, 203--228.

\bibitem[Goldsmith et al.(2011)]{GBCCR2011}
Goldsmith, J., Bobb, J., Crainiceanu, C. M., Caffo, B. and Reich, D. (2011).
Penalized functional regression.
\textit{Journal of Computational and Graphical Statistics} \textbf{20}, 830--851.

\bibitem[Hall and Horowitz(2007)]{HH2007}
Hall, P. and Horowitz, J. L. (2007).
Methodology and convergence rates for functional linear regression. \textit{The Annals of Statistics}
\textbf{35}, 70--91.

\bibitem[Hirshberg and Wager(2021)]{HW2021}
Hirshberg, D. A. and Wager, S. (2021).
Augmented minimax linear estimation.
\textit{The Annals of Statistics} \textbf{49}, 3206--3227.

\bibitem[Jiang et al.(2020)]{JBCM2020}
Jiang, F., Baek, S., Cao, J. and Ma, Y. (2020).
A functional single-index model.
\textit{Statistica Sinica} \textbf{30}, 303--324.

\bibitem[Jiao and Chan(2025)]{JC2025}
Jiao, S. and Chan, N.-H. (2025).
Coefficient shape alignment in multiple functional linear regression.
\textit{Journal of the American Statistical Association} \textbf{120}, 2196--2209.

\bibitem[Lian(2013)]{L2013}
Lian, H. (2013).
Shrinkage estimation and selection for multiple functional regression. \textit{Statistica Sinica}
\textbf{23}, 51--74.

\bibitem[Liu et al.(2022)]{LMC2022}
Liu, X., Ma, S. and Chen, K. (2022).
Multivariate functional regression via nested reduced-rank regularization.
\textit{Journal of Computational and Graphical Statistics} \textbf{31}, 231--240.

\bibitem[Micchelli and Pontil(2005)]{MP2005}
Micchelli, C. A. and Pontil, M. (2005).
On learning vector-valued functions. \textit{Neural Computation}
\textbf{17}, 177--204.

\bibitem[Negahban and Wainwright(2011)]{NW2011}
Negahban, S. and Wainwright, M. J. (2011).
Estimation of (near) low-rank matrices with noise and high-dimensional scaling.
\textit{The Annals of Statistics} \textbf{39}, 1069--1097.

\bibitem[Parikh and Boyd(2014)]{PB2014}
Parikh, N. and Boyd, S. (2014).
Proximal algorithms.
\textit{Foundations and Trends in Optimization} \textbf{1}, 123--231.

\bibitem[Shang and Cheng(2015)]{SC2015}
Shang, Z. and Cheng, G. (2015).
Nonparametric inference in generalized functional linear models.
\textit{The Annals of Statistics} \textbf{43}, 1742--1773.

\bibitem[Singh(2021)]{Singh2021}
Singh, R. (2021).
Debiased kernel methods.
\href{https://arxiv.org/abs/2102.11076v1}{arXiv:2102.11076v1}; \href{https://arxiv.org/abs/2102.11076v4}{revised version, 2024}.



\bibitem[Trabs(2015)]{Trabs2015}
Trabs, M. (2015).
Information bounds for inverse problems with application to deconvolution and L\'evy models.
\textit{Annales de l'Institut Henri Poincar\'e, Probabilit\'es et Statistiques} \textbf{51}, 1620--1650.

\bibitem[Tsybakov(2009)]{T2009}
Tsybakov, A. B. (2009).
\textit{Introduction to Nonparametric Estimation}.
Springer, New York.

\bibitem[\protect\citeauthoryear{Tutaj}{2019}]{T2019}
\textsc{Tutaj, E.} (2019).
Some particular norm in the Sobolev space $H^1[a,b]$.
\textit{Complex Analysis and Operator Theory} \textbf{13}, 1931--1947.
\url{https://doi.org/10.1007/s11785-019-00893-3}.

\bibitem[U.S. Environmental Protection Agency(2026)]{EPA2026air}
\textsc{U.S. Environmental Protection Agency} (2026).
AirData: Hourly ozone concentrations, 2005--2009 (AQS parameter 44201).
Air Quality System, pre-generated hourly data files.
\url{https://aqs.epa.gov/aqsweb/airdata/download_files.html}.
Accessed November 28, 2026.

\bibitem[van der Vaart(1998)]{vdV1998}
van der Vaart, A. W. (1998).
\textit{Asymptotic Statistics}.
Cambridge University Press, Cambridge.

\bibitem[Xue and Yao(2021)]{XY2021}
Xue, K. and Yao, F. (2021).
Hypothesis testing in large-scale functional linear regression.
\textit{Statistica Sinica} \textbf{31}, 1101--1123.

\bibitem[Yuan and Cai(2010)]{YC2010}
Yuan, M. and Cai, T. T. (2010).
A reproducing kernel Hilbert space approach to functional linear regression. \textit{The Annals of Statistics}
\textbf{38}, 3412--3444.

\bibitem[\protect\citeauthoryear{Ziyatdinov et al.}{2015a}]{ZFFGMP2015a}
\textsc{Ziyatdinov, A., Fonollosa, J., Fern\'{a}ndez, L., Guti\'{e}rrez-G\'{a}lvez, A., Marco, S. and Perera, A.} (2015a).
Bioinspired early detection through gas flow modulation in chemo-sensory systems.
\textit{Sensors and Actuators B: Chemical} \textbf{206}, 538--547.
\url{https://doi.org/10.1016/j.snb.2014.09.001}.

\bibitem[\protect\citeauthoryear{Ziyatdinov et al.}{2015b}]{ZFFGMP2015b}
\textsc{Ziyatdinov, A., Fonollosa, J., Fern\'{a}ndez, L., Guti\'{e}rrez-G\'{a}lvez, A., Marco, S. and Perera, A.} (2015b).
Data set from gas sensor array under flow modulation.
\textit{Data in Brief} \textbf{3}, 131--136.
\url{https://doi.org/10.1016/j.dib.2015.02.016}.

\end{thebibliography}
\end{document}